\documentclass[final,3p,times]{elsarticle}
\usepackage{graphicx}
\usepackage{placeins}
\usepackage{flafter}
\usepackage{xcolor}
\colorlet{revisiontext}{black}
\newcommand{\reviewchange}[1]{#1}
\newcommand{\referencelegend}{%
  \begingroup
  \setlength{\unitlength}{\textwidth}%
  \setlength{\fboxsep}{0.5pt}%
  \begin{picture}(0,0)%
    \put(-0.230,0.653){\colorbox{white}{\makebox[0.085\textwidth][l]{\rule[-0.8pt]{0pt}{8pt}\reviewchange{\fontsize{8.5}{10}\selectfont Reference}}}}%
  \end{picture}%
  \endgroup
}
\usepackage[export]{adjustbox}

\usepackage{amssymb}

\usepackage{physics}

\usepackage{array}
\usepackage{booktabs}
\usepackage{chngcntr}
\usepackage{subcaption}
\usepackage{mathtools}
\usepackage[utf8]{inputenc}
\usepackage{lipsum}
\usepackage{longtable}
\usepackage[parfill]{parskip}
\usepackage{multirow}
\usepackage{xfrac}
\usepackage{soul}

\usepackage{hyperref}
\usepackage{cleveref}
\crefname{figure}{Figure}{Figures}
\crefname{table}{Table}{Tables}
\crefname{section}{Section}{Sections}
\crefname{equation}{Equation}{Equations}

\usepackage{algorithm}
\usepackage{algorithmic}
\usepackage{amsmath}
\colorlet{costrevision}{black}\colorlet{entropyrevision}{black}
\AddToHook{env/abstract/end}{\par}
\makeatletter
\def\aderomitduplicateurl\urlprefix\url#1{}
\AddToHook{env/thebibliography/begin}{%
  \let\aderbibnewline\newline
  \def\newline{\@ifnextchar\urlprefix{\aderomitduplicateurl}{\aderbibnewline}}}
\makeatother

\newcommand{\manuscripttitle}{Efficient high-order ADER-TR finite-volume schemes for the multidimensional compressible Euler equations on multiple GPUs}
\hypersetup{colorlinks=true,
            pdftitle={\manuscripttitle},
            pdfauthor={Ruijie Liu, Riccardo Dematt\`e, Jidong Zhao}}

\makeatletter
\def\ps@pprintTitle{%
  \let\@oddhead\@empty
  \let\@evenhead\@empty
  \let\@oddfoot\@empty
  \let\@evenfoot\@empty}
\makeatother

\begin{document}
\hypersetup{allcolors=black}
\begin{frontmatter}

\title{\textcolor{revisiontext}{\manuscripttitle}}

\author[inst1]{Ruijie Liu}
\ead{rliuca@connect.ust.hk}

\author[inst2]{Riccardo Dematt\`e}
\ead{rd609@cam.ac.uk}

\author[inst1]{Jidong Zhao\corref{cor1}}
\ead{jzhao@ust.hk}

\cortext[cor1]{Corresponding author}

\address[inst1]{Department of Civil and Environmental Engineering, The Hong Kong University of Science and Technology, Hong Kong, PR China}
\address[inst2]{Laboratory for Scientific Computing, University of Cambridge, Cambridge, United Kingdom}

\begin{abstract}
This paper is concerned with the development of a unified CPU/GPU implementation of high-order finite-volume ADER schemes for the multidimensional compressible Euler equations on Cartesian meshes.
The unified implementation achieves bitwise reproducibility between CPU and GPU computations.
To avoid the high-order Cauchy--Kovalevskaya procedure, whose intermediate quantities increase register pressure and spill traffic on GPUs, we adopt the time-reconstruction (TR) solver of Dematt\`e et al.\ for the generalised Riemann problem, which recovers the high-order time derivatives at the interface from the stored history of first time derivatives.
To reduce the cost of characteristic WENO reconstruction, we introduce a hybrid strategy combining face-normal characteristic reconstruction with component-wise transverse reconstruction of conservative variables.
This removes transverse characteristic projections and enables reuse of intermediate data.
Numerical experiments demonstrate shock resolution and oscillation control comparable to fully characteristic reconstruction.
We thoroughly validate the CPU/GPU implementation of the resulting ADER--TR finite-volume schemes, up to fifth order in two dimensions and fourth order in three, on a range of benchmarks: smooth-vortex tests confirm high-order accuracy, and two- and three-dimensional Riemann and shock-interaction problems demonstrate robust shock capturing.
Strong-scaling tests on eight NVIDIA A800 GPUs yield pure-update parallel efficiencies of $97.6\%$ for the fifth-order two-dimensional scheme and $87.7\%$ for the fourth-order three-dimensional scheme.
Finally, two large-scale simulations with the fourth-order ADER--TR1W scheme demonstrate the capability of the proposed multi-GPU solver: a two-dimensional shock--vortex interaction on 200 million cells and a three-dimensional shock--bubble interaction on 216.8 million cells.
\end{abstract}

\end{frontmatter}

\section{Introduction}
\label{sec:introduction}

High-order shock-capturing methods are essential for compressible-flow simulations that must resolve smooth waves, small-scale structures, and strong discontinuities within the same computation.
For a prescribed small error, high-order methods can require substantially fewer cells than lower-order methods and offer large savings in total computational cost \cite{ToroAderReview,MICALIZZI2025114167}.
These advantages are especially valuable in three dimensions, where increasing the spatial resolution rapidly increases both the number of unknowns and the cost of advancing the solution.
Realising these savings on modern computing platforms requires numerical algorithms that combine high-order accuracy and nonlinear robustness with efficient execution on graphics processing units (GPUs).
The spatial reconstruction, local time evolution, and parallel communication must therefore be designed together when developing a high-order solver for multi-GPU platforms.

The ADER approach provides a unified class of one-step, fully discrete methods of arbitrary order of accuracy in space and time, within both finite-volume (FV) and discontinuous Galerkin (DG) frameworks.
The approach was put forward by Toro and collaborators in \cite{Toro2001} for linear hyperbolic problems on Cartesian meshes, with results presented for methods of up to tenth order.
Subsequent developments involved extensions and applications of the ADER methodology to nonlinear problems and equations with source terms \cite{Toro:2002a,TitarevToro2002}, including three-dimensional scalar conservation laws and nonlinear hyperbolic systems \cite{Toro:2005a,TitarevToro2005}.
Early applications to linear wave propagation and aeroacoustics further demonstrated the potential of very high order, with implementations reaching twenty-fourth order \cite{Schwartzkopff:2002a,Dumbser:2005a}.
These developments established ADER as a general route to high-order space--time discretisation.

The ADER methodology has since been extended to adaptive triangular meshes \cite{Kaeser:2005a}, complex geometries in the DG framework \cite{Dumbser:2005b}, and unstructured FV discretisations for linear and nonlinear hyperbolic systems \cite{Dumbser2007,Dumbser:2007b}.
A unified formulation connects one-step FV and DG schemes \cite{Dumbser:2008b}, while locally implicit space--time predictors allow very high order to be combined with stiff source terms \cite{Dumbser2008}.
Further contributions to the ADER methodology are reported in \cite{Dumbser:2017a,Busto:2021a,Gaburro:2021a,Dhaouadi:2022a,Rio-Martin:2024a}.
Detailed accounts of the underlying methodology are available in the textbooks \cite{ToroRiemannSolvers,ToroMuller} and the recent overview by Toro et al.\ \cite{ToroAderReview}.

At the heart of the ADER approach lies the solution of the generalised Riemann problem, denoted by $\mathrm{GRP}_m$.
This extends the classical Riemann problem underlying Godunov's method \cite{Godunov:1959a} in two respects: the initial data are piecewise polynomials of degree $m$, and the governing equations may include source terms.
The Toro--Titarev (TT) solver constructs a Taylor expansion at the interface and obtains the required derivative information from a sequence of linearised Riemann problems \cite{Toro:2002a,TitarevToro2006}.
The HEOC solver, developed through the ADER interpretation of the Harten--Engquist--Osher--Chakravarthy approach, first evolves the reconstructed data on each side of the interface and then solves conventional Riemann problems with the evolved states \cite{Castro2008}.
Both constructions use the Cauchy--Kovalevskaya (CK) procedure to express time derivatives in terms of spatial derivatives through the governing equations \cite{Petrovski:1967a}.
For nonlinear systems, repeated CK expansion produces increasingly elaborate expressions as the order and spatial dimension increase.
An alternative uses an element-local weak formulation in space and time to determine a predictor polynomial without explicit CK expansion \cite{Dumbser:2008b,Dumbser2008}.
For nonlinear systems, this predictor generally requires the solution of a local nonlinear algebraic system, commonly by iteration; the approach has also been developed in the ADER--WENO framework with space--time adaptive mesh refinement \cite{DUMBSER2013257}.

\reviewchange{The time-reconstruction (TR) approach was introduced by Dematt\`e and collaborators for scalar equations \cite{Dematte2019} and then extended to nonlinear hyperbolic systems in one and two space dimensions \cite{Dematte2026Systems}.}
It provides a simple and direct way to obtain the high-order temporal information required by $\mathrm{GRP}_m$.
In the TR1 formulation, the leading interface state and the first time derivative are computed as in the TT solver.
The higher time derivatives are then recovered algebraically from a time polynomial that interpolates the first time derivatives at the current and previous time levels.
This avoids high-order recursive CK expansion; only the first-order CK relation is retained.
Inspired by the one-sided WENO reconstruction of Tan and Shu~\cite{Shu_Tan_2010} and Tan et al.~\cite{Shu_Tan_2012}, the nonlinear TR1W variant combines temporal stencils using WENO-type weights.
It suppresses oscillations associated with discontinuities in the temporal history while preserving high-order accuracy for smooth solutions.
In other words, ADER--TR schemes replace high-order derivative algebra with reconstruction from a short history of interface time derivatives.

The structure of the GRP solver has direct consequences for GPU efficiency.
Subramanian et al.\ \cite{Subramanian} demonstrated that WENO spatial reconstruction, ADER time evolution and a Riemann-solver-based corrector form an effective combination for GPU computation.
Their results show that the greater arithmetic work per cell at higher order can yield larger GPU speedups.
How far this benefit is realised, however, depends on how the GRP solver obtains the high-order temporal information.
In classical ADER schemes \cite{Toro:2002a,TitarevToro2006,Castro2008}, for example, repeated CK expansion generates many intermediate derivatives and auxiliary quantities that must be held at once.
Those that do not fit in the registers of a thread must be stored in slower off-chip memory and reloaded when needed, which can substantially reduce GPU efficiency \cite{RegDem2019}.
ADER schemes with an iterative local space--time predictor \cite{Dumbser:2008b,Dumbser2008} avoid the CK procedure, but the number of iterations needed to meet the convergence criterion differs from cell to cell.
Since the threads of a warp advance together, those whose cells have already converged must wait for the slowest cell in the warp, which leaves part of the GPU's parallel capacity unused \cite{Fung2007}.
The TR solver recovers high-order temporal coefficients directly from the interface history in a regular algebraic update without iterative predictor solves. It avoids high-order CK recursion and the associated register spilling, and is therefore well suited to GPU execution.

Spatial reconstruction provides a second opportunity to improve efficiency.
The WENO formulations of Jiang and Shu \cite{JIANG1996202} and Titarev and Toro \cite{Titarev2004} provide high-order nonlinear reconstruction for multidimensional conservation laws.
For hyperbolic systems, characteristic reconstruction improves robustness near discontinuities by suppressing spurious oscillations \cite{JIANG1996202,JOHNSEN20118665}.
This robustness comes at a cost, however: in a multidimensional reconstruction, characteristic projections and back-projections are needed in every direction, adding substantial arithmetic and temporary storage.
In this paper, we therefore introduce a hybrid strategy that combines face-normal characteristic reconstruction with component-wise transverse reconstruction of conservative variables.
This retains characteristic information in the direction of the local Riemann problem, removes transverse characteristic projections and enables reuse of the intermediate conservative data.
Numerical comparisons show that this strategy substantially reduces computational cost while retaining shock resolution and oscillation control comparable to fully characteristic reconstruction.

Efficient large-scale simulations also require scalable communication and reproducible arithmetic.
High-order spatial stencils increase halo-exchange volume, making data placement and communication scheduling important as the number of GPUs grows.
Floating-point reproducibility is equally relevant: changes in evaluation order, including those introduced by parallel reductions, can produce different numerical trajectories \cite{Demmel:EECS-2016-121,Balaji}.
In this work, we address both requirements. For communication, the solver uses CUDA-aware MPI with direct device-to-device halo exchange; for reproducibility, a unified CPU/GPU implementation shares the local numerical routines across the two architectures.
Under controlled floating-point compilation settings, every method assessed in the CPU--GPU verification produces bitwise-identical results for all conserved solution components across the two architectures.
This full-field agreement provides a stringent verification of the implementation alongside the accuracy, robustness, and performance studies.

To summarise, the main goal of this work is to develop an efficient multi-GPU implementation of high-order ADER--TR finite-volume schemes for the multidimensional compressible Euler equations on Cartesian meshes.
This implementation combines the simple algebraic structure of the TR solver for $\mathrm{GRP}_m$ with a hybrid characteristic WENO reconstruction that reduces spatial reconstruction costs.
In particular, we extend ADER--TR to three dimensions, develop and assess schemes of third to fifth order in two dimensions and third to fourth order in three dimensions, and achieve bitwise-identical CPU and GPU results.
The numerical study includes smooth-solution convergence tests, demanding multidimensional Riemann problems, shock--vortex interaction, and three-dimensional shock--bubble interaction.
\textcolor{costrevision}{On the NVIDIA A800, the ADER--TR face flux kernels executed no register spill loads or stores after start-up at any order tested.}
The solver achieves strong scaling on up to eight GPUs and sustains large-scale simulations of a two-dimensional shock--vortex interaction on 200 million cells and a three-dimensional shock--bubble interaction on 216.8 million cells.
Together, these results establish ADER--TR as an efficient high-order framework for large-scale compressible-flow simulation on multiple GPUs.

\begingroup
\setlength{\parfillskip}{0pt plus 1fil}
The remainder of this paper is organised as follows.
Section~\ref{sect:governing_equations_ader_tr} presents the governing equations and numerical methods.
Section~\ref{sec:implementation} describes the GPU implementation and parallelisation strategy.
Sections~\ref{sec:2d_tests} and \ref{sec:3d_tests} report the two- and three-dimensional numerical results and performance studies, respectively.
Conclusions are drawn in Section~\ref{sec:conclusions}.
\par\endgroup

\section{Governing Equations and Numerical Methods}
\label{sect:governing_equations_ader_tr}

We consider the compressible Euler equations in $d$ spatial dimensions ($d=2,3$) in conservative form
\begin{equation}
\partial_t \mathbf{Q}(\mathbf{x},t) + \nabla \cdot \mathcal{F}(\mathbf{Q}(\mathbf{x},t)) = \mathbf{0},
\qquad \mathbf{x}\in\Omega\subset\mathbb{R}^d,\ t>0.
\label{eq:euler_cons}
\end{equation}
The vector of conserved variables is
\begin{equation}
\label{eq:conserved}
\mathbf{Q}=
\begin{bmatrix}
\rho\\
\rho \mathbf{u}\\
E
\end{bmatrix}
=
\begin{bmatrix}
\rho\\
\rho u_1\\
\vdots\\
\rho u_d\\
E
\end{bmatrix},
\end{equation}
where $\rho$ is the density, $\mathbf{u}=(u_1,\dots,u_d)^{\top}$ the velocity, and
\begin{equation}
E = \rho e + \tfrac{1}{2}\rho \lVert \mathbf{u}\rVert^2
\end{equation}
the total energy per unit volume with specific internal energy $e$.

In three dimensions, the flux tensor is $\mathcal{F}=(\mathbf{F},\mathbf{G},\mathbf{H})$, with flux vectors in the $x$-, $y$- and $z$-directions, respectively.
Its $\ell$-th column is
\begin{equation}
\label{eq:euler_flux}
\mathcal{F}_\ell(\mathbf{Q})=
\begin{bmatrix}
\rho u_\ell\\
\rho u_1 u_\ell + p\,\delta_{1\ell}\\
\vdots\\
\rho u_d u_\ell + p\,\delta_{d\ell}\\
(E+p)u_\ell
\end{bmatrix},
\qquad \ell=1,\dots,d,
\end{equation}
where $\delta_{i\ell}$ is the Kronecker delta and $p$ is the thermodynamic pressure.
We close the system with the ideal-gas equation of state
\begin{equation}
\label{eq:eos}
p = (\gamma-1)\rho e = (\gamma-1)\left(E-\tfrac{1}{2}\rho \lVert \mathbf{u}\rVert^2\right),
\end{equation}
with ratio of specific heats $\gamma>1$. The speed of sound and specific total enthalpy are
\begin{equation}
\label{eq:sound_enthalpy}
c = \sqrt{\gamma p/\rho},
\qquad
H = \frac{E+p}{\rho}.
\end{equation}

\subsection{ADER in the Finite Volume Framework}
\label{subsec:FVM}

Let $\Omega_{ijk}$ be a Cartesian cell of volume $\Delta x\Delta y\Delta z$. The cell average at time $t^n$ is
\begin{equation}
\label{eq:fvm_cell_average}
\mathbf{Q}_{ijk}^{n}
=\frac{1}{\Delta x\Delta y\Delta z}\int_{\Omega_{ijk}}\mathbf{Q}(\mathbf{x},t^n)\,d\mathbf{x}.
\end{equation}
Integration of \autoref{eq:euler_cons} over $\Omega_{ijk}\times[t^n,t^{n+1}]$, with $\Delta t=t^{n+1}-t^n$, gives the conservative update
\begin{equation}
\label{eq:fvm_update_3d}
\mathbf{Q}_{ijk}^{n+1}=\mathbf{Q}_{ijk}^{n}
-\frac{\Delta t}{\Delta x}\bigl(\widehat{\mathbf{F}}_{i+\frac12,jk}-\widehat{\mathbf{F}}_{i-\frac12,jk}\bigr)
-\frac{\Delta t}{\Delta y}\bigl(\widehat{\mathbf{G}}_{i,j+\frac12,k}-\widehat{\mathbf{G}}_{i,j-\frac12,k}\bigr)
-\frac{\Delta t}{\Delta z}\bigl(\widehat{\mathbf{H}}_{ij,k+\frac12}-\widehat{\mathbf{H}}_{ij,k-\frac12}\bigr).
\end{equation}
The face fluxes are space--time averages of the corresponding physical fluxes. For the $x$-face $\Gamma_{i+\frac12,jk}$,
\begin{equation}
\label{eq:fvm_face_flux}
\widehat{\mathbf{F}}_{i+\frac12,jk}
=\frac{1}{\Delta t\Delta y\Delta z}
\int_{t^n}^{t^{n+1}}\int_{\Gamma_{i+\frac12,jk}}
\mathbf{F}\!\left(\mathbf{Q}(\mathbf{x},t)\right)\,dS\,dt.
\end{equation}
Approximating these integrals defines a one-step finite-volume method.
In ADER, a GRP solver supplies the interface approximation $\mathbf{J}_G(\tau)\approx\mathbf{Q}(\mathbf{x}_G,t^n+\tau)$ at each spatial Gaussian point $\mathbf{x}_G$ on the face, with $\tau\in[0,\Delta t]$ \cite{TitarevToro2002,TitarevToro2005,TitarevToro2006}.
The numerical flux is then obtained as
\begin{equation}
\label{eq:fvm_spacetime_flux_quadrature}
\widehat{\mathbf{F}}_{i+\frac12,jk}
\approx\sum_{G=1}^{N_\Gamma}\omega_G
\left[\frac{1}{\Delta t}\int_0^{\Delta t}\mathbf{F}\!\left(\mathbf{J}_G(\tau)\right)\,d\tau\right]
\approx\sum_{G=1}^{N_\Gamma}\omega_G
\sum_{\theta=1}^{N_t}\omega_\theta\,
\mathbf{F}\!\left(\mathbf{J}_G(\gamma_\theta\Delta t)\right).
\end{equation}
Here $\omega_G$ are the tensor-product face weights, and $\gamma_\theta$ and $\omega_\theta$ are the temporal nodes and weights on $[0,1]$, with $\sum_G\omega_G=\sum_\theta\omega_\theta=1$.
The $y$- and $z$-fluxes are computed analogously.

\subsection{The Generalised Riemann Problem}
\label{subsec:GRP}

At a face quadrature point $\mathbf{x}_G\in\Gamma$, let $\mathbf{P}_L$ and $\mathbf{P}_R$ be spatial reconstruction polynomials of degree $m$ \cite{JIANG1996202}.
The unit normal $\mathbf{n}_\Gamma$ points along the positive coordinate direction, from $L$ to $R$.
Shifting the time origin to $t^n$, the generalised Riemann problem $\mathrm{GRP}_m$ is \cite{Ben-Artzi_Falcovitz_2003,TitarevToro2006}
\begin{equation}
\label{eq:GRP_def}
\begin{cases}
\partial_t \mathbf{Q} + \nabla \cdot \mathcal{F}(\mathbf{Q}) = \mathbf{0}, & \mathbf{x} \in \mathbb{R}^d, \ t > 0, \\[4pt]
\mathbf{Q}(\mathbf{x}, 0) =
\begin{cases}
\mathbf{P}_L(\mathbf{x}) & \text{if } (\mathbf{x} - \mathbf{x}_G) \cdot \mathbf{n}_\Gamma < 0, \\
\mathbf{P}_R(\mathbf{x}) & \text{if } (\mathbf{x} - \mathbf{x}_G) \cdot \mathbf{n}_\Gamma > 0.
\end{cases}
\end{cases}
\end{equation}
For $m=0$, this reduces to the conventional Riemann problem with piecewise-constant data.
For order $r=m+1$, a GRP solver supplies the time-dependent interface approximation $\mathbf{J}_G(\tau)$, $\tau\in[0,\Delta t]$, used in \autoref{eq:fvm_spacetime_flux_quadrature}.

\subsection{CK-Based GRP Solvers: TT and HEOC}
\label{subsec:CK_GRP}

To compare the two constructions, we use the one-dimensional Euler equations $\partial_t\mathbf{Q}+\partial_x\mathbf{F}(\mathbf{Q})=\mathbf{0}$ as an example \cite{ToroAderReview}.
At the interface $x_G=x_{i+\frac12}$, the polynomials $\mathbf{P}_L$ and $\mathbf{P}_R$ supply the states and spatial derivatives, with $\mathbf{P}_{L,R}^{(k)}(x)=\partial_x^{(k)}\mathbf{P}_{L,R}(x)$ for $k=0,\dots,m$.
TT and HEOC differ in the order of Riemann coupling and Cauchy--Kovalevskaya (CK) conversion.

\noindent$\bullet$\enspace\textbf{Toro--Titarev (TT):}
TT first computes the leading interface state and couples the left and right spatial derivatives \cite{Toro:2002a,TitarevToro2006}:
\begin{subequations}
\label{eq:tt_construction}
\begin{equation}
\label{eq:tt_interface_data}
\begin{gathered}
\mathbf{Q}^\ast
=\mathcal{R}\!\left(\mathbf{P}_L(x_G),\mathbf{P}_R(x_G)\right),\\
\mathbf{Q}^\ast_k
=\mathcal{R}_D\!\left(\mathbf{P}_L^{(k)}(x_G),\mathbf{P}_R^{(k)}(x_G);\mathbf{A}(\mathbf{Q}^\ast)\right),
\qquad k=1,\dots,m.
\end{gathered}
\end{equation}
Here $\mathcal{R}$ is a conventional Riemann solver, and $\mathcal{R}_D$ gives the interface spatial derivatives $\mathbf{Q}^\ast_k$ from linearised derivative Riemann problems with $\mathbf{A}=\partial\mathbf{F}/\partial\mathbf{Q}$ frozen at $\mathbf{Q}^\ast$.
CK then converts these interface derivatives into time derivatives and gives the interface polynomial:
\begin{equation}
\label{eq:tt_ck_taylor}
\begin{gathered}
\partial_t^{(l)}\mathbf{Q}(x_G,0_+)
=\mathbf{T}^{(l)}\!\left(\mathbf{Q}^\ast,\mathbf{Q}^\ast_1,\ldots,\mathbf{Q}^\ast_l\right),
\qquad l=1,\dots,m,\\
\mathbf{J}_G(\tau)
=\mathbf{Q}^\ast+\sum_{l=1}^{m}
\left[\partial_t^{(l)}\mathbf{Q}(x_G,0_+)\right]\frac{\tau^l}{l!},
\qquad \tau\in[0,\Delta t].
\end{gathered}
\end{equation}
\end{subequations}
Here $0_+$ denotes the limit from positive time, and $\mathbf{T}^{(l)}$ is the CK functional for the Euler equations.
The state expansion requires a Riemann solver that returns $\mathbf{Q}^\ast$; alternatively, CK can be used to expand the flux directly in time.

\noindent$\bullet$\enspace\textbf{Harten--Engquist--Osher--Chakravarthy (HEOC):}
HEOC applies CK independently to the left and right data \cite{Castro2008} and constructs two one-sided time polynomials:
\begin{subequations}
\label{eq:heoc_construction}
\begin{equation}
\label{eq:heoc_taylor}
\begin{gathered}
\mathbf{J}_G^-(\tau)
=\mathbf{Q}(x_G^-,0)+\sum_{l=1}^{m}
\left[\partial_t^{(l)}\mathbf{Q}(x_G^-,0)\right]\frac{\tau^l}{l!},\\
\mathbf{J}_G^+(\tau)
=\mathbf{Q}(x_G^+,0)+\sum_{l=1}^{m}
\left[\partial_t^{(l)}\mathbf{Q}(x_G^+,0)\right]\frac{\tau^l}{l!}.
\end{gathered}
\end{equation}
Here $x_G^-$ and $x_G^+$ denote spatial limits from the left and right, with $\mathbf{Q}(x_G^-,0)=\mathbf{P}_L(x_G)$ and $\mathbf{Q}(x_G^+,0)=\mathbf{P}_R(x_G)$.
For $l=1,\dots,m$, CK is applied separately on each side:
\begin{equation}
\label{eq:heoc_ck_sides}
\begin{gathered}
\partial_t^{(l)}\mathbf{Q}(x_G^-,0)
=\mathbf{T}^{(l)}\!\left(\mathbf{P}_L^{(0)}(x_G),\mathbf{P}_L^{(1)}(x_G),\ldots,\mathbf{P}_L^{(l)}(x_G)\right),\\
\partial_t^{(l)}\mathbf{Q}(x_G^+,0)
=\mathbf{T}^{(l)}\!\left(\mathbf{P}_R^{(0)}(x_G),\mathbf{P}_R^{(1)}(x_G),\ldots,\mathbf{P}_R^{(l)}(x_G)\right).
\end{gathered}
\end{equation}
At each temporal Gauss node $\tau_\theta=\gamma_\theta\Delta t$, $\mathbf{J}_G^-(\tau_\theta)$ and $\mathbf{J}_G^+(\tau_\theta)$ provide the data of a conventional Riemann problem.
Using the quadrature rule in \autoref{eq:fvm_spacetime_flux_quadrature}, its numerical flux $\mathcal{R}_F$ gives the time-averaged flux
\begin{equation}
\label{eq:heoc_time_quadrature}
\widehat{\mathbf{F}}_G
=\sum_{\theta=1}^{N_t}\omega_\theta\,
\mathcal{R}_F\!\left(
\mathbf{J}_G^-(\gamma_\theta\Delta t),
\mathbf{J}_G^+(\gamma_\theta\Delta t)
\right).
\end{equation}
\end{subequations}

We adopt ADER--HEOC as our CK-based baseline.
Its separation of temporal evolution and numerical flux evaluation permits any consistent numerical Riemann flux, including HLL \cite{HLL} or HLLC \cite{HLLC}, without explicitly sampling an interface state or constructing equation-specific high-order flux expansions.

\subsection{Time Reconstruction for the GRP}
\label{subsec:ADERTR_motivation}

\reviewchange{The TR solver} recovers the higher temporal coefficients of $\mathbf{J}_G(\tau)$ from interface history, avoiding high-order CK recursion.

In TR1, the TT construction supplies the leading interface state and the first time derivative.
A polynomial of degree $m-1$ interpolates the first time derivative at the current and $m-1$ previous time levels; differentiating this polynomial gives the remaining time derivatives up to order $m$.
TR1 therefore retains only the first-order CK relation and replaces higher-order derivative calculations by algebraic time reconstruction.
This reduces the derivative algebra and temporary storage in the temporal kernels, motivating the GPU implementation examined in Section~\ref{sec:implementation}.

\subsection{Implementation of the ADER--TR1 Scheme}
\label{subsec:TR_Implementation}

\begin{figure}[htbp]
  \centering
  \includegraphics[width=0.9\textwidth]{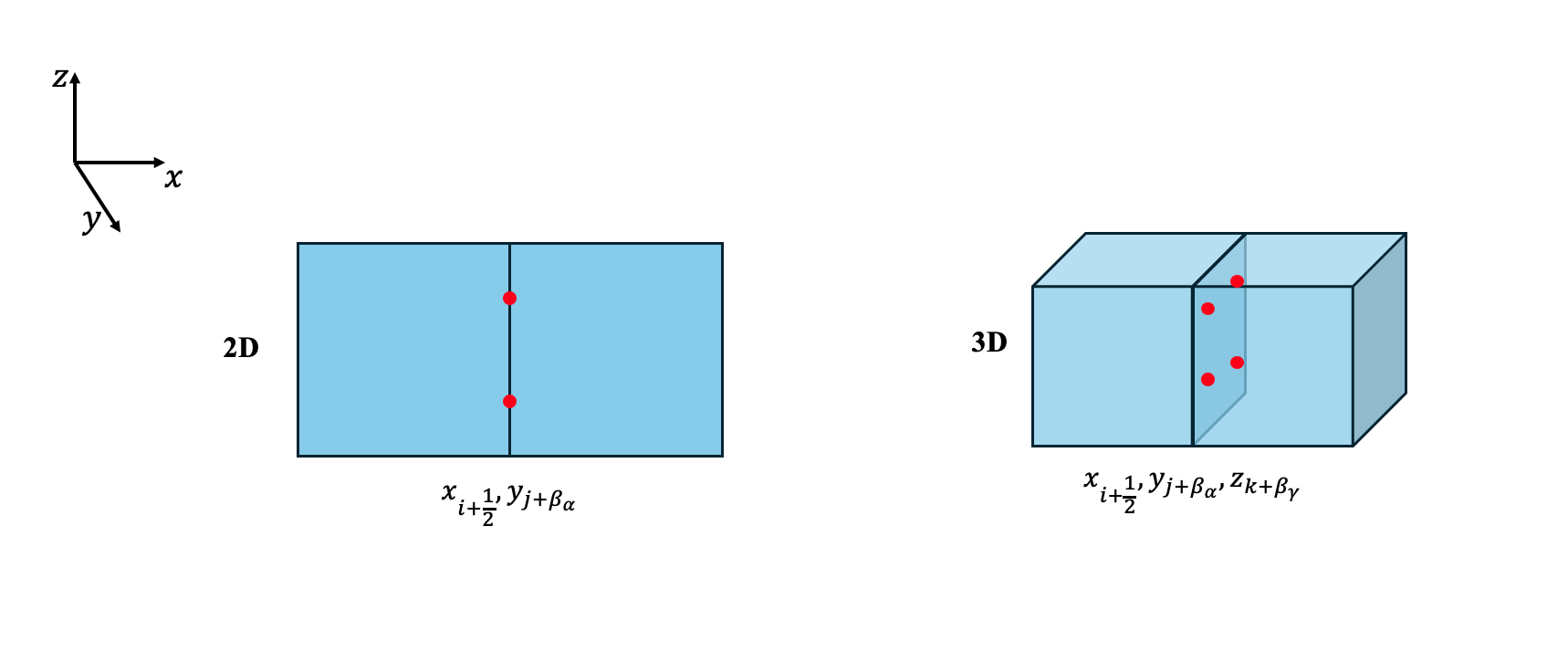}
  \caption{Schematic illustration of the pointwise face quadrature used in the ADER--TR1 interface evaluation.
Left: two-dimensional case, with Gaussian nodes on $\Gamma_{i+\frac12,j}$ at
$\mathbf{x}_G=(x_{i+\frac12},\,y_{j+\beta_\alpha})$.
Right: three-dimensional case, with Gaussian nodes on $\Gamma_{i+\frac12,j,k}$ at
$\mathbf{x}_G=(x_{i+\frac12},\,y_{j+\beta_\alpha},\,z_{k+\beta_\gamma})$.
The number and placement of nodes depend on the selected face quadrature rule (and thus on the local target spatial order).
}
  \label{fig:TR_gauss_points}
\end{figure}

For the multidimensional Euler equations, we apply TR1 locally at each Gaussian quadrature node $\mathbf{x}_G$ on every cell face $\Gamma$.
For clarity, \autoref{fig:TR_gauss_points} shows the node locations in two and three dimensions.
At each $\mathbf{x}_G$, we construct the numerical flux by combining the standard ADER--TT interface evaluation of the leading term and first time derivative with an algebraic time reconstruction that recovers all required higher time derivatives from the stored history of first time derivatives.
The construction below uses the three-dimensional Euler equations and local time $\tau=t-t^n$.

\noindent$\bullet$\enspace\textbf{Leading term:}
Spatial reconstruction supplies the left/right states and first derivatives,
\begin{equation}
\label{eq:TR1_data_extraction_unsplit_3d}
\mathbf{Q}_{L,R}=\mathbf{P}_{L,R}(\mathbf{x}_G),\qquad
(\partial_\xi\mathbf{Q})_{L,R}=\partial_\xi\mathbf{P}_{L,R}(\mathbf{x}_G),
\qquad \xi\in\{x,y,z\}.
\end{equation}
In the normal coordinate $s=(\mathbf{x}-\mathbf{x}_G)\cdot\mathbf{n}_\Gamma$, let $\mathbf{G}_G^{(0)}(s/\tau)$ denote the self-similar solution of the conventional Riemann problem.
Sampling at $s/\tau=0$ gives the leading term, or Godunov state,
\begin{equation}
\label{eq:TR1_leading_term_3d}
\mathbf{Q}^\ast(\mathbf{x}_G,t^n)
=\mathbf{Q}(\mathbf{x}_G,t^n_+)
=\mathbf{G}_G^{(0)}(0)
=\mathcal{R}\!\left(\mathbf{Q}_L,\mathbf{Q}_R;\mathbf{n}_\Gamma\right).
\end{equation}
Here $t^n_+$ denotes the limit from $t>t^n$.

To obtain the first time derivative, we use the normal flux Jacobian
\begin{equation}
\label{eq:TR1_An_def_3d}
\mathbf{A}_n(\mathbf{Q})
=\frac{\partial}{\partial\mathbf{Q}}
\bigl(\mathcal{F}(\mathbf{Q})\cdot\mathbf{n}_\Gamma\bigr).
\end{equation}
For each $\xi\in\{x,y,z\}$, freeze $\mathbf{A}_n$ at $\mathbf{Q}^\ast$ and solve the linearised derivative Riemann problem \cite{TitarevToro2006}:
\begin{equation}
\label{eq:TR1_linearized_derivative_RP_3d}
\begin{gathered}
\partial_\tau\mathbf{W}^{(\xi)}
+\mathbf{A}_n(\mathbf{Q}^\ast)\,\partial_s\mathbf{W}^{(\xi)}=\mathbf{0},
\qquad s\in\mathbb{R},\quad \tau>0,\\
\mathbf{W}^{(\xi)}(s,0)=
\begin{cases}
(\partial_\xi\mathbf{Q})_L, & s<0,\\
(\partial_\xi\mathbf{Q})_R, & s>0.
\end{cases}
\end{gathered}
\end{equation}
Sampling at $s/\tau=0$ yields the interface spatial derivatives,
\begin{equation}
\label{eq:TR1_interface_gradients_3d}
(\partial_\xi\mathbf{Q})^\ast
=\mathcal{R}_D\!\left((\partial_\xi\mathbf{Q})_L,
(\partial_\xi\mathbf{Q})_R;\mathbf{A}_n(\mathbf{Q}^\ast)\right),
\qquad \xi\in\{x,y,z\}.
\end{equation}
One CK step then gives the first time derivative,
\begin{equation}
\label{eq:TR1_first_derivative_unsplit_3d}
(\partial_t\mathbf{Q})^\ast
=-\mathbf{A}(\mathbf{Q}^\ast)\,(\partial_x\mathbf{Q})^\ast
-\mathbf{B}(\mathbf{Q}^\ast)\,(\partial_y\mathbf{Q})^\ast
-\mathbf{C}(\mathbf{Q}^\ast)\,(\partial_z\mathbf{Q})^\ast,
\end{equation}
where $\mathbf{A}=\partial\mathbf{F}/\partial\mathbf{Q}$, $\mathbf{B}=\partial\mathbf{G}/\partial\mathbf{Q}$ and $\mathbf{C}=\partial\mathbf{H}/\partial\mathbf{Q}$.
We store $\partial_t\mathbf{Q}(\mathbf{x}_G,t^n_+)=(\partial_t\mathbf{Q})^\ast$.
The leading term and first time derivative form the second-order TT part, $\mathbf{J}_G^{TT1}(\tau)$.
The superscript TT1 denotes truncation after the first time derivative.

\noindent$\bullet$\enspace\textbf{Time reconstruction:}
We recover the higher time derivatives from the first-derivative history.
For order $r=m+1\ge2$, set $L=m-1$ and use the current level together with $L$ previous levels.
The temporal stencil and its first-derivative history are
\begin{equation}
\label{eq:TR1_history_vector}
\begin{gathered}
\mathcal{T}_m=\{t^n,t^{n-1},\ldots,t^{n-m+1}\},\\
\mathcal{V}_m^n
=\left\{\partial_t\mathbf{Q}(\mathbf{x}_G,t^{n-k}_+)\right\}_{k=0}^{m-1}.
\end{gathered}
\end{equation}
Let $\mathbf{V}_G(t)$ be the polynomial of degree at most $L$ that interpolates these data.
Its Lagrange form is
\begin{equation}
\label{eq:TR1_interpolation}
\begin{gathered}
\mathbf{V}_G(t)
=\sum_{k=0}^{L}\partial_t\mathbf{Q}(\mathbf{x}_G,t^{n-k}_+)\,L_k(t),\\
L_k(t)=\prod_{\substack{j=0\\j\ne k}}^{L}
\frac{t-t^{n-j}}{t^{n-k}-t^{n-j}},\qquad k=0,\ldots,L.
\end{gathered}
\end{equation}
Differentiating this polynomial at the current physical time $t^n$ provides the higher-order terms:
\begin{equation}
\label{eq:TR1_higher_derivatives}
\partial_t^{(l)}\mathbf{Q}(\mathbf{x}_G,t^n_+)
\approx
\left.\frac{d^{\,l-1}}{dt^{l-1}}\mathbf{V}_G(t)\right|_{t=t^n}
\equiv\mathbf{V}_G^{(l-1)}(t^n),
\qquad l=2,\ldots,m.
\end{equation}

\noindent$\bullet$\enspace\textbf{Matrix implementation:}
To evaluate the reconstructed derivatives efficiently, we use a single $m\times m$ differentiation matrix \cite{Dematte2019,Dematte2026Systems}:
\begin{equation}
\label{eq:TR1_D_vector}
[\mathbf{D}_L]_{p+1,k+1}=d_{p,k}=L_k^{(p)}(t^n),
\qquad p,k=0,\ldots,L.
\end{equation}
For a scalar component $v_G(t)$ of $\mathbf{V}_G(t)$, let $v(t^{n-k}_+)$ denote the corresponding stored first time derivative.
One matrix--vector product then gives all required derivatives:
\begin{equation}
\label{eq:TR1_matrix_form}
\bigl(v_G^{(0)}(t^n),\ldots,v_G^{(L)}(t^n)\bigr)^\top
=\mathbf{D}_L\,
\bigl(v(t^n_+),\ldots,v(t^{n-L}_+)\bigr)^\top.
\end{equation}
The entries depend only on the backward intervals $h_s=t^{n-s+1}-t^{n-s}$, $s=1,\ldots,L$.
For variable time steps, $\mathbf{D}_L$ is assembled once per step and reused at all face quadrature points; for constant steps it can be precomputed.

Combining the second-order TT part with the reconstructed higher-order coefficients gives
\begin{equation}
\label{eq:TR1_taylor_state}
\begin{gathered}
\mathbf{J}_G(\tau)
=\underbrace{\mathbf{Q}^\ast(\mathbf{x}_G,t^n)+\tau\,(\partial_t\mathbf{Q})^\ast}_{\displaystyle\mathbf{J}_G^{TT1}(\tau)}
+\sum_{l=2}^{m}\mathbf{C}_l\,\tau^l,\\
\mathbf{C}_l=\frac{\mathbf{V}_G^{(l-1)}(t^n)}{l!},
\qquad l=2,\ldots,m,\quad \tau\in[0,\Delta t].
\end{gathered}
\end{equation}
Using the quadrature nodes and weights of \autoref{eq:fvm_spacetime_flux_quadrature}, the time-averaged normal flux is
\begin{equation}
\label{eq:TR1_time_quadrature}
\widehat{\mathbf{F}}_G
=\sum_{\theta=1}^{N_t}\omega_\theta\,
\mathcal{F}\!\left(\mathbf{J}_G(\gamma_\theta\Delta t)\right)\cdot\mathbf{n}_\Gamma.
\end{equation}
Spatial quadrature then gives $\widehat{\mathbf{F}}_\Gamma=\sum_{G=1}^{N_\Gamma}\omega_G\widehat{\mathbf{F}}_G$.

\noindent$\bullet$\enspace\textbf{Characteristic reconstruction:}
To improve robustness near discontinuities, the nonlinear TR1W reconstruction in Section~\ref{subsec:TR1_nonlinear_reconstruction} uses local characteristic variables to control spurious oscillations.
We separate the local wave fields using the eigenbasis already available from the derivative Riemann solver,
\begin{equation}
\label{eq:TR1_characteristic_decomp}
\mathbf{A}_n(\mathbf{Q}^\ast)
=\mathbf{R}_n\,\boldsymbol{\Lambda}_n\,\mathbf{L}_n,
\qquad \mathbf{L}_n=\mathbf{R}_n^{-1}.
\end{equation}
The basis is fixed at the current $(\mathbf{x}_G,t^n)$ and applied to every level of the stored history:
\begin{equation}
\label{eq:TR1_history_characteristic}
\begin{gathered}
\widehat{\mathcal{V}}_m^n
=\left\{\mathbf{L}_n\,\partial_t\mathbf{Q}(\mathbf{x}_G,t^{n-k}_+)\right\}_{k=0}^{L},\\
\widehat{\mathbf{V}}_G(t)=\mathbf{L}_n\,\mathbf{V}_G(t).
\end{gathered}
\end{equation}
Since this fixed projection commutes with linear interpolation, each scalar characteristic component satisfies
\begin{equation}
\label{eq:TR1_matrix_form_characteristic}
\bigl(\widehat{v}_G^{(0)}(t^n),\ldots,\widehat{v}_G^{(L)}(t^n)\bigr)^\top
=\mathbf{D}_L\,
\bigl(\widehat{v}(t^n_+),\ldots,\widehat{v}(t^{n-L}_+)\bigr)^\top.
\end{equation}
Here $\widehat{v}(t^{n-k}_+)$ is a scalar component of the projected history.
After collecting the reconstructed characteristic derivatives into vectors, the inverse projection gives
\begin{equation}
\label{eq:TR1_back_transform}
\mathbf{V}_G^{(p)}(t^n)
=\mathbf{R}_n\,\widehat{\mathbf{V}}_G^{(p)}(t^n),
\qquad p=1,\ldots,L.
\end{equation}
These vectors supply $\mathbf{C}_l$ in \autoref{eq:TR1_taylor_state}.

\subsection{Nonlinear time reconstruction for ADER--TR1W}
\label{subsec:TR1_nonlinear_reconstruction}

When a discontinuity crosses a face quadrature node $\mathbf{x}_G$, the stored history may contain a temporal jump.
Linear interpolation across this jump can produce unreliable higher-order Taylor coefficients and spurious oscillations.
To suppress these oscillations, ADER--TR1W uses the nonlinear time reconstruction of Dematt\`e et al.\ \cite{Dematte2019,Dematte2026Systems}, inspired by the one-sided WENO reconstruction of Tan and Shu~\cite{Shu_Tan_2010} and Tan et al.~\cite{Shu_Tan_2012}.
It combines polynomials on nested temporal stencils, favouring high order on smooth histories and shorter stencils near a temporal jump.

The construction is applied separately to each scalar characteristic component of the projected history in \autoref{eq:TR1_history_characteristic}, using the fixed basis of \autoref{eq:TR1_characteristic_decomp}.
Below, $\widehat{v}(t^{n-k}_+)$ denotes one such component.

\noindent$\bullet$\enspace\textbf{Nested temporal stencils:}
To adapt the reconstruction to the regularity of the history, we use stencils of different lengths, all ending at the current time $t^n$.
The full stencil is
\begin{equation}
\label{eq:TR1W_time_nodes_full}
\mathcal{T}_{L+1}^n=\mathcal{T}_m
=\{t^n,t^{n-1},\ldots,t^{n-L}\},\qquad L=m-1\ge1,
\end{equation}
with scalar history vector
\begin{equation}
\label{eq:TR1W_data_full}
\widehat{\mathbf{v}}_{L+1}
=\bigl[\widehat{v}(t^n_+),\widehat{v}(t^{n-1}_+),\ldots,
\widehat{v}(t^{n-L}_+)\bigr]^\top.
\end{equation}
Its nested sub-stencils are
\begin{equation}
\label{eq:TR1W_time_nodes_sub}
\mathcal{T}_{\sigma+1}^n
=\{t^n,t^{n-1},\ldots,t^{n-\sigma}\},\qquad \sigma=0,\ldots,L.
\end{equation}
On each sub-stencil, $\widehat{v}_{[\sigma]G}(t)\in\mathcal{P}^{\sigma}$ is the polynomial of degree at most $\sigma$ satisfying
\begin{equation}
\label{eq:TR1W_candidate_poly}
\widehat{v}_{[\sigma]G}(t^{n-k})=\widehat{v}(t^{n-k}_+),
\qquad k=0,\ldots,\sigma.
\end{equation}
The constant candidate is $\widehat{v}_{[0]G}(t)=\widehat{v}(t^n_+)$, whereas $\widehat{v}_{[L]G}(t)$ is the full-stencil interpolant of Section~\ref{subsec:TR_Implementation}.
Candidate derivatives are evaluated by the same matrix procedure, using $\mathbf{D}_\sigma$ and the first $\sigma+1$ entries of \autoref{eq:TR1W_data_full}.

\begingroup
\addtolength{\abovedisplayskip}{3pt}
\addtolength{\belowdisplayskip}{3pt}
\noindent$\bullet$\enspace\textbf{Nonlinear weights:}
To retain high-order accuracy on smooth histories while reducing the influence of stencils that cross a jump, we form
\begin{equation}
\label{eq:TR1W_convex}
\widehat{v}^{\mathrm{NL}}_G(t)
=\sum_{\sigma=0}^{L}\omega_\sigma\,\widehat{v}_{[\sigma]G}(t),
\qquad \omega_\sigma\ge0,\quad \sum_{\sigma=0}^{L}\omega_\sigma=1.
\end{equation}
For the current time step $h_0=t^{n+1}-t^n=\Delta t$, the prototype weights are \cite{Dematte2019,Dematte2026Systems}
\begin{equation}
\label{eq:TR1W_linear_weights}
\gamma_\sigma=h_0^{\,L-\sigma},\qquad \sigma=0,\ldots,L-1,
\qquad \gamma_L=1-\sum_{\sigma=0}^{L-1}\gamma_\sigma.
\end{equation}
These weights are nonnegative for sufficiently small $h_0$, with $\gamma_L\to1$ as $h_0\to0$.
The nonlinear weights follow the WENO construction of Jiang and Shu \cite{JIANG1996202}:
\begin{equation}
\label{eq:TR1W_nonlinear_weights}
\omega_\sigma=\frac{\widehat{\omega}_\sigma}
{\sum_{\mu=0}^{L}\widehat{\omega}_\mu},\qquad
\widehat{\omega}_\sigma=\frac{\gamma_\sigma}{(\varepsilon+\beta_\sigma)^2},
\qquad \varepsilon=10^{-6}.
\end{equation}
They are computed separately for each characteristic component.

\noindent$\bullet$\enspace\textbf{Smoothness indicators:}
To detect temporal irregularity, we measure the variation of each candidate over the upcoming interval $[t^n,t^{n+1}]$:
\begin{equation}
\label{eq:TR1W_beta_def}
\beta_\sigma
=\sum_{\ell=1}^{\sigma}\int_{t^n}^{t^{n+1}}
h_0^{\,2\ell-1}
\left[\frac{d^{\,\ell}}{dt^{\ell}}\widehat{v}_{[\sigma]G}(t)\right]^2dt,
\qquad \sigma=1,\ldots,L.
\end{equation}
For efficient evaluation, this integral is written as a quadratic form in the scalar history vector $\widehat{\mathbf{v}}_{\sigma+1}$:
\begin{equation}
\label{eq:TR1W_beta_quadratic}
\begin{gathered}
\beta_\sigma=\widehat{\mathbf{v}}_{\sigma+1}^{\top}
\mathbf{B}_\sigma\,\widehat{\mathbf{v}}_{\sigma+1},\\
[\mathbf{B}_\sigma]_{k+1,j+1}
=\sum_{\ell=1}^{\sigma}h_0^{\,2\ell-1}
\int_{t^n}^{t^{n+1}}L_{k,\sigma}^{(\ell)}(t)\,L_{j,\sigma}^{(\ell)}(t)\,dt,
\qquad k,j=0,\ldots,\sigma.
\end{gathered}
\end{equation}
Here $L_{k,\sigma}$ is the Lagrange basis polynomial on $\mathcal{T}_{\sigma+1}^n$, and $\mathbf{B}_\sigma\in\mathbb{R}^{(\sigma+1)\times(\sigma+1)}$ is symmetric positive semi-definite.
It depends only on the time-step sequence and is reused across characteristic components and face nodes.
For uniform steps it is constant; explicit variable-step matrices $\mathbf{B}_1$, $\mathbf{B}_2$ and $\mathbf{B}_3$ are given in \ref{app:TR1W_matrices}.

To assess the constant candidate using the nearby history, we use \cite{Dematte2019,Dematte2026Systems,Kall2016}
\begin{equation}
\label{eq:TR1W_beta0}
\beta_0 =
\begin{cases}
\beta_1\left(\dfrac{\beta_1}{\beta_2}\right)^2, & L\ge 2,\\[4pt]
\beta_1, & L=1,
\end{cases}.
\end{equation}
For $L\ge2$, we set $\beta_0=0$ when $\beta_2=0$, since the first three history values then coincide.

The nonlinear reconstruction supplies the higher-order Taylor coefficients in \autoref{eq:TR1_taylor_state}:
\begin{equation}
\label{eq:TR1W_higher_derivatives}
\begin{gathered}
\widehat{v}_G^{\mathrm{NL},(p)}(t^n)
=\sum_{\sigma=p}^{L}\omega_\sigma\,
\widehat{v}_{[\sigma]G}^{(p)}(t^n),\qquad p=1,\ldots,L,\\
\mathbf{C}_l=\frac{\mathbf{R}_n\,\widehat{\mathbf{V}}_G^{\mathrm{NL},(l-1)}(t^n)}{l!},
\qquad l=2,\ldots,m.
\end{gathered}
\end{equation}
Here $\widehat{\mathbf{V}}_G^{\mathrm{NL},(p)}(t^n)$ collects the $p$th derivatives of the reconstructed characteristic components.
The numerical flux is given by \autoref{eq:TR1_time_quadrature}.
\endgroup

\begin{figure}[!htbp]
\centering
\includegraphics[width=0.545\linewidth]{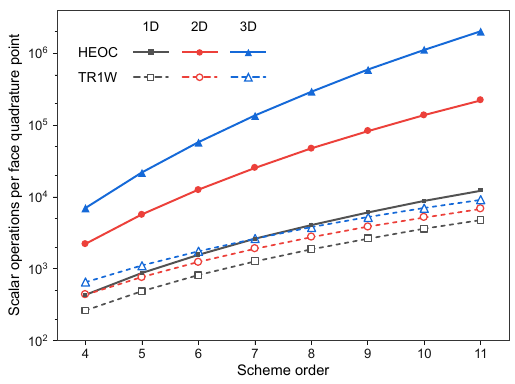}
\captionsetup{labelfont+={color=costrevision},textfont+={color=costrevision}}
\caption{Estimated arithmetic cost of time differentiation for the Euler equations. Solid and dashed lines denote HEOC and TR1W, respectively. The vertical axis is logarithmic.}
\label{fig:time_derivative_cost}
\end{figure}

{\color{costrevision}\hypersetup{linkcolor=costrevision,citecolor=costrevision}%
\noindent$\bullet$\enspace\textbf{Arithmetic cost of time differentiation.}
Repeated application of the CK procedure in HEOC generates mixed space--time derivatives and products of lower-order derivatives. The number of these terms grows rapidly with both the order of accuracy and the spatial dimension.
After start-up, ADER--TR1W evaluates only the first time derivative of the interface state at each face quadrature point and recovers the higher derivatives by one-dimensional reconstruction in time, irrespective of the spatial dimension.

Figure~\ref{fig:time_derivative_cost} compares the estimated numbers of scalar operations per face quadrature point for the Euler equations in one, two and three dimensions, for schemes of fourth to eleventh order.
At eleventh order, HEOC requires 9.14 times as many operations in three dimensions as in two and 164.33 times as many as in one. The corresponding factors for TR1W are only 1.34 and 1.92.}

\subsection{Spatial reconstruction strategy}
\label{subsec:spatial_reconstruction}

We use dimension-by-dimension finite-volume WENO reconstruction \cite{JIANG1996202,Titarev2004,ToroAderReview} to obtain the interface states and spatial derivatives required by ADER--TR1.
To control oscillations near strong shocks while reducing the cost of characteristic reconstruction, we reconstruct in characteristic variables normal to each face and in conservative variables along its tangential directions.

\noindent$\bullet$\enspace\textbf{Normal reconstruction:}
Consider an $x$-normal face $\Gamma=\Gamma_{i+\frac12,j}$ in two dimensions, with cell averages $\mathbf{Q}_{ij}^n$.
Let $\mathbf{L}_\Gamma^{\mathrm{rec}}$ and $\mathbf{R}_\Gamma^{\mathrm{rec}}=(\mathbf{L}_\Gamma^{\mathrm{rec}})^{-1}$ be the left and right eigenvector matrices of $\mathbf{A}_n(\widetilde{\mathbf{Q}}_\Gamma)$ at the Roe-averaged state $\widetilde{\mathbf{Q}}_\Gamma$ \cite{ROE1981357}, fixed over the normal stencil.
The superscript $\mathrm{rec}$ distinguishes this spatial basis from the basis at $\mathbf{Q}^\ast$ used for time reconstruction in \autoref{eq:TR1_characteristic_decomp}.
The left and right interface averages are
\[
\widehat{\mathbf{Q}}_{i+\frac12,j}^{L,R}
=\mathbf{R}_\Gamma^{\mathrm{rec}}\,
\mathcal{W}_x^{L,R}\!\left[\left\{\mathbf{L}_\Gamma^{\mathrm{rec}}\mathbf{Q}_{sj}^n\right\}_s\right],
\]
where $\mathcal{W}_x^{L,R}$ denotes one-dimensional finite-volume WENO reconstruction from the left or right cell to $x_{i+\frac12}$, applied to each characteristic component, and $s$ runs over the corresponding stencil.
After projection back to conservative variables, these quantities retain the average over $[y_{j-\frac12},y_{j+\frac12}]$.

\noindent$\bullet$\enspace\textbf{Transverse reconstruction:}
Component-wise WENO reconstruction of the interface averages gives the states at each face node $\mathbf{x}_G=(x_{i+\frac12},y_G)$:
\[
\mathbf{Q}_{L,R}
=\mathcal{W}_y\!\left[\left\{\widehat{\mathbf{Q}}_{i+\frac12,s}^{L,R}\right\}_s\right](y_G),
\]
where $\mathcal{W}_y$ reconstructs each conservative component along $y$.
Normal derivatives are obtained from the normal reconstruction polynomials and interpolated transversely in conservative variables; tangential derivatives are obtained by differentiating the transverse polynomials.
These values and derivatives supply the data in \autoref{eq:TR1_data_extraction_unsplit_3d}.
In three dimensions, the normal reconstruction retains averages in both tangential directions, followed by successive component-wise reconstructions to the face nodes.
The coordinate roles are permuted for the other face orientations.

\begin{figure}[!htbp]
\centering
\includegraphics[width=0.485\linewidth]{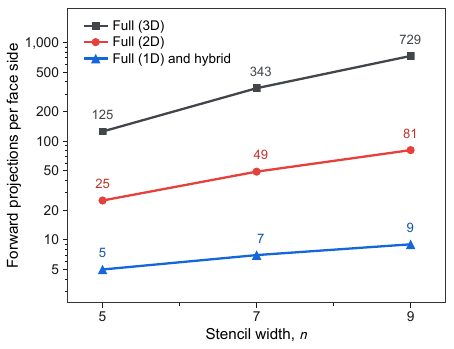}
\captionsetup{labelfont+={color=costrevision},textfont+={color=costrevision}}
\caption{Mean number of forward characteristic projections per face side. Hybrid reconstruction in all three dimensions coincides with fully characteristic reconstruction in one dimension.}
\label{fig:hybrid_projections}
\end{figure}

{\color{costrevision}\hypersetup{linkcolor=costrevision,citecolor=costrevision}%
\noindent$\bullet$\enspace\textbf{Computational cost and data reuse.}
In fully characteristic reconstruction, the eigenvector matrices are evaluated at the target interface and held fixed over the entire multidimensional stencil. Neighbouring interfaces with different characteristic bases therefore require separate characteristic projections, smoothness indicator evaluations and normal reconstructions, even when their normal stencils coincide. The proposed hybrid strategy removes this dependence on the characteristic basis of the target interface by transforming the results of each normal reconstruction back to conservative variables before transverse reconstruction. The resulting face averages can be stored and reused at neighbouring interfaces. In three dimensions, the intermediate line averages obtained after the first transverse reconstruction can likewise be reused in the other transverse direction.

Consider a reconstruction stencil of width $n$ in each of $d$ spatial dimensions. Fully characteristic reconstruction requires $n^{d-1}$ normal WENO reconstructions per face side. Each involves projecting $n$ cell states into characteristic space, giving a total of $n^d$ forward characteristic projections. With the hybrid strategy, the result of each normal reconstruction can be shared by $n^{d-1}$ neighbouring faces. With full reuse in the grid interior, only one normal WENO reconstruction and one set of smoothness indicators are therefore required, on average, per face side. Figure~\ref{fig:hybrid_projections} compares the number of forward characteristic projections required by the two strategies. The hybrid strategy reduces the mean number of projections per face side from $n^d$ to $n$, irrespective of the spatial dimension. For WENO7 in three dimensions, for example, the number of normal reconstructions decreases from 49 to 1 and that of forward characteristic projections from 343 to 7. The computational savings increase with both stencil width and spatial dimension.}

\subsection{The EVILIN Approximate Riemann Solver}
\label{subsec:EVILIN_3D}

We use the EVILIN solver \cite{EVILIN} to compute the leading interface state $\mathbf{Q}^\ast(\mathbf{x}_G,t^n)$ in \autoref{eq:TR1_leading_term_3d}.
EVILIN first evolves the initial data through the nonlinear conservation laws and then solves a linearised Riemann problem.
This explicit construction incorporates nonlinear evolution while retaining a closed-form solution, avoiding iterative root-finding and making it well suited to GPU implementation.

\noindent$\bullet$\enspace\textbf{Data evolution:}
At each face quadrature point $\mathbf{x}_G\in\Gamma$, let $\mathbf{Q}_L^0$ and $\mathbf{Q}_R^0$ denote the reconstructed left and right states at $t=t^n$.
For a prescribed local Courant number $0<C\le1$, the evolution time step $\Delta t_{\mathrm{loc}}$ is selected using the wave speeds of these two states and the normal cell width $\Delta n$ \cite{EVILIN}.

The evolution uses a GFORCE flux that blends the Lax--Wendroff flux \cite{LF} and the FORCE flux \cite{FORCE}.
Writing $\mathbf{F}_n(\mathbf{Q})=\mathcal{F}(\mathbf{Q})\cdot\mathbf{n}_\Gamma$, we define
\begin{equation}
\mathbf{F}_L=\mathbf{F}_n(\mathbf{Q}_L^0),\qquad
\mathbf{F}_R=\mathbf{F}_n(\mathbf{Q}_R^0).
\end{equation}
The Lax--Wendroff intermediate state and flux are
\begin{gather}
\label{eq:EVILIN_LW_state_3D}
\mathbf{Q}^{LW}
=
\frac12\left(\mathbf{Q}_L^0+\mathbf{Q}_R^0\right)
-\frac12\frac{\Delta t_{\mathrm{loc}}}{\Delta n}\left(\mathbf{F}_R-\mathbf{F}_L\right),\\
\label{eq:EVILIN_LW_flux_3D}
\mathbf{F}^{LW}
=\mathbf{F}_n(\mathbf{Q}^{LW}).
\end{gather}
The FORCE and GFORCE fluxes follow as
\begin{equation}
\label{eq:EVILIN_FORCE_flux_3D}
\mathbf{F}^{FO}
=
\frac14\left[
\mathbf{F}_L+2\mathbf{F}^{LW}+\mathbf{F}_R
-\frac{\Delta n}{\Delta t_{\mathrm{loc}}}\left(\mathbf{Q}_R^0-\mathbf{Q}_L^0\right)
\right].
\end{equation}
\begin{equation}
\label{eq:EVILIN_GFORCE_flux_3D}
\mathbf{F}^{GF}
=
\theta\,\mathbf{F}^{LW}+(1-\theta)\,\mathbf{F}^{FO},
\qquad
\theta=\frac{1-C}{1+C}.
\end{equation}

The evolved states are
\begin{equation}
\label{eq:EVILIN_evolved_states_3D}
\widehat{\mathbf{Q}}_L
=
\mathbf{Q}_L^0-\frac{\Delta t_{\mathrm{loc}}}{\Delta n}\left(\mathbf{F}^{GF}-\mathbf{F}_L\right),
\qquad
\widehat{\mathbf{Q}}_R
=
\mathbf{Q}_R^0-\frac{\Delta t_{\mathrm{loc}}}{\Delta n}\left(\mathbf{F}_R-\mathbf{F}^{GF}\right).
\end{equation}

\noindent$\bullet$\enspace\textbf{Linearised Riemann solution:}
We convert the evolved states to primitive variables,
\[
\widehat{\mathbf{W}}_{L,R}
=
\left(\widehat{\rho}_{L,R},\widehat{u}_{L,R},\widehat{v}_{L,R},\widehat{w}_{L,R},\widehat{p}_{L,R}\right)^\top.
\]

We freeze the primitive-variable Jacobian at their arithmetic mean.
For a Cartesian face, the normal velocity is
\begin{equation}
\label{eq:EVILIN_normal_velocity_3D}
\widehat{u}_{n}=
\begin{cases}
\widehat{u}, & \mathbf{n}_\Gamma=\mathbf{e}_x,\\
\widehat{v}, & \mathbf{n}_\Gamma=\mathbf{e}_y,\\
\widehat{w}, & \mathbf{n}_\Gamma=\mathbf{e}_z,
\end{cases}
\end{equation}
The density, pressure and sound speed at the mean state are
\begin{equation}
\label{eq:EVILIN_means_3D}
\bar{\rho}=\frac12(\widehat{\rho}_L+\widehat{\rho}_R),\qquad
\bar{p}=\frac12(\widehat{p}_L+\widehat{p}_R),\qquad
\bar{c}=\sqrt{\gamma \bar{p}/\bar{\rho}},
\end{equation}
and the coefficients
\begin{equation}
\label{eq:EVILIN_C1C2_3D}
C_1=\bar{\rho}\bar{c},\qquad C_2=\frac{\bar{\rho}}{\bar{c}}.
\end{equation}
The linearised star-region normal velocity and pressure are then
\begin{equation}
\label{eq:EVILIN_star_un_p_3D}
u_n^\ast
=
\frac12(\widehat{u}_{n,L}+\widehat{u}_{n,R})
-\frac{1}{2C_1}\left(\widehat{p}_R-\widehat{p}_L\right),
\qquad
p^\ast
=
\frac12(\widehat{p}_L+\widehat{p}_R)
-\frac{C_1}{2}\left(\widehat{u}_{n,R}-\widehat{u}_{n,L}\right),
\end{equation}
with star densities
\begin{equation}
\label{eq:EVILIN_star_rho_3D}
\rho_L^\ast = \widehat{\rho}_L + (\widehat{u}_{n,L}-u_n^\ast)\,C_2,
\qquad
\rho_R^\ast = \widehat{\rho}_R + (u_n^\ast-\widehat{u}_{n,R})\,C_2.
\end{equation}
Only the normal velocity component is replaced by $u_n^\ast$; the transverse velocity components are left unchanged. Thus the two star states in Cartesian primitive variables are
\begin{equation}
\label{eq:EVILIN_star_states_3D}
\widehat{\mathbf{W}}_{L,R}^{\ast}
=
\begin{cases}
(\rho_{L,R}^\ast,\ u_n^\ast,\ \widehat{v}_{L,R},\ \widehat{w}_{L,R},\ p^\ast)^\top, & \mathbf{n}_\Gamma=\mathbf{e}_x,\\
(\rho_{L,R}^\ast,\ \widehat{u}_{L,R},\ u_n^\ast,\ \widehat{w}_{L,R},\ p^\ast)^\top, & \mathbf{n}_\Gamma=\mathbf{e}_y,\\
(\rho_{L,R}^\ast,\ \widehat{u}_{L,R},\ \widehat{v}_{L,R},\ u_n^\ast,\ p^\ast)^\top, & \mathbf{n}_\Gamma=\mathbf{e}_z.
\end{cases}
\end{equation}

\noindent$\bullet$\enspace\textbf{Interface sampling:}
With $\bar{u}_n=\tfrac12(\widehat{u}_{n,L}+\widehat{u}_{n,R})$, the three distinct wave speeds are
\begin{equation}
\label{eq:EVILIN_lambdas_3D}
\lambda_-=\bar{u}_n-\bar{c},\qquad \lambda_0=\bar{u}_n,\qquad \lambda_+=\bar{u}_n+\bar{c}.
\end{equation}
The acoustic waves travel at $\lambda_-$ and $\lambda_+$, while $\lambda_0$ is a triple eigenvalue associated with the contact wave and two shear waves.
We sample the linearised similarity solution at zero to obtain
\begin{equation}
\label{eq:EVILIN_sampling_3D}
\mathbf{W}_{LR}(0)=
\begin{cases}
\widehat{\mathbf{W}}_L, & \lambda_-\ge 0,\\
\widehat{\mathbf{W}}_L^\ast, & \lambda_-<0\ \text{and}\ \lambda_0\ge 0,\\
\widehat{\mathbf{W}}_R^\ast, & \lambda_0<0\ \text{and}\ \lambda_+\ge 0,\\
\widehat{\mathbf{W}}_R, & \lambda_+<0,
\end{cases}
\end{equation}
and return the corresponding conservative interface state
\begin{equation}
\label{eq:EVILIN_return_state_3D}
\mathbf{Q}^\ast(\mathbf{x}_G,t^n)
\equiv \mathbf{Q}_{LR}(0)
=
\mathbf{Q}\!\left(\mathbf{W}_{LR}(0)\right).
\end{equation}

\subsection{Time-step selection and multidimensional CFL numbers}
\label{sec:cfl_selection}

All simulations employ an explicit update, which imposes a Courant--Friedrichs--Lewy (CFL) restriction on the time step $\Delta t$. Unless otherwise specified, we follow Dematt\`e \emph{et al.}~\cite{Dematte2019,Dematte2026Systems} and apply a safety factor of 0.9 to the empirical one-dimensional non-linear stability limit, $\mathrm{CFL}^{\max}_{\mathrm{TR1}}(J)$, combined with a conservative dimensional scaling for $d \in \{2, 3\}$ space dimensions:
\begin{equation}
\mathrm{CFL}_{d}(J) = 0.9\,\frac{\mathrm{CFL}^{\max}_{\mathrm{TR1}}(J)}{d}.
\label{eq:cfl_md}
\end{equation}
Consistently with~\cite{Dematte2019,Dematte2026Systems}, we restrict our analysis to schemes of global order $J \ge 3$. The default multidimensional CFL numbers are summarised in \autoref{tab:cfl_md_tr1}.

In all tests, the time step is computed dynamically as
\begin{equation}
\Delta t = \mathrm{CFL}_{d}(J)\,\frac{\min(\Delta x, \Delta y, \Delta z)}{S_{\max}},
\label{eq:dt_md}
\end{equation}
where $S_{\max}$ denotes the maximum signal speed over the computational domain at the current time step. In two dimensions, the spatial minimum trivially reduces to $\min(\Delta x, \Delta y)$.

\begin{table}[H]
\centering
\begin{tabular}{c c c c}
\hline
$J$ & $\mathrm{CFL}^{\max}_{\mathrm{TR1}}(J)$ (1D) & $\mathrm{CFL}_{2\mathrm{D}}(J)$ default & $\mathrm{CFL}_{3\mathrm{D}}(J)$ default \\
\hline
3 & 0.76 & 0.3420 & 0.2280 \\
4 & 0.57 & 0.2565 & 0.1710 \\
5 & 0.44 & 0.1980 & -- \\
\hline
\end{tabular}
\caption{Default multidimensional CFL numbers for the ADER--TR1 schemes. Base one-dimensional non-linear stability limits, $\mathrm{CFL}^{\max}_{\mathrm{TR1}}(J)$, are taken from Dematt\`e \emph{et al.}~\cite{Dematte2019,Dematte2026Systems}.}
\label{tab:cfl_md_tr1}
\end{table}

\section{GPU Implementation and Parallelisation Strategy}
\label{sec:implementation}

The GPU implementation follows the pointwise ADER--TR construction of Section~\ref{subsec:TR_Implementation}.
A CPU reference uses the same discretisation and shared local numerical routines for verification and CPU--GPU performance comparisons.

\subsection{Computational Platform}
\label{sec:device}
Unless otherwise stated, all numerical experiments and performance measurements use the same computational platform.
The CPU baseline is obtained on a 32-core Intel Xeon Platinum 8352V processor, and the GPU computations use NVIDIA A800 GPUs with 80~GB of device memory per GPU.
This platform is used for the single-GPU comparisons, multi-GPU scaling tests and large-scale simulations.

\subsection{Single-GPU Implementation}
\label{subsec:single_gpu}

The conserved variables are stored in a structure-of-arrays layout, allowing neighbouring threads to access consecutive entries of each component.
\autoref{ADER-TR-2D-Flow} illustrates the workflow for $x$-normal faces in two dimensions.
Normal reconstruction is followed by transverse reconstruction and flux evaluation at each face quadrature node $\mathbf{x}_G$.
Face orientations are processed successively, and a separate kernel combines all directional fluxes in the conservative update of \autoref{eq:fvm_update_3d}.
In three dimensions, the normal stage is followed by reconstruction in both tangential directions, as described in Section~\ref{subsec:spatial_reconstruction}.

\begin{table}[htbp]
\centering
\begingroup
\small
\setlength{\tabcolsep}{4pt}
\renewcommand{\arraystretch}{1.05}
\newcommand{\workflowpair}[2]{#1 & $#2$ & $#2$\\[0pt]}
\newcommand{\workflowstage}[1]{&\multicolumn{2}{c}{\rule{0pt}{2.8ex}\textbf{#1}}\\[0pt]}
\begin{tabular}{@{}>{\raggedright\arraybackslash}m{0.18\textwidth}
>{\centering\arraybackslash}m{\dimexpr0.41\textwidth-8pt\relax}
>{\centering\arraybackslash}m{\dimexpr0.41\textwidth-8pt\relax}@{}}
\toprule
\textbf{Operation} & \textbf{Block $b$} & \textbf{Block $b+1$}\\
\midrule
\workflowstage{Kernel 1: Normal characteristic reconstruction}
Shared stencil & $\{\mathbf{Q}_{ij}^{n}\}_{(i,j)\in\widetilde{\mathcal{B}}_b}$ & $\{\mathbf{Q}_{ij}^{n}\}_{(i,j)\in\widetilde{\mathcal{B}}_{b+1}}$\\[0pt]
\workflowpair{Characteristic WENO}{\mathbf{Q}\xrightarrow{\mathbf{L}_{\Gamma}^{\mathrm{rec}}}\mathbf{w}\xrightarrow{\mathrm{WENO}_x}\widehat{\mathbf{w}}^{L,R}\xrightarrow{\mathbf{R}_{\Gamma}^{\mathrm{rec}}}\widehat{\mathbf{Q}}^{L,R}}
\workflowpair{Values and derivatives}{\widehat{\mathbf{Q}}^{L,R},\quad\widehat{\partial_x\mathbf{Q}}^{L,R}}
\midrule
\workflowstage{Kernel 2: Transverse reconstruction at face quadrature nodes}
\workflowpair{Shared-memory input}{\{\widehat{\mathbf{Q}}^{L,R},\,\widehat{\partial_x\mathbf{Q}}^{L,R}\}_{y\text{-stencil}}}
\workflowpair{Component-wise WENO}{\widehat{\mathbf{Q}}^{L,R}\longrightarrow\mathbf{Q}_{L,R},\;(\partial_y\mathbf{Q})_{L,R}}
\workflowpair{Normal derivatives}{\widehat{\partial_x\mathbf{Q}}^{L,R}\longrightarrow(\partial_x\mathbf{Q})_{L,R}}
\workflowpair{Pointwise output}{\mathbf{Q}_{L,R}(\mathbf{x}_G),\quad(\nabla\mathbf{Q})_{L,R}(\mathbf{x}_G)}
\midrule
\workflowstage{Kernel 3: Local GRP, time reconstruction and flux evaluation}
\workflowpair{Leading state}{(\mathbf{Q}_L,\mathbf{Q}_R)\xrightarrow{\mathrm{EVILIN}}\mathbf{Q}^{\ast}}
\workflowpair{Derivative Riemann solves}{\begin{gathered}\bigl((\partial_\xi\mathbf{Q})_L,(\partial_\xi\mathbf{Q})_R\bigr)\xrightarrow{\mathcal{R}_D}(\partial_\xi\mathbf{Q})^\ast,\\[-2pt]\xi=x,y\end{gathered}}
\workflowpair{First-order CK relation}{\begin{aligned}(\partial_t\mathbf{Q})^\ast={}&-\mathbf{A}(\mathbf{Q}^\ast)(\partial_x\mathbf{Q})^\ast\\[-2pt]&-\mathbf{B}(\mathbf{Q}^\ast)(\partial_y\mathbf{Q})^\ast\end{aligned}}
\workflowpair{Time reconstruction}{\mathbf{Q}^\ast,\;\{\partial_t\mathbf{Q}(\mathbf{x}_G,t^{n-k}_+)\}_{k=0}^{m-1}\longrightarrow\mathbf{J}_G(\tau)}
\workflowpair{Temporal quadrature}{\widehat{\mathbf{F}}_G=\displaystyle\sum_{\theta=1}^{N_t}\omega_\theta\,\mathbf{F}\!\left(\mathbf{J}_G(\gamma_\theta\Delta t)\right)}
\workflowpair{Flux and history output}{\widehat{\mathbf{F}}_G,\quad\partial_t\mathbf{Q}(\mathbf{x}_G,t^n_+)}
\midrule
\workflowstage{Kernel 4: Multidimensional conservative update}
\workflowpair{Flux difference}{\mathbf{Q}_{ij}^{n},\;\{\widehat{\mathbf{F}}_\Gamma\}_{\Gamma\subset\partial\Omega_{ij}}\longrightarrow\mathbf{Q}_{ij}^{n+1}}
\workflowpair{Primitive variables}{\mathbf{Q}_{ij}^{n+1}\longrightarrow(\rho,u,v,p)_{ij}^{n+1}}
\bottomrule
\end{tabular}
\endgroup
\caption{GPU workflow for the two-dimensional ADER--TR update at $x$-normal faces. The stencil tile $\widetilde{\mathcal{B}}_b$ includes the halo of block $b$. Kernels~2 and~3 repeat for each face quadrature node, reusing the work arrays. Kernel~3 accumulates the spatially weighted contribution of $\widehat{\mathbf{F}}_G$ to the face flux; Kernel~4 combines all face orientations. The columns show two illustrative blocks within each kernel launch.}
\label{ADER-TR-2D-Flow}
\end{table}

Thread blocks load stencil tiles, including their halo cells, into shared memory.
The same stencil data supply the reconstructed interface values and the required spatial derivatives.

\textcolor{costrevision}{The normal and transverse reconstructions run in separate kernels. Each kernel loads halo cells into shared memory only along the reconstruction direction.}
Fusing the fully characteristic stages to keep their interface-dependent intermediates local requires halos in both directions and increases shared-memory and register demands.
Our separated kernels reduce duplicated halo loads and keep the local working set small.
The intermediate work arrays are further reused as the quadrature nodes and face orientations are processed in sequence.

Each flux thread then computes the leading state $\mathbf{Q}^\ast$, couples the spatial derivatives and obtains $\partial_t\mathbf{Q}(\mathbf{x}_G,t^n_+)$ through the first-order CK relation.
Using the stored history, it constructs $\mathbf{J}_G(\tau)$, evaluates the temporal quadrature and accumulates the contribution to the face flux.
The current first time derivative is written back for subsequent steps.
Keeping these operations within one kernel avoids separate global-memory arrays for the temporal intermediates.
TR further avoids high-order CK recursion and its large set of temporary quantities.

\begin{figure}[htbp]
\centering
\includegraphics[width=0.89\textwidth,trim=46.50bp 103.75bp 31.25bp 97.50bp,clip]{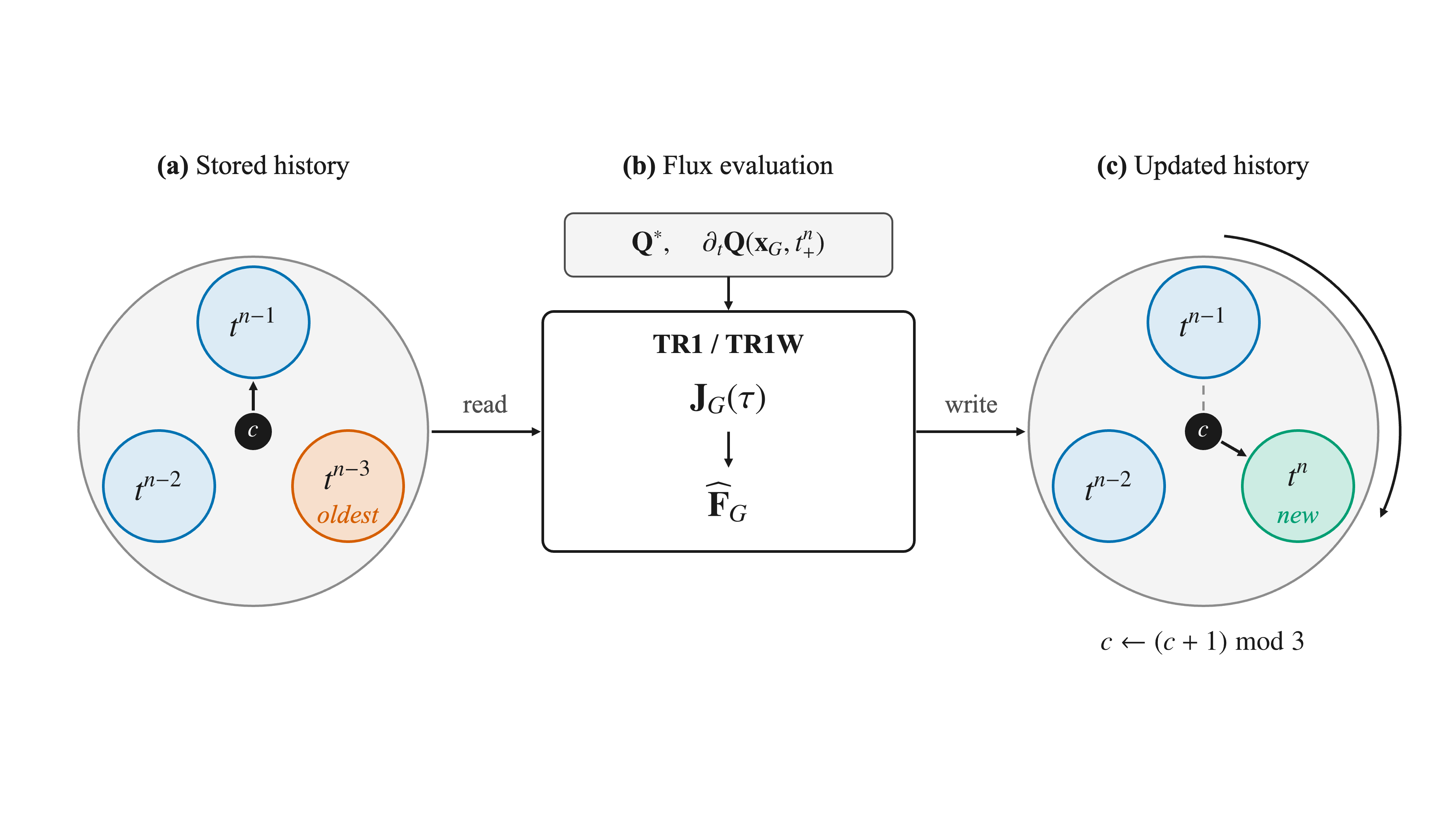}
\caption{Cyclic time-history storage for fifth-order ADER--TR1W. (a) Three fixed slots hold first time derivatives at the preceding time levels. (b) The stored history and current interface data determine $\mathbf{J}_G(\tau)$ and the time-averaged flux $\widehat{\mathbf{F}}_G$. (c) The current derivative replaces the oldest entry after it has been read; the cyclic index $c$ selects the device pointers for the updated slot. Each slot represents component arrays over local faces for one face orientation and quadrature node.}
\label{fig:tr_history_ring}
\end{figure}

The time history required by the flux kernel remains in device memory throughout the computation.
\texttt{TimeBufferGPU} preallocates component arrays for each stored time level, separately for each face orientation and quadrature node.
A cyclic index selects the device pointers passed to the flux kernel for history access and output.
Slot rotation updates only the index and pointer selection; after the old values have been read, the current derivative overwrites the oldest slot.
This pointer-based access reuses the allocated arrays without shifting or copying entire history fields.
An initial HEOC phase supplies the history before TR updates begin.
\autoref{fig:tr_history_ring} illustrates this storage cycle for fifth-order ADER--TR1W, using three stored past derivatives together with the current derivative.

For time-step selection, the maximum signal speed is first reduced within warps and thread blocks on the GPU.
Only the block maxima are transferred to the host for the final local reduction and evaluation of the CFL condition in Section~\ref{sec:cfl_selection}.
The solution fields remain in device memory during this calculation.

\subsection{CPU--GPU Reproducibility}
\label{subsec:cpu_gpu_reproducibility}

Both implementations use double precision and share host--device functions for the local numerical operations, including characteristic reconstruction, EVILIN, the derivative Riemann solves and the first-order CK relation.
The shared routines preserve the local arithmetic structure across the two execution paths.

The compilation settings in \autoref{tab:compiler_flags_reproducibility} retain \texttt{-O3} optimisation while disabling fused multiply--add contraction and fast-math transformations and retaining full-precision division and square root.
With shared numerical routines and these floating-point settings, the complete CPU and GPU solution fields are bitwise identical for every method and order included in our reproducibility tests.
The density statistics in Tables~\ref{tab:cpu_gpu_error_riemann} and~\ref{tab:cpu_gpu_error_3d_riemann} illustrate this agreement in two and three dimensions.
The timing comparisons therefore measure the cost of producing the same numerical solution on the two architectures.

\begin{table}[htbp]
\centering
\small
\setlength{\tabcolsep}{12pt}
\renewcommand{\arraystretch}{1.1}
\begin{tabular}{cp{0.68\linewidth}}
\hline
Implementation & Compiler options \\
\hline
CPU & \texttt{-O3}, \texttt{-ffp-contract=off}, \texttt{-fno-fast-math} \\
GPU & \texttt{-O3}, \texttt{-{}-fmad=false}, \texttt{-prec-div=true}, \texttt{-prec-sqrt=true} \\
\hline
\end{tabular}
\caption{Floating-point compilation settings used for the CPU--GPU reproducibility tests.}
\label{tab:compiler_flags_reproducibility}
\end{table}

\subsection{Multi-GPU Parallelisation}
\label{sec:multi_gpu_parallelization}

\begin{figure}[htbp]
\centering
\includegraphics[width=0.915\textwidth,trim=25.25bp 58.00bp 23.50bp 29.00bp,clip]{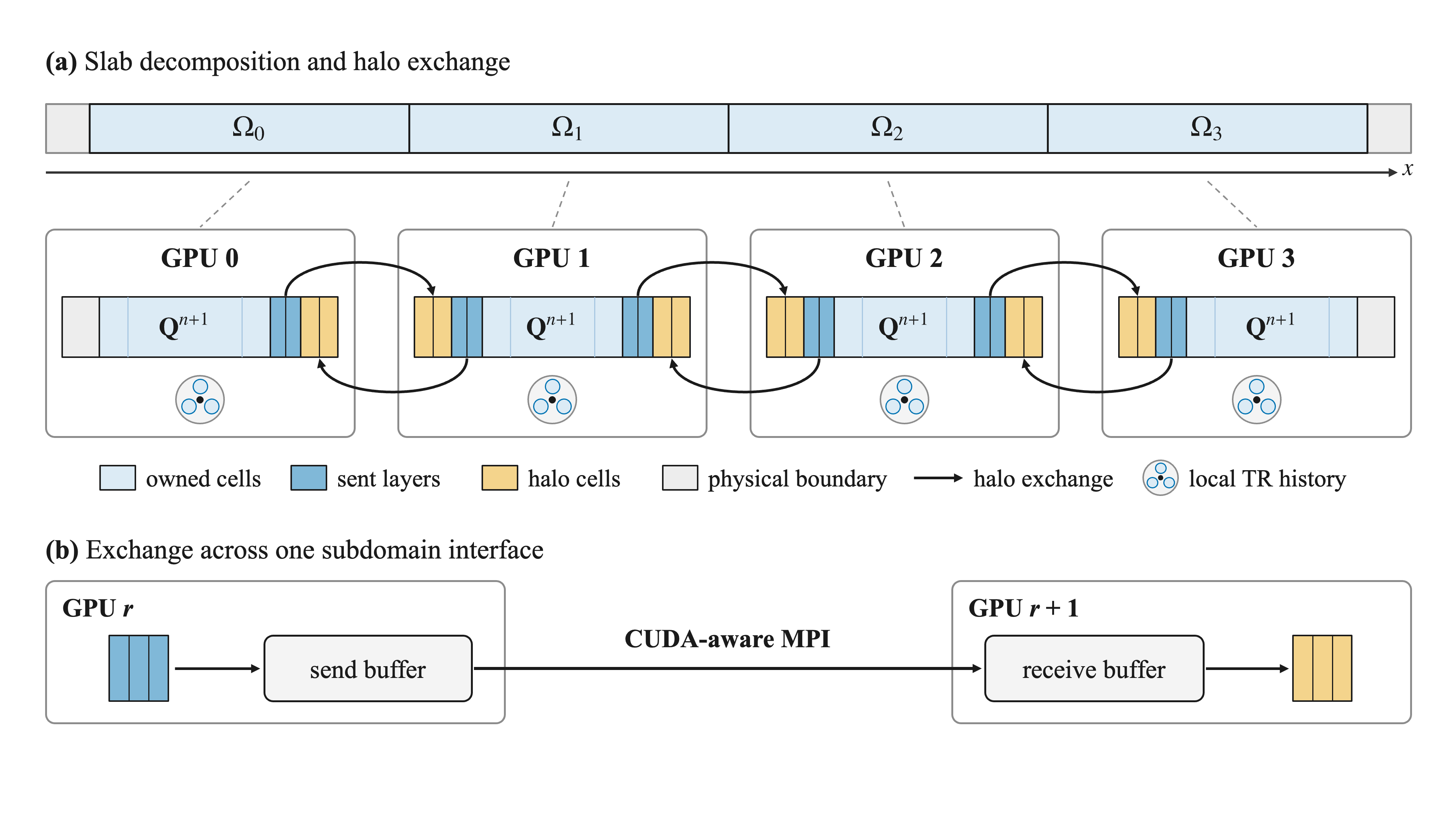}
\caption{Multi-GPU decomposition and halo exchange. (a) Four $x$-direction slabs share the same transverse extent. The overlapping colours show the halo coverage of neighbouring local arrays; grey regions indicate physical boundaries (BC). Updated conserved variables are exchanged between neighbours, while each GPU retains its own TR history. (b) Exchange across one interface: device-side packing, CUDA-aware MPI transfer between device buffers and unpacking into the receiving halo. The reverse exchange is analogous.}
\label{fig:multi_gpu_slab}
\end{figure}

The mesh is distributed over GPUs by an $x$-direction slab decomposition, with one MPI rank per GPU.
Each owned subdomain $\Omega_r$ spans the full transverse extent and is extended by left and right halo layers, as shown in \autoref{fig:multi_gpu_slab}(a).
Adjacent local arrays overlap through these halo extensions while retaining the same transverse alignment.
Each rank communicates with at most two neighbours, keeping the exchange confined to planar halo layers and avoiding inter-rank edge and corner exchanges.

After each complete TR update, the updated conserved variables are packed into contiguous device buffers, passed directly to non-blocking CUDA-aware MPI calls and unpacked into the receiving halo layers once communication completes; see \autoref{fig:multi_gpu_slab}(b).
The send and receive buffers are allocated on first use and reused thereafter.
TR history derivatives are stored and updated locally on each GPU, so extending the temporal history adds local storage without additional history communication.

To select a common time step, an \texttt{MPI\_Allreduce} combines the rank-local maximum signal speeds obtained by the reduction described above.
This collective exchanges one double-precision scalar per rank, while the flow fields and time histories remain distributed across the GPUs.

\section{Two-Dimensional Numerical Tests and Performance Analysis}
\label{sec:2d_tests}

{\color{revisiontext}\hypersetup{linkcolor=revisiontext}%
In this section, we present numerical results for the ADER--TR methods developed in this work, from third to fifth order of accuracy, on multi-GPU architectures.
The methods are assessed on a series of two-dimensional benchmark test problems in terms of accuracy, shock-capturing robustness and computational efficiency.
The ADER--TR methods use the standard TR1 formulation at third order and the nonlinear weighted TR1W formulation at fourth and fifth order, in conjunction with WENO reconstruction performed using the hybrid characteristic strategy discussed in Section~\ref{subsec:spatial_reconstruction}.
First, we validate the hybrid reconstruction strategy and examine the convergence of the schemes under mesh refinement.
Then, we demonstrate the ability of the methods to resolve complex wave interactions and assess their performance and scalability on multi-GPU systems.
Except for the vortex test in Section~\ref{subsec:isentropic_vortex} and the reproducibility tests in Section~\ref{subsec:bitwise_agreement}, CPU runs in this section use a single process with 32 OpenMP threads on the processor described in Section~\ref{sec:device}.}

\subsection{Assessment of the Hybrid Reconstruction Strategy}
\label{subsec:hybrid_assessment}

We compare three spatial reconstructions within fourth-order ADER--TR1W: component-wise conservative (WENO-Cons), hybrid characteristic (WENO-Hybrid), and fully characteristic (WENO-Char).
The comparison assesses shock resolution, oscillation control and computational cost.

{\color{revisiontext}\hypersetup{citecolor=revisiontext}%
We solve the circular Sod explosion problem~\cite{Toro:1992a,ToroRiemannSolvers} on $\Omega=[-1,1]^2$ with transmissive boundary conditions and $\gamma=1.4$.}
The initial data are
\begin{equation}
\label{eq:pe_initial_data}
(\rho,u,v,p)=
\begin{cases}
(1,0,0,1), & r<0.4,\\
(0.125,0,0,0.1), & r\ge 0.4,
\end{cases}
\qquad r=\sqrt{x^{2}+y^{2}}.
\end{equation}

All three variants use the CPU implementation on a uniform $500\times 500$ grid and are advanced to $t=0.25$.
{\color{revisiontext}\hypersetup{citecolor=revisiontext}%
For comparison with the numerical profiles along $y=0$, $x\in[0,1]$, we solve the one-dimensional radial Euler equations with the geometric source terms given by Toro~\cite{ToroRiemannSolvers}.
We compute this reference solution using the MUSCL--Hancock scheme on 10,000 uniform radial cells over $0\le r\le1$.}

\begin{figure}[!htbp]
\centering
\resizebox{0.88\textwidth}{!}{\includegraphics[width=\textwidth]{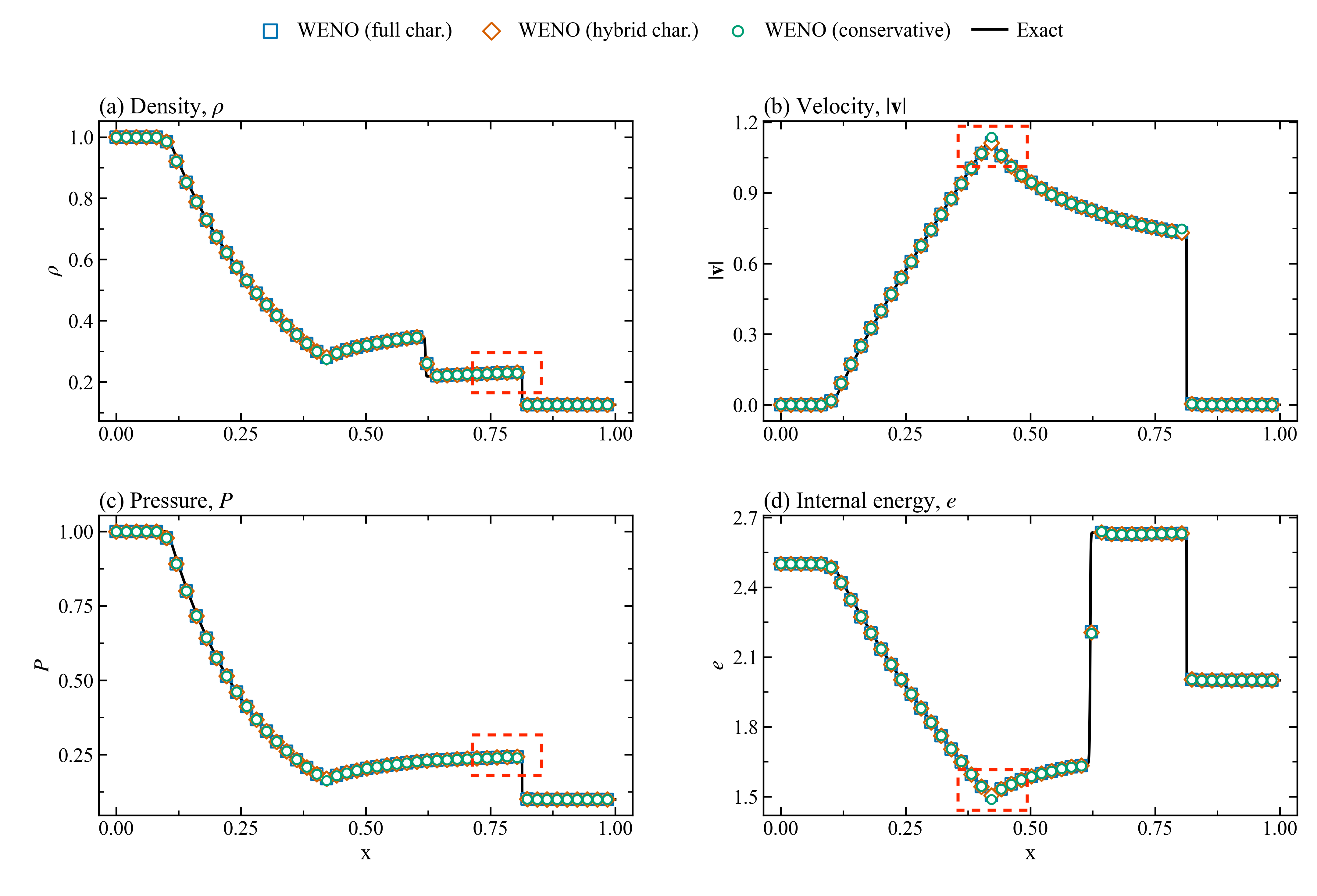}\referencelegend}
\caption{\textcolor{revisiontext}{Circular Sod explosion problem} at $t=0.25$ on a $500\times 500$ grid: density, velocity magnitude, pressure and specific internal energy along $y=0$, $x\in[0,1]$.
WENO-Cons, WENO-Hybrid and WENO-Char are compared with the \reviewchange{reference solution}; every fifth numerical sample is shown.
The red dashed boxes mark the regions magnified in \autoref{fig:pe_zoom}.}
\label{fig:pe_overview}
\par\medskip
\nextfloat
\resizebox{0.88\textwidth}{!}{\includegraphics[width=\textwidth]{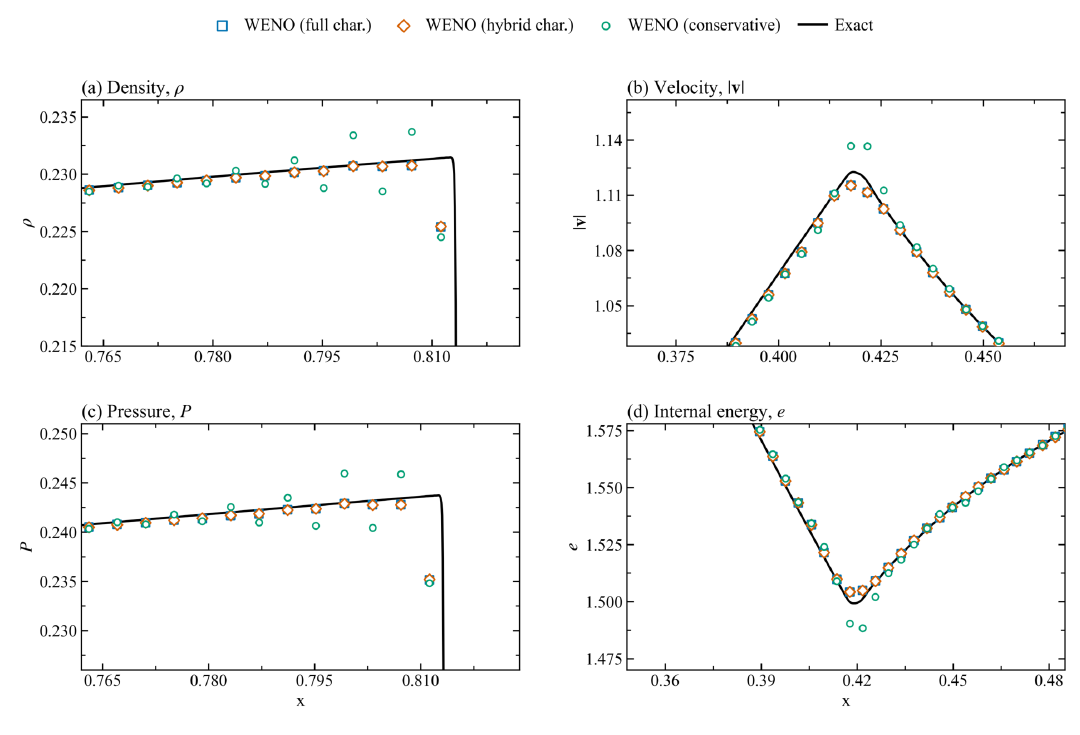}\referencelegend}
\caption{Magnified profiles from \autoref{fig:pe_overview}, showing all numerical samples in the selected regions.
WENO-Hybrid and WENO-Char closely follow the \reviewchange{reference solution} and suppress the oscillations visible in WENO-Cons.}
\label{fig:pe_zoom}
\end{figure}

\autoref{fig:pe_overview} shows the density, velocity magnitude, pressure and specific internal energy, with every fifth numerical sample plotted for clarity.
All three reconstructions capture the main wave pattern.

The magnified profiles in \autoref{fig:pe_zoom} show that WENO-Hybrid and WENO-Char give nearly indistinguishable results and closely follow the \reviewchange{reference solution}.
Both resolve the shock and contact discontinuity sharply, while WENO-Cons exhibits visible spurious oscillations near steep gradients.

The CPU wall-clock times are reported in \autoref{tab:pe_runtime}.
WENO-Hybrid reduces the runtime by $35.6\%$ relative to WENO-Char and costs only $3.4\%$ more than WENO-Cons.
The hybrid strategy therefore delivers the shock resolution and oscillation control of full characteristic reconstruction at nearly the cost of component-wise reconstruction.

\begin{table}[!htbp]
\centering
\begin{tabular}{l c}
\toprule
Reconstruction strategy & CPU time (ms) \\
\midrule
WENO-Char   & $7.06\times 10^{4}$ \\
WENO-Hybrid & $4.55\times 10^{4}$ \\
WENO-Cons   & $4.40\times 10^{4}$ \\
\bottomrule
\end{tabular}
\caption{CPU wall-clock time to reach $t=0.25$ in the \textcolor{revisiontext}{circular Sod explosion test} using fourth-order ADER--TR1W on a $500\times 500$ grid.}
\label{tab:pe_runtime}
\end{table}

\subsection{Smooth Isentropic Vortex}
\label{subsec:isentropic_vortex}

{\color{revisiontext}\hypersetup{linkcolor=revisiontext,citecolor=revisiontext}%
We use the smooth isentropic vortex~\cite{SHI2002108,TitarevToro2006,TitarevToro2005,vortx2,vortx4,vortex3} to compare the accuracy and computational cost of third-, fourth- and fifth-order ADER--TR and ADER--HEOC.
At each order, the two schemes use the same WENO reconstruction, EVILIN Riemann solver and CFL number.
ADER--TR uses one HEOC--EVILIN step to initialise the interface history at third order, two at fourth order and three at fifth order. The ADER--HEOC comparison scheme uses HEOC--EVILIN at every time step.
We use EVILIN in all subsequent numerical tests.}
Following~\cite{Spiegel:2015a}, we solve the two-dimensional Euler
system on the periodic domain $\Omega=[-10,10]^2$ with $\gamma=1.4$.

The initial condition is a unit uniform
flow perturbed by an isentropic vortex of strength $\epsilon=5$,
\begin{equation}
\begin{aligned}
u(x,y,0) &= 1-\frac{\epsilon}{2\pi}e^{\tfrac12(1-r^{2})}\,y,\\
v(x,y,0) &= 1+\frac{\epsilon}{2\pi}e^{\tfrac12(1-r^{2})}\,x,\\
T(x,y,0) &= 1-\frac{(\gamma-1)\epsilon^{2}}{8\gamma\pi^{2}}e^{1-r^{2}},\qquad r^{2}=x^{2}+y^{2},
\end{aligned}
\label{eq:iv_ic}
\end{equation}
where $T=p/\rho$ is the nondimensional temperature and $p/\rho^{\gamma}=1$.
Thus $\rho(x,y,0)=T(x,y,0)^{1/(\gamma-1)}$ and $p(x,y,0)=\rho(x,y,0)^{\gamma}$.
The exact solution is obtained by translating the initial vortex with the background velocity $(1,1)$.

{\color{revisiontext}\hypersetup{linkcolor=revisiontext,citecolor=revisiontext}%
We refine a sequence of uniform $N\times N$ grids from $N=16$ to $512$, doubling $N$ at each refinement, with $\Delta x=\Delta y=20/N$.
We evaluate the initial conservative cell averages and the exact density cell averages at $T_{\mathrm{out}}=2$ by tensor-product $15\times15$ Gauss--Legendre quadrature.}

{\color{revisiontext}\hypersetup{linkcolor=revisiontext,citecolor=revisiontext}%
At the output time $T_{\mathrm{out}}=2$,} let $e_{\rho,ij}=\rho_{ij}^{\mathrm{num}}-\rho_{ij}^{\mathrm{ex}}$ denote the difference between the numerical and exact density cell averages.
{\color{revisiontext}\hypersetup{linkcolor=revisiontext,citecolor=revisiontext}%
We evaluate the density error in the discrete $L^1$ and $L^2$ norms.}
\[
E_1=\sum_{i,j}|e_{\rho,ij}|\,\Delta x\Delta y,
\qquad
E_2=\left(\sum_{i,j}|e_{\rho,ij}|^2\,\Delta x\Delta y\right)^{1/2}.
\]

{\color{revisiontext}\hypersetup{linkcolor=revisiontext,citecolor=revisiontext}%
Table~\ref{tab:vortex_tr_convergence} gives $E_q$, the observed rates $\mathcal O_q=\log_2[E_q(N/2)/E_q(N)]$ for $q=1,2$, and CPU wall times.}

\begin{table}[!htbp]
\centering
\small
\setlength{\tabcolsep}{3.5pt}
\renewcommand{\arraystretch}{1.34}
\color{revisiontext}\hypersetup{linkcolor=revisiontext,citecolor=revisiontext}
\captionsetup{position=top,labelfont+={color=revisiontext},textfont+={color=revisiontext}}
\caption{Density convergence for the smooth isentropic vortex with initial data~\eqref{eq:iv_ic} at $T_{\mathrm{out}}=2$. ADER--TR and ADER--HEOC of each order use the same $N\times N$ grids. $T_{\mathrm{CPU}}$ is the measured wall time for time integration in seconds.}
\label{tab:vortex_tr_convergence}
\begin{tabular}{@{}rcrcrr@{\hspace{7pt}}crcrr@{}}
\toprule
& \multicolumn{5}{c}{ADER--TR} & \multicolumn{5}{c}{ADER--HEOC} \\
\cmidrule(lr){2-6}\cmidrule(lr){7-11}
$N$ & $E_1$ & $\mathcal O_1$ & $E_2$ & $\mathcal O_2$ & $T_{\mathrm{CPU}}$
    & $E_1$ & $\mathcal O_1$ & $E_2$ & $\mathcal O_2$ & $T_{\mathrm{CPU}}$ \\
\midrule
\multicolumn{11}{@{}l}{\textbf{Third order} (WENO5)} \\
16 & $1.705$ & -- & $3.791\times10^{-1}$ & -- & 0.00274 & $1.687$ & -- & $3.763\times10^{-1}$ & -- & 0.00336 \\
32 & $4.759\times10^{-1}$ & 1.84 & $1.109\times10^{-1}$ & 1.77 & 0.00872 & $4.671\times10^{-1}$ & 1.85 & $1.081\times10^{-1}$ & 1.80 & 0.01564 \\
64 & $4.102\times10^{-2}$ & 3.54 & $1.061\times10^{-2}$ & 3.39 & 0.04844 & $3.882\times10^{-2}$ & 3.59 & $1.009\times10^{-2}$ & 3.42 & 0.08140 \\
128 & $2.683\times10^{-3}$ & 3.93 & $7.407\times10^{-4}$ & 3.84 & 0.32065 & $2.454\times10^{-3}$ & 3.98 & $7.011\times10^{-4}$ & 3.85 & 0.56116 \\
256 & $1.249\times10^{-4}$ & 4.43 & $3.084\times10^{-5}$ & 4.59 & 2.61098 & $8.570\times10^{-5}$ & 4.84 & $2.186\times10^{-5}$ & 5.00 & 4.61623 \\
512 & $8.018\times10^{-6}$ & 3.96 & $1.962\times10^{-6}$ & 3.97 & 22.04037 & $5.348\times10^{-6}$ & 4.00 & $1.215\times10^{-6}$ & 4.17 & 35.72236 \\
\midrule
\multicolumn{11}{@{}l}{\textbf{Fourth order} (WENO7)} \\
16 & $1.434$ & -- & $3.230\times10^{-1}$ & -- & 0.00533 & $1.421$ & -- & $3.207\times10^{-1}$ & -- & 0.01383 \\
32 & $2.292\times10^{-1}$ & 2.65 & $5.763\times10^{-2}$ & 2.49 & 0.02195 & $2.266\times10^{-1}$ & 2.65 & $5.698\times10^{-2}$ & 2.49 & 0.07465 \\
64 & $1.165\times10^{-2}$ & 4.30 & $2.792\times10^{-3}$ & 4.37 & 0.11138 & $1.127\times10^{-2}$ & 4.33 & $2.692\times10^{-3}$ & 4.40 & 0.47509 \\
128 & $3.188\times10^{-4}$ & 5.19 & $9.076\times10^{-5}$ & 4.94 & 0.72546 & $3.047\times10^{-4}$ & 5.21 & $8.760\times10^{-5}$ & 4.94 & 3.24318 \\
256 & $3.752\times10^{-6}$ & 6.41 & $1.097\times10^{-6}$ & 6.37 & 5.56755 & $3.408\times10^{-6}$ & 6.48 & $1.031\times10^{-6}$ & 6.41 & 24.77123 \\
512 & $1.253\times10^{-7}$ & 4.90 & $2.664\times10^{-8}$ & 5.36 & 45.47644 & $1.126\times10^{-7}$ & 4.92 & $2.459\times10^{-8}$ & 5.39 & 197.25289 \\
\midrule
\multicolumn{11}{@{}l}{\textbf{Fifth order} (WENO9)} \\
16 & $1.302$ & -- & $2.953\times10^{-1}$ & -- & 0.02464 & $1.293$ & -- & $2.938\times10^{-1}$ & -- & 0.11929 \\
32 & $1.800\times10^{-1}$ & 2.86 & $4.627\times10^{-2}$ & 2.67 & 0.09125 & $1.777\times10^{-1}$ & 2.86 & $4.565\times10^{-2}$ & 2.69 & 0.71225 \\
64 & $6.551\times10^{-3}$ & 4.78 & $1.543\times10^{-3}$ & 4.91 & 0.41639 & $6.454\times10^{-3}$ & 4.78 & $1.522\times10^{-3}$ & 4.91 & 4.61405 \\
128 & $6.788\times10^{-5}$ & 6.59 & $1.804\times10^{-5}$ & 6.42 & 2.18847 & $6.671\times10^{-5}$ & 6.60 & $1.770\times10^{-5}$ & 6.43 & 32.88257 \\
256 & $1.405\times10^{-6}$ & 5.59 & $3.600\times10^{-7}$ & 5.65 & 15.34424 & $1.404\times10^{-6}$ & 5.57 & $3.600\times10^{-7}$ & 5.62 & 247.49624 \\
512 & $4.454\times10^{-8}$ & 4.98 & $1.135\times10^{-8}$ & 4.99 & 116.69455 & $4.456\times10^{-8}$ & 4.98 & $1.139\times10^{-8}$ & 4.98 & 1916.41736 \\
\bottomrule
\end{tabular}
\end{table}

{\color{revisiontext}\hypersetup{linkcolor=revisiontext,citecolor=revisiontext}%
On refinement from $256^2$ to $512^2$ cells at fixed CFL number, the $L^1$ rates for third-, fourth- and fifth-order ADER--TR are 3.96, 4.90 and 4.98, respectively.
On the finest grid, fifth-order ADER--TR and ADER--HEOC give nearly identical $L^1$ errors of $4.454\times10^{-8}$ and $4.456\times10^{-8}$, respectively.}

\begin{figure}[!htbp]
\centering
\includegraphics[width=\textwidth]{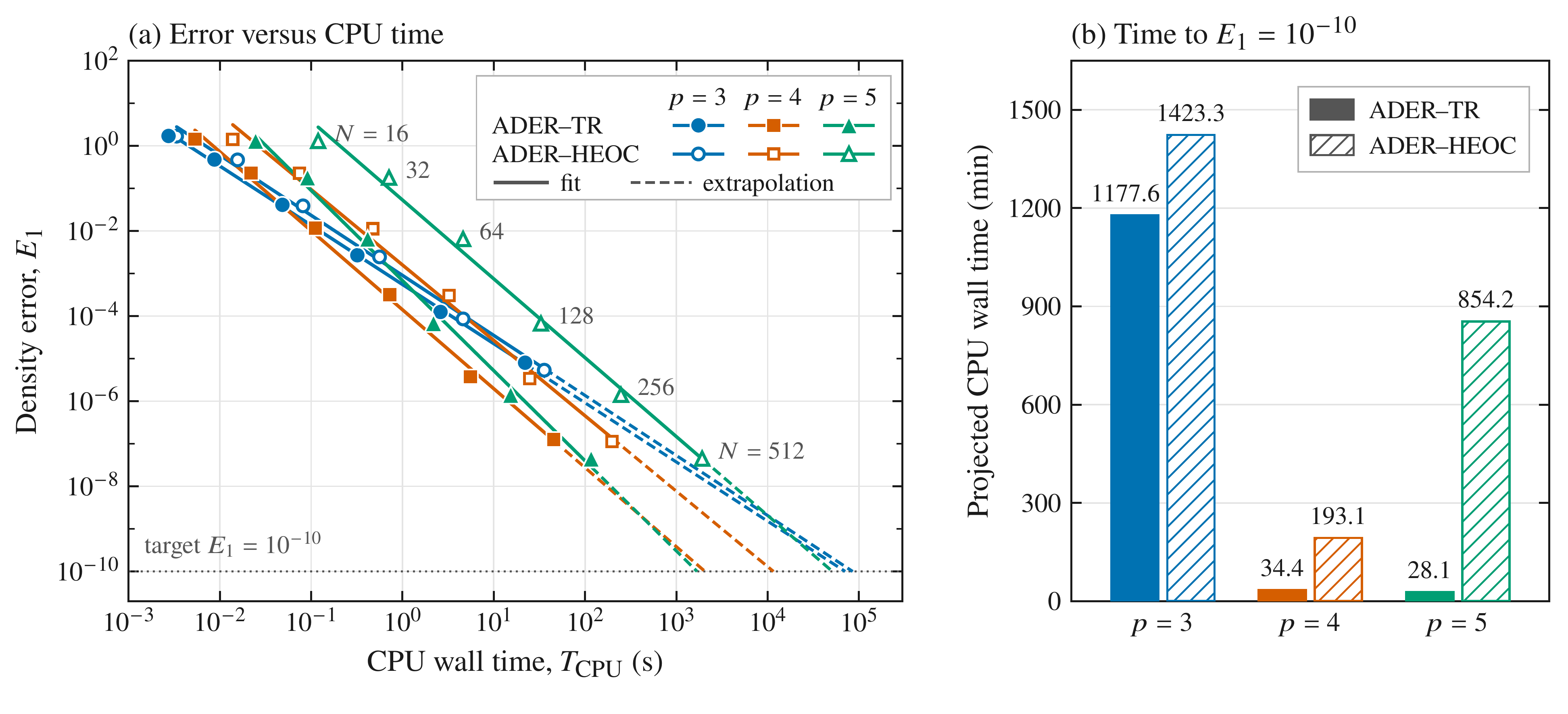}
\captionsetup{labelfont+={color=revisiontext},textfont+={color=revisiontext}}
\hypersetup{linkcolor=revisiontext}
\caption{CPU cost for the smooth isentropic vortex at $T_{\mathrm{out}}=2$. (a) Symbols show the measured $L^1$ density errors and wall times on the six grids in Table~\ref{tab:vortex_tr_convergence}. Solid lines show the fits over the measured time range, and dashed lines extend them to $E_1=10^{-10}$. (b) Projected CPU wall times in minutes at this target, paired by scheme order $p$.}
\label{fig:wp_comparison}
\end{figure}

{\color{revisiontext}\hypersetup{linkcolor=revisiontext,citecolor=revisiontext}%
All timings in this test use 16 physical cores of an Intel Xeon Gold 6448Y with one OpenMP thread per core. The timed interval covers start-up, time integration and periodic boundary updates.
Following earlier ADER efficiency studies~\cite{ToroAderReview,Yajaman:2025a}, we compare the CPU time required to reach a prescribed density error.
As in the error--cost analyses of Micalizzi and Toro~\cite{MICALIZZI2025114167} and Demattè et al.~\cite{Dematte2026Systems}, we use a least-squares fit in logarithmic coordinates.
For each scheme and order, we fit $\log_{10}E_1$ against $\log_{10}(T_{\mathrm{CPU}}/\mathrm{s})$ on all six grids and extrapolate to $E_1=10^{-10}$ (Figure~\ref{fig:wp_comparison}).}

{\color{revisiontext}\hypersetup{linkcolor=revisiontext,citecolor=revisiontext}%
Figure~\ref{fig:wp_comparison}(b) shows the projected CPU time required by each scheme to reach the same density error $E_1=10^{-10}$.
Raising the order from four to five reduces this time from 34.4 to 28.1~min for ADER--TR1W, whereas the corresponding time for ADER--HEOC rises from 193.1 to 854.2~min.
The smaller error on a given grid allows the higher-order scheme to reach the prescribed accuracy on a coarser grid, but whether this saves CPU time depends on the number of steps needed to reach the output time and the cost per step.
At each order, the two schemes use the same spatial reconstruction, EVILIN Riemann solver and CFL number.
Following the face-quadrature criterion of Titarev and Toro~\cite{TitarevToro2005}, both use two Gauss points per face at fourth order and three at fifth order, but they obtain the higher time derivatives at these points in different ways.
After start-up, ADER--TR1W recovers these derivatives directly from the history of first time derivatives stored at each point.
ADER--HEOC applies the CK procedure separately to the left and right reconstructed states at each point.
At fifth order, the additional quadrature point increases the number of one-sided CK expansions per face from four to six, and each expansion requires additional intermediate quantities to evaluate the fourth time derivative.
{\color{costrevision}\hypersetup{linkcolor=costrevision,citecolor=costrevision}%
The estimated CK operation count therefore increases by a factor of 2.55 per quadrature point (Figure~\ref{fig:time_derivative_cost}) and by a factor of 3.83 per face once the extra quadrature point is included.}
The six-grid projections show that the savings from using a coarser grid at the target error offset the extra cost of raising the order for ADER--TR1W, whereas the higher update cost of ADER--HEOC outweighs those savings.
Among the orders tested, the shortest projected times occur at fifth order for ADER--TR1W and fourth order for ADER--HEOC, with HEOC taking about 6.87 times as long as TR.}

\subsection{Two-Dimensional Riemann problems}
\label{subsec:2d_riemann}

To further assess shock-capturing robustness and nonlinear stability in genuinely multi-dimensional settings,
we consider two {\color{revisiontext}\hypersetup{citecolor=revisiontext}%
four-quadrant Riemann problems. Schulz-Rinne~\cite{Schulz-Rinne:2002} systematically classified their wave patterns.
For extensive use of such multidimensional Riemann problems in numerical studies, see Liska and Wendroff~\cite{LRWB} and Kurganov and Tadmor~\cite{Kurganov:2002}.}
All simulations are performed on the unit square $\Omega=[0,1]^2$ with $\gamma=1.4$ on a uniform $256\times256$ mesh. The initial data consist of four constant states separated by the lines $x=0.5$ and $y=0.5$; for each case, the first row in \autoref{tab:riemann_ic} prescribes the left/right states for the upper half ($y>0.5$), while the
second row prescribes the left/right states for the lower half ($y<0.5$). We report results at
$t=0.5$ (case~1) and $t=0.25$ (case~2).

\begin{table}[!htbp]
\centering
\small
\setlength{\tabcolsep}{8pt}
\renewcommand{\arraystretch}{0.97}
\begin{tabular}{c|cccc|cccc|c}
\hline
\multirow{2}{*}{case} &
\multicolumn{4}{c|}{left state} &
\multicolumn{4}{c|}{right state} &
\multirow{2}{*}{$T$}\\[-2pt]
 & $p$ & $\rho$ & $u$ & $v$ & $p$ & $\rho$ & $u$ & $v$ & \\ \hline
\multirow{2}{*}{1}  & 0.30 & 0.5323 & 1.206  & 0.0   & 1.5 & 1.5    & 0.0 & 0.0   &  \\
                    & 0.029& 0.138  & 1.206  & 1.206 & 0.3 & 0.5323 & 0.0 & 1.206 & 0.5 \\ \hline
\multirow{2}{*}{2}  & 1.0  & 1.0    & 0.7276 & 0.0   & 0.4 & 0.5313 & 0.0 & 0.0   &  \\
                    & 1.0  & 0.8    & 0.0    & 0.0   & 1.0 & 1.0    & 0.0 & 0.7276& 0.25 \\ \hline
\end{tabular}
\caption{Initial states for the two-dimensional Riemann problems (cases~1 and~2) after Liska and Wendroff~\cite{LRWB}.}
\label{tab:riemann_ic}
\end{table}

We run third-order ADER--TR1 and fourth- and fifth-order ADER--TR1W on both the CPU and a single GPU of the common platform.
For both test cases and all tested orders, the CPU and GPU solutions are bitwise identical in all components.
The density discrepancies are reported as a representative comparison:
\begin{equation}
\begin{aligned}
\Delta_{\max}   &= \max_{i=1,\dots,N}\lvert B_i - A_i\rvert,\\
\Delta_{\text{avg}} &= \frac{1}{N}\sum_{i=1}^{N}\lvert B_i - A_i\rvert,\\
\mathrm{RMSE}   &= \sqrt{\frac{1}{N}\sum_{i=1}^{N}(B_i - A_i)^2},\\
\Delta_{\max\%} &= \frac{\Delta_{\max}}{\displaystyle\max_{i}\lvert A_i\rvert}\times 100\%,
\end{aligned}
\label{eq:error}
\end{equation}
where $\{A_i\}_{i=1}^N$ and $\{B_i\}_{i=1}^N$ denote, respectively, the CPU and GPU density samples on the
mesh. All four statistics are zero for every case and order (\autoref{tab:cpu_gpu_error_riemann}).
We therefore present only one set of solution fields for each ADER--TR variant.

\begin{table}[!htbp]
\centering
\small
\setlength{\tabcolsep}{10pt}
\renewcommand{\arraystretch}{0.955}
\begin{tabular}{lcccc}
\hline
\multicolumn{5}{c}{Case~1 ($t=0.5$)}\\ \hline
Scheme  & $\Delta_{\max}$ & $\Delta_{\text{avg}}$ & RMSE & $\Delta_{\max\%}$ \\ \hline
TR1 3rd   & $0.0$ & $0.0$ & $0.0$ & $0.0$ \\
TR1W 4th  & $0.0$ & $0.0$ & $0.0$ & $0.0$ \\
TR1W 5th  & $0.0$ & $0.0$ & $0.0$ & $0.0$ \\ \hline
\multicolumn{5}{c}{Case~2 ($t=0.25$)}\\ \hline
Scheme  & $\Delta_{\max}$ & $\Delta_{\text{avg}}$ & RMSE & $\Delta_{\max\%}$ \\ \hline
TR1 3rd   & $0.0$ & $0.0$ & $0.0$ & $0.0$ \\
TR1W 4th  & $0.0$ & $0.0$ & $0.0$ & $0.0$ \\
TR1W 5th  & $0.0$ & $0.0$ & $0.0$ & $0.0$ \\ \hline
\end{tabular}
\caption{CPU--GPU density discrepancies for the two-dimensional Riemann problems, illustrating bitwise
reproducibility for all ADER--TR variants considered.}
\label{tab:cpu_gpu_error_riemann}
\end{table}

\begin{figure}[!htbp]
\centering
\begin{tabular}{cc}
\includegraphics[width=0.465\textwidth]{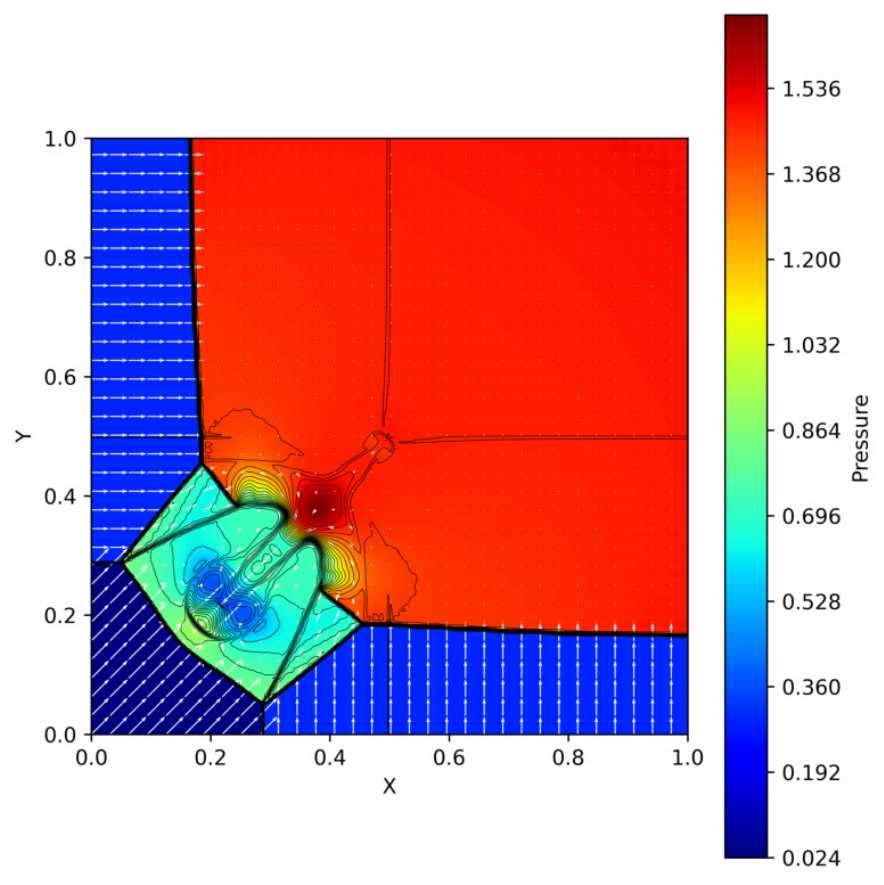} &
\includegraphics[width=0.465\textwidth]{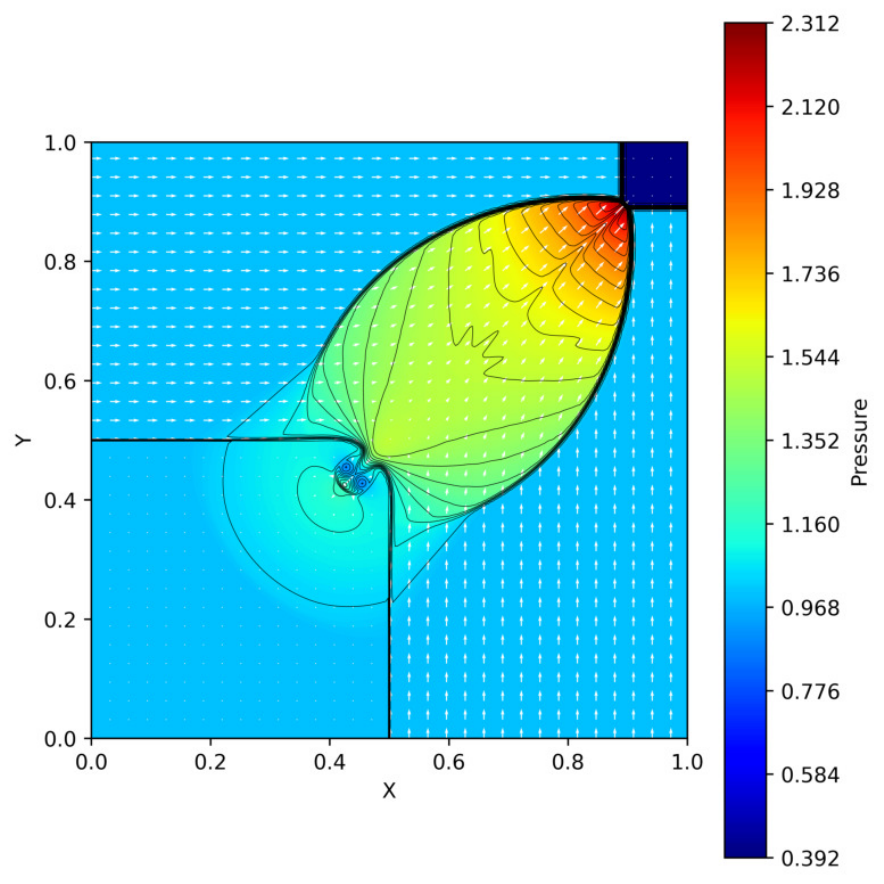} \\
\includegraphics[width=0.465\textwidth]{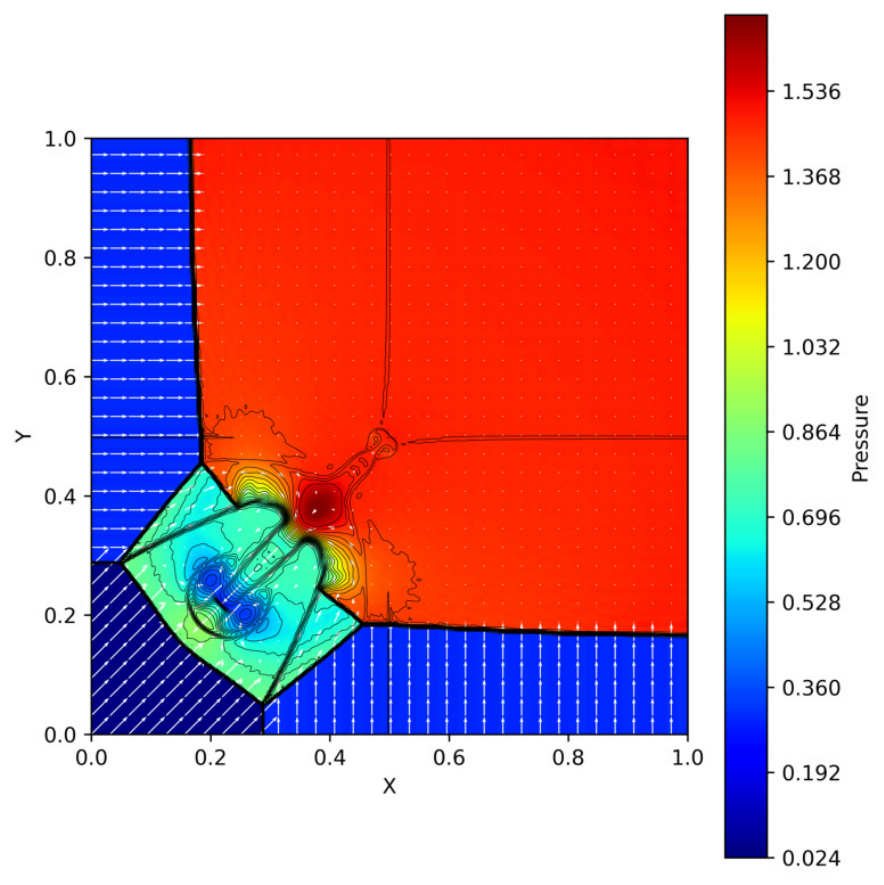} &
\includegraphics[width=0.465\textwidth]{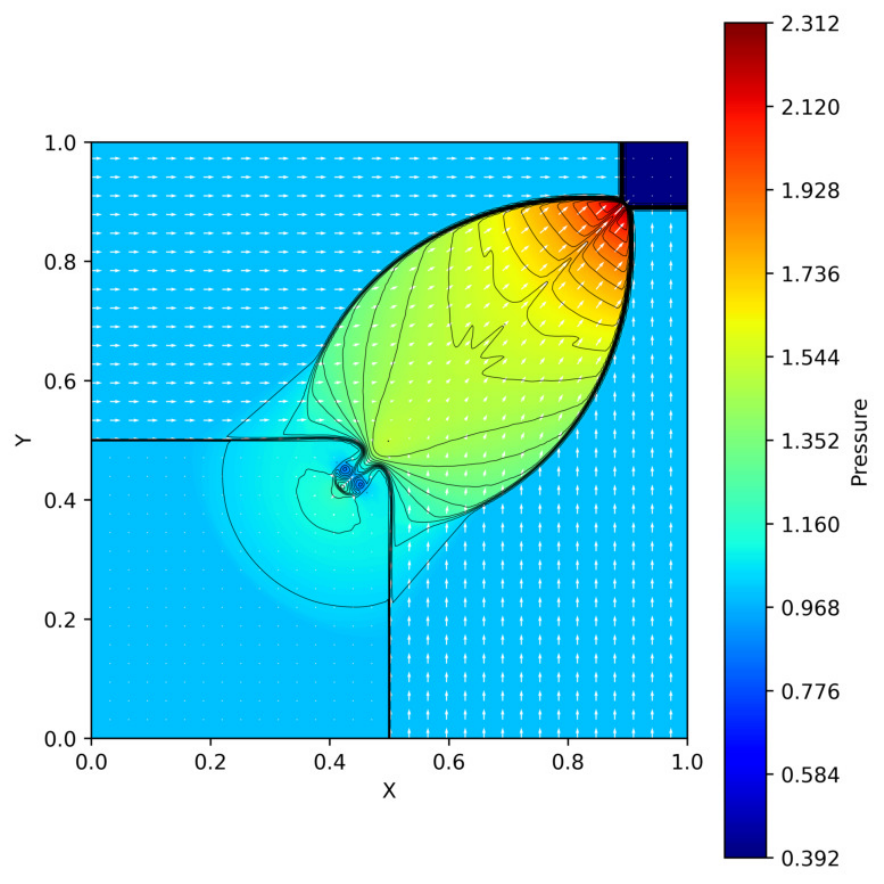} \\
\includegraphics[width=0.465\textwidth]{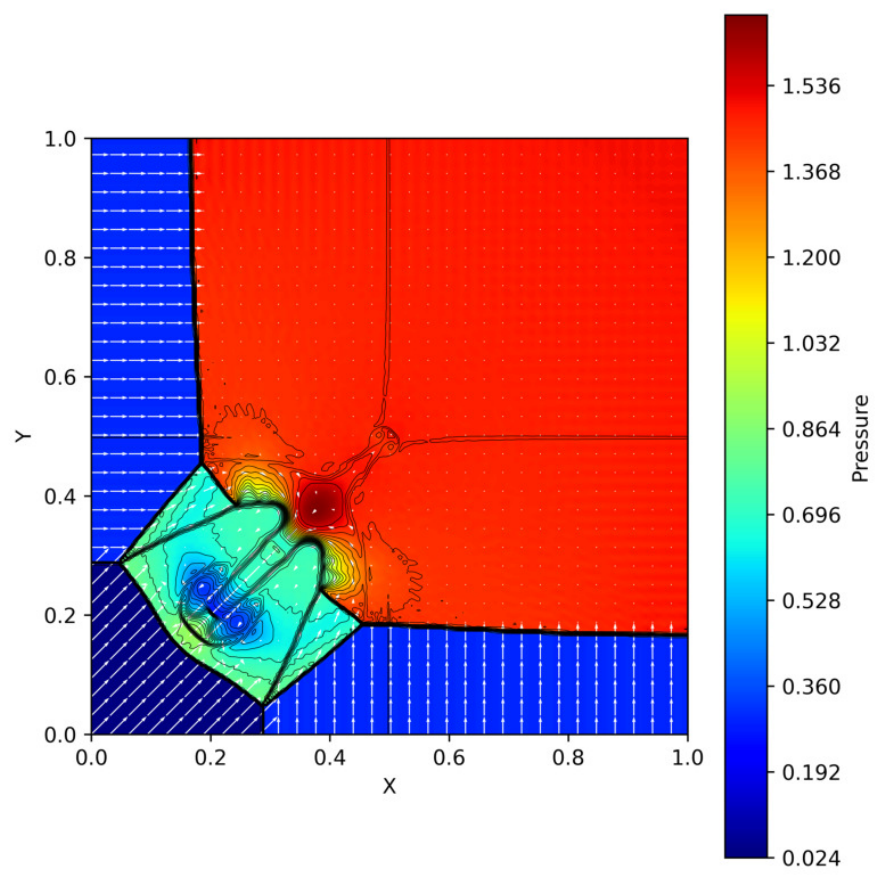} &
\includegraphics[width=0.465\textwidth]{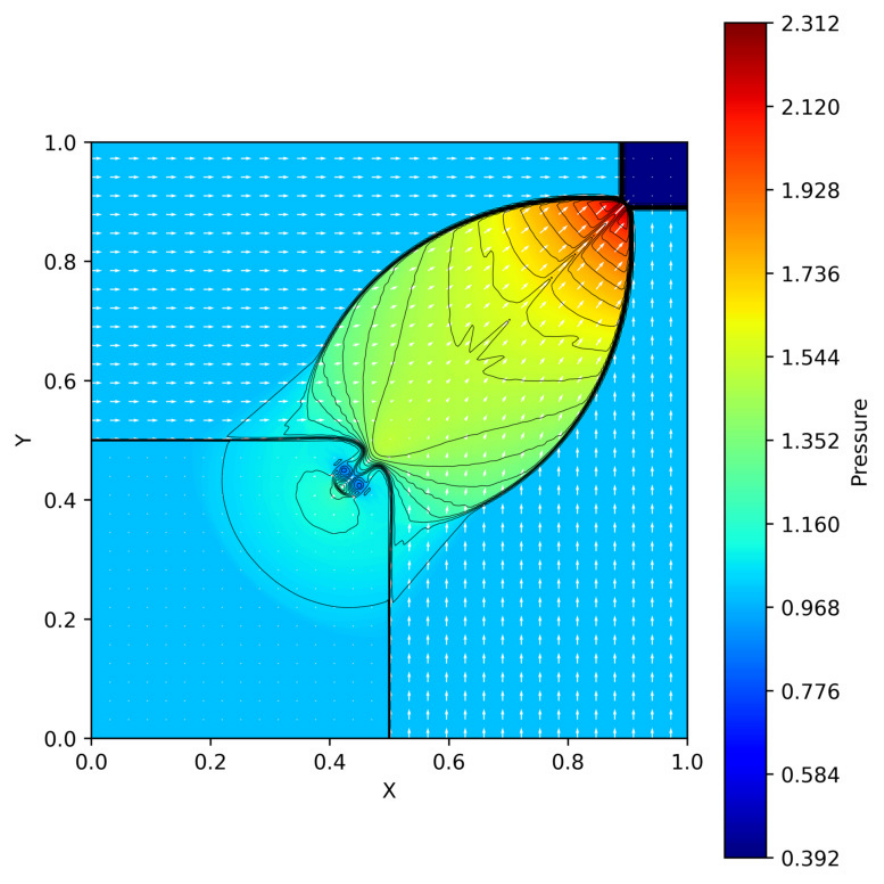} \\
\end{tabular}
\caption{Two-dimensional Riemann problems on a $256\times256$ mesh. Left column: case~1 at $t=0.5$; right
column: case~2 at $t=0.25$. From top to bottom: TR1 3rd, TR1W 4th, TR1W 5th. Pressure is shown by colour;
density is overlaid by contours (case~1: 32 levels from $0.16$ to $1.71$ with step $0.05$; case~2: 30 levels
from $0.54$ to $1.70$ with step $0.04$); velocity is indicated by arrows.}
\label{fig:riemann_2d}
\end{figure}

\begin{samepage}
\autoref{fig:riemann_2d} compares the numerical solutions obtained with different formal orders.
For case~1, all orders capture the wave interactions generated by the four initial discontinuities.
{\color{revisiontext}\hypersetup{citecolor=revisiontext}%
As expected, the higher-order schemes capture the shock fronts more sharply and resolve finer structures in the interaction region.
For case~2, Liska and Wendroff~\cite{LRWB} identify the resolution of the two stationary contacts bordering the lower-left quadrant as the main challenge.
All three ADER--TR schemes capture both contacts cleanly, with less numerical smearing near the interaction region at higher order.}\par
\end{samepage}

\begin{figure}[!htbp]
\centering
\begin{tabular}{cc}
\includegraphics[width=0.41\textwidth]{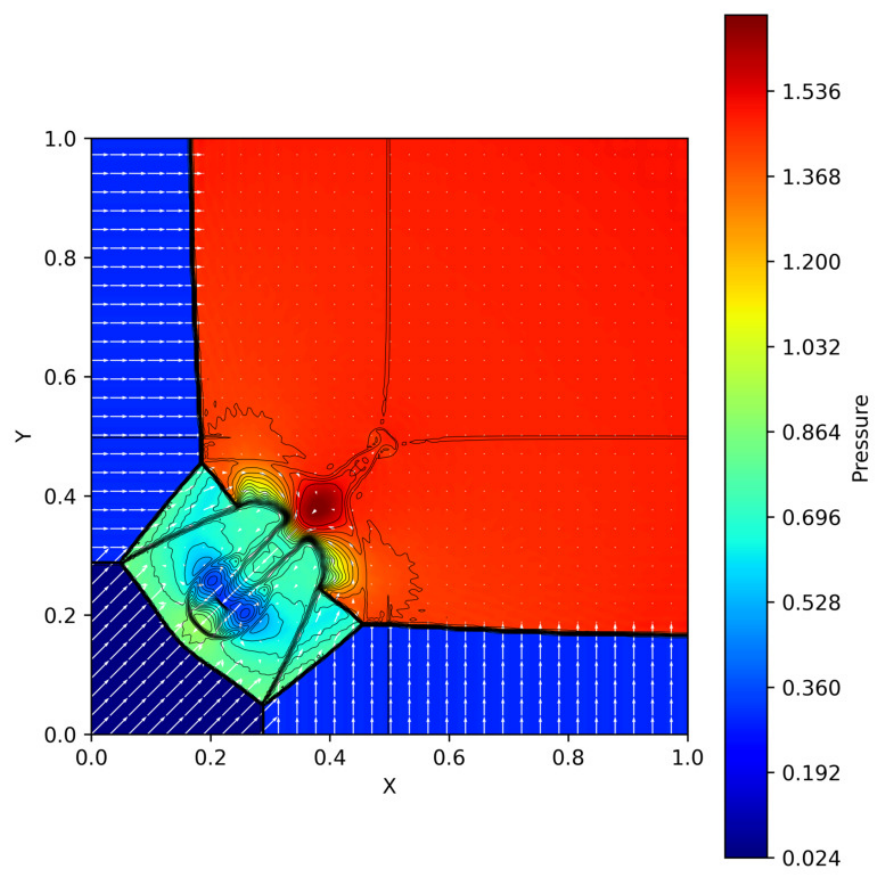} &
\includegraphics[width=0.41\textwidth]{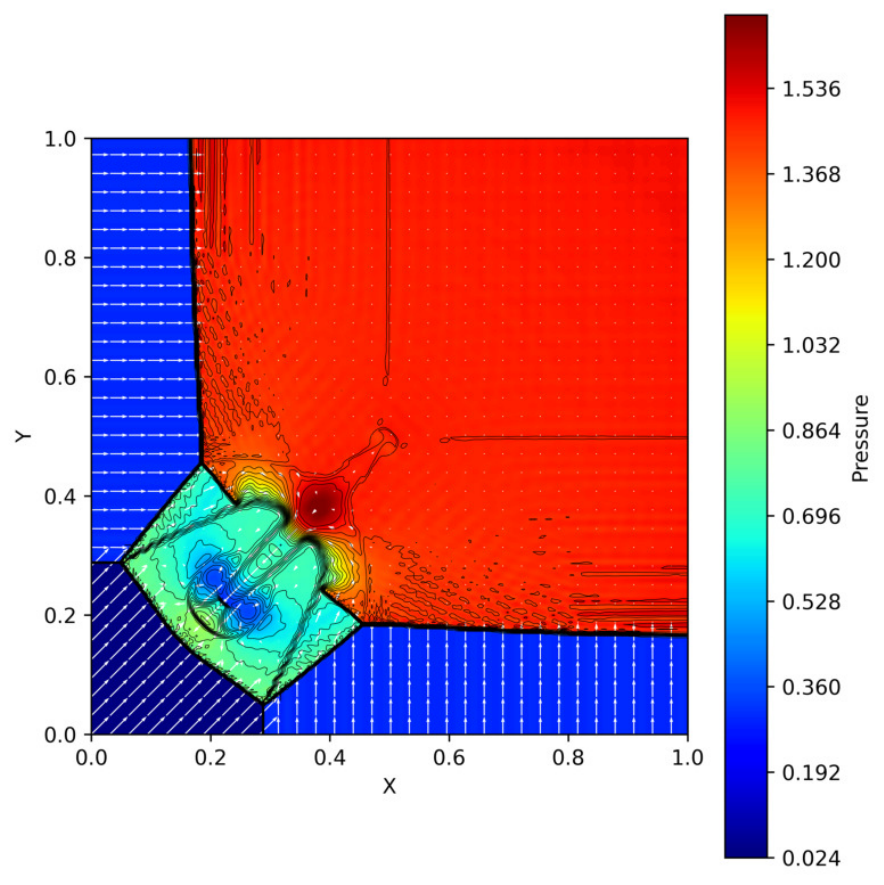} \\
\includegraphics[width=0.41\textwidth]{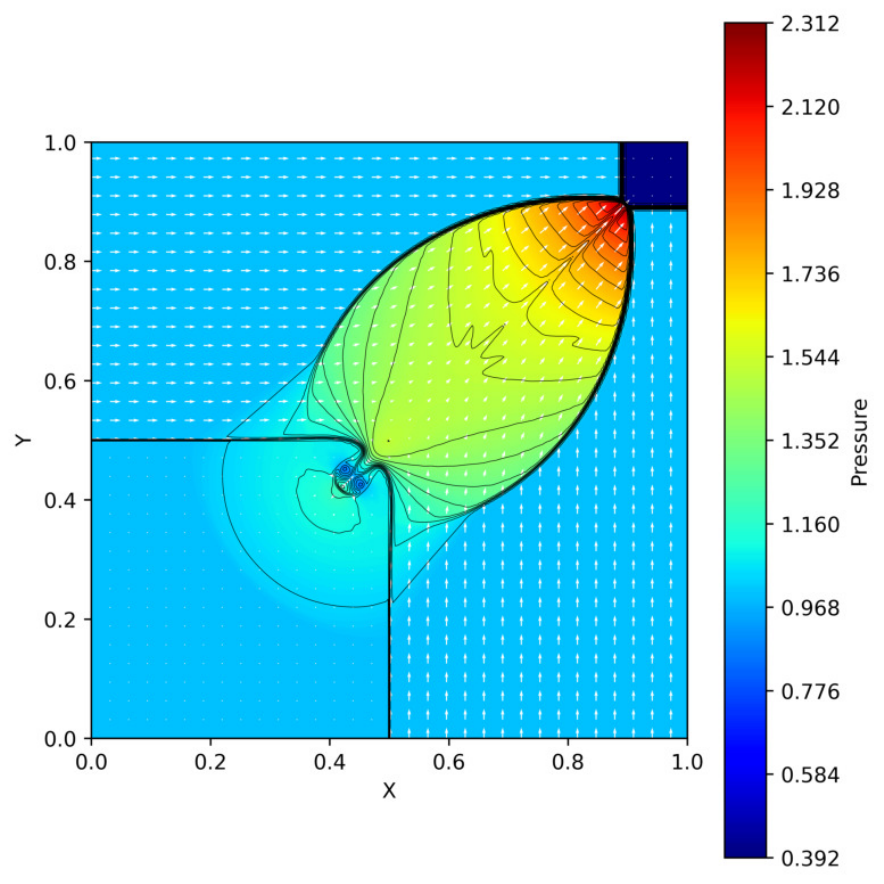} &
\includegraphics[width=0.41\textwidth]{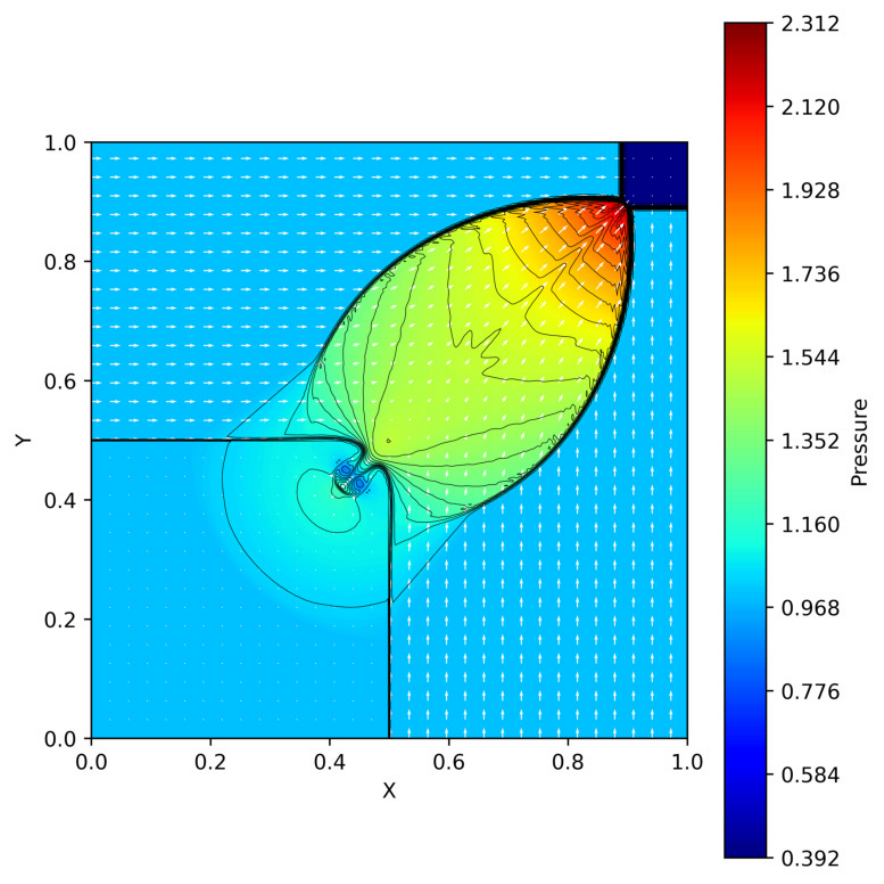} \\
\end{tabular}
\caption{Effect of the reconstruction variable space for the fourth-order ADER--TR1W scheme on the two-dimensional Riemann problems. Top row: case~1 at $t=0.5$; bottom row: case~2 at $t=0.25$. Left column: WENO-Char (full characteristic reconstruction); right column: WENO-Cons (component-wise conservative reconstruction). The corresponding WENO-Hybrid solutions are already included in \autoref{fig:riemann_2d}. Pressure is shown by colour; density is overlaid by contours (case~1: 32 levels from $0.16$ to $1.71$ with step $0.05$; case~2: 30 levels from $0.54$ to $1.70$ with step $0.04$); velocity is indicated by arrows.}
\label{fig:riemann_recon_compare}
\end{figure}

{\color{revisiontext}\hypersetup{linkcolor=revisiontext}%
To further assess the performance of the hybrid reconstruction strategy in genuinely multidimensional shock interactions, we repeat both Riemann problems with the fourth-order ADER--TR1W scheme using the fully characteristic (WENO-Char) and component-wise conservative (WENO-Cons) reconstructions.
The results are shown in Figure~\ref{fig:riemann_recon_compare} and can be compared directly with the corresponding WENO-Hybrid solutions in the middle row of Figure~\ref{fig:riemann_2d}.}

\textcolor{revisiontext}{It is seen that} the component-wise conservative reconstruction (WENO-Cons) exhibits noticeable spurious oscillations, particularly in the vicinity of strong discontinuities and complex wave interactions. In contrast, the solutions produced by the WENO-Hybrid scheme are virtually indistinguishable from those obtained using the strictly characteristic WENO-Char approach. Both methods successfully suppress non-physical oscillations while preserving the sharp resolution of shock fronts, slip lines, and vortical structures. Together with the computational efficiency discussed above, this makes the hybrid approach an effective compromise for simulating complex multidimensional flows on GPU architectures.

\subsection{Shock--Vortex Interaction}
\label{subsec:shock_vortex}

To evaluate the computational performance and the ability of the proposed method to capture complex shock structures, we consider the standard shock--vortex interaction problem. The benchmark consists of a strong compressible vortex with vortex Mach number $M_v=0.9$ interacting with a stationary normal shock of Mach number $M_s=1.5$. The interaction produces strongly deformed shock structures and complex vortex dynamics.
{\color{revisiontext}\hypersetup{citecolor=revisiontext}%
We refer the reader to~\cite{Rault:2003a} for a detailed discussion of the physics of this test problem, and to~\cite{MicalizziToroForceAlpha} and~\cite{Dematte2026Systems} for details of the set-up.}

The computational domain is $\Omega=[0,2]\times[0,1]$. Transmissive boundary conditions are applied at the left and right boundaries, while reflective boundary conditions are imposed at the top and bottom boundaries.

\subsubsection{GPU speedup comparison on a large grid}
\label{subsubsec:sv_speedup}

{\color{costrevision}\hypersetup{linkcolor=costrevision,citecolor=costrevision}%
We compare the CPU and single-GPU wall-clock times of HEOC and ADER--TR over 20 time steps of the shock--vortex problem on a uniform $10240\times5120$ grid. For each method, we define the GPU speedup as $S=t_{\mathrm{CPU}}/t_{\mathrm{GPU}}$.
On the same grid, we use NVBit~\cite{Villa2019NVBit} to measure the number of register spill loads and stores executed on the A800, as reported in Table~\ref{tab:sv_runtime_spill}.}

\begin{table}[!htbp]
\centering
\small
\setlength{\tabcolsep}{9pt}
\renewcommand{\arraystretch}{1.10}
\captionsetup{labelfont+={color=costrevision},textfont+={color=costrevision}}
{\color{costrevision}
\begin{tabular}{@{}clrrr@{}}
\toprule
Order & Scheme & Spill loads & Spill stores & Total \\
\midrule
3 & ADER--HEOC & 155,339,184 & 155,339,184 & 310,678,368 \\
 & ADER--TR1 & 0 & 0 & 0 \\
\addlinespace[2pt]
4 & ADER--HEOC & 7,850,787,840 & 5,942,200,320 & 13,792,988,160 \\
 & ADER--TR1W & 0 & 0 & 0 \\
\addlinespace[2pt]
5 & ADER--HEOC & 16,727,533,704 & 27,832,727,664 & 44,560,261,368 \\
 & ADER--TR1W & 0 & 0 & 0 \\
\bottomrule
\end{tabular}}
\caption{Warp-level register spill loads and stores on the A800 for the two-dimensional shock--vortex interaction. Counts are summed over all quadrature points on $x$-normal faces during the first HEOC start-up step and the first ADER--TR step after start-up.}
\label{tab:sv_runtime_spill}
\end{table}

\begin{table}[!htbp]
\centering
\small
\setlength{\tabcolsep}{14pt}
\renewcommand{\arraystretch}{1.1}
\begin{tabular}{cc}
\hline
Order & $S_{\mathrm{TR}}/S_{\mathrm{HEOC}}$ \\
\hline
3  & 1.757 \\
4  & 2.501 \\
5  & 3.684 \\
\hline
\end{tabular}
\caption{Shock--vortex interaction ($10240\times5120$): ratio of GPU speedups $S=t_{\mathrm{CPU}}/t_{\mathrm{GPU}}$
between TR and HEOC on the same CPU/GPU platform.}
\label{tab:sv_speedup_ratio}
\end{table}

{\color{costrevision}\hypersetup{linkcolor=costrevision,citecolor=costrevision}%
For HEOC, the number of register spill instructions per time step increases from $3.11\times10^8$ at third order to $1.38\times10^{10}$ at fourth order and $4.46\times10^{10}$ at fifth order. By contrast, the ADER--TR kernels execute no register spill loads or stores after start-up at any of the three orders. As shown in Table~\ref{tab:sv_speedup_ratio}, the corresponding GPU speedup ratio $S_{\mathrm{TR}}/S_{\mathrm{HEOC}}$ increases from 1.757 at third order to 2.501 at fourth order and 3.684 at fifth order.}

\subsubsection{Strong scaling on multi-GPU systems}
\label{subsubsec:sv_strong_scaling}

{\color{revisiontext}\hypersetup{citecolor=revisiontext}%
In this section, we measure the strong scaling, parallel efficiency and throughput of the third-, fourth- and fifth-order ADER--TR schemes on multiple GPUs.
At third and fourth order, we also compare ADER--TR with state-of-the-art WENO--Runge--Kutta schemes of the same order~\cite{JIANG1996202,Shu:1988a,GottliebShu}, namely WENO5--RK3 and WENO7--RK4.
These schemes use the same spatial reconstruction and Riemann solver as the corresponding ADER--TR schemes, so that the comparison isolates the cost of the time discretisation.
Here, RK3 denotes the three-stage, third-order strong-stability-preserving (SSP) Runge--Kutta scheme of Gottlieb and Shu~\cite{GottliebShu}, and RK4 denotes the four-stage, fourth-order scheme from the same reference.
Since each Runge--Kutta stage requires one halo exchange in our implementation, we prefer RK4 to a five-stage, fourth-order SSP scheme. This reduces the number of halo exchanges per time step from five to four.}

\textcolor{revisiontext}{The RK4 scheme requires four evaluations of the spatial operator and two evaluations of its downwind counterpart per time step.
In our implementation, the two operators share the spatial reconstruction and the reconstructed interface states, and residuals computed in earlier stages are reused in later ones.
The downwind evaluations therefore require neither additional spatial reconstruction nor additional halo exchanges.}

{\color{revisiontext}\hypersetup{linkcolor=revisiontext}%
For all tests in this comparison, we advance the shock--vortex interaction problem for 50 time steps on a uniform $10240\times5120$ grid using one, two, four and eight GPUs on the platform described in Section~\ref{sec:device}.
Every reported runtime is the arithmetic mean of three runs.}

Let $T_n$ denote the total update time on $n$ GPUs, including HEOC start-up, and let $T_n^{\mathrm{HEOC}}$ be the start-up time.
We define the pure-update time and the mean cost of a complete time step by
\begin{equation}
T_n^{\mathrm{pure}}=T_n-T_n^{\mathrm{HEOC}},
\qquad
\tau_n=\frac{T_n^{\mathrm{pure}}}{N_{\mathrm{pure}}},
\qquad N_{\mathrm{pure}}=50-k,
\label{eq:pure_step_time}
\end{equation}
where $k=1,2,3$ for third-, fourth- and fifth-order TR, respectively.
For RK methods, $k=0$ and $T_n^{\mathrm{HEOC}}=0$; a complete step includes all RK stages.
The pure-update speedup, parallel efficiency and throughput are \textcolor{revisiontext}{defined as}
\begin{equation}
S_n^{\mathrm{pure}}=\frac{T_1^{\mathrm{pure}}}{T_n^{\mathrm{pure}}},
\qquad
\eta_n^{\mathrm{pure}}=\frac{S_n^{\mathrm{pure}}}{n}\times100\%,
\qquad
\mathrm{MCUPS}_n^{\mathrm{pure}}=\frac{N_xN_y}{\tau_n}\times10^{-3},
\label{eq:pure_scaling}
\end{equation}
with times in milliseconds.
\autoref{tab:sv_strong_scaling_tr_heoc} reports both total and pure-update times, with scaling measured relative to each method's own single-GPU runtime.

\begin{table}[!htbp]
\centering
\small
\setlength{\tabcolsep}{6pt}
\renewcommand{\arraystretch}{1.0}
\begin{tabular}{crrrrr}
\hline
\#GPUs & $T_n$ (ms) & $T_n^{\mathrm{pure}}$ (ms) & $S_n^{\mathrm{pure}}$ & $\eta_n^{\mathrm{pure}}$ & MCUPS$^{\mathrm{pure}}$ \\
\hline
\multicolumn{6}{c}{\textbf{ADER--TR1, third order}}\\
\hline
1 & 13082.614 & 12399.759 & 1.000 & 100.0\% & 207.18 \\
2 & 6652.789 & 6267.201 & 1.979 & 98.9\% & 409.91 \\
4 & 3412.680 & 3208.102 & 3.865 & 96.6\% & 800.79 \\
8 & 1789.162 & 1679.963 & 7.381 & 92.3\% & 1529.21 \\
\hline
\multicolumn{6}{c}{\textbf{WENO5--RK3}}\\
\hline
1 & 23037.342 & 23037.342 & 1.000 & 100.0\% & 113.79 \\
2 & 11853.740 & 11853.740 & 1.943 & 97.2\% & 221.15 \\
4 & 6072.309 & 6072.309 & 3.794 & 94.8\% & 431.70 \\
8 & 3342.154 & 3342.154 & 6.893 & 86.2\% & 784.36 \\
\hline
\multicolumn{6}{c}{\textbf{ADER--TR1W, fourth order}}\\
\hline
1 & 38613.838 & 26627.413 & 1.000 & 100.0\% & 94.51 \\
2 & 19551.093 & 13423.533 & 1.984 & 99.2\% & 187.48 \\
4 & 9864.698 & 6795.788 & 3.918 & 98.0\% & 370.32 \\
8 & 4999.689 & 3452.217 & 7.713 & 96.4\% & 728.98 \\
\hline
\multicolumn{6}{c}{\textbf{WENO7--RK4}}\\
\hline
1 & 62371.790 & 62371.790 & 1.000 & 100.0\% & 42.03 \\
2 & 31955.769 & 31955.769 & 1.952 & 97.6\% & 82.03 \\
4 & 16288.345 & 16288.345 & 3.829 & 95.7\% & 160.94 \\
8 & 8399.250 & 8399.250 & 7.426 & 92.8\% & 312.10 \\
\hline
\multicolumn{6}{c}{\textbf{ADER--TR1W, fifth order}}\\
\hline
1 & 333096.209 & 58414.208 & 1.000 & 100.0\% & 42.18 \\
2 & 166730.723 & 29340.318 & 1.991 & 99.5\% & 83.99 \\
4 & 83600.571 & 14822.086 & 3.941 & 98.5\% & 166.25 \\
8 & 42062.063 & 7480.412 & 7.809 & 97.6\% & 329.41 \\
\hline
\end{tabular}
\caption{\reviewchange{Shock--vortex interaction ($10240\times5120$; $50$ steps)}: three-run mean timings and pure-update strong scaling. $T_n$ includes HEOC start-up; $T_n^{\mathrm{pure}}$ excludes it, and the remaining columns use pure-update timings. For RK methods, $T_n^{\mathrm{pure}}=T_n$.}
\label{tab:sv_strong_scaling_tr_heoc}
\end{table}

\textcolor{revisiontext}{At the same CFL coefficient, a third-order ADER--TR update takes $54.9\%$ of the WENO5--RK3 step time on one GPU and $51.3\%$ on eight GPUs.
The gain is larger at fourth order, where the ADER--TR step time amounts to $44.5\%$ of the WENO7--RK4 step time on one GPU and $42.8\%$ on eight GPUs.}
Thus the cost advantage increases with GPU count for both orders.
On eight GPUs, the pure-update efficiencies of third- and fourth-order TR are $92.3\%$ and $96.4\%$, compared with $86.2\%$ and $92.8\%$ for their RK counterparts.
Fifth-order ADER--TR1W reaches $97.6\%$ efficiency and $329.4$~MCUPS.
The one-step formulation requires one halo-exchange round per TR step, compared with three for RK3 and four for RK4, supporting efficient distributed execution.

{\color{revisiontext}\hypersetup{linkcolor=revisiontext,citecolor=revisiontext}%
To compare costs at the same physical time, we base the time step on an estimate of each method's maximum admissible CFL number for stability.
For ADER--TR, we use the empirical one-dimensional limits in Section~\ref{sec:cfl_selection}. For RK3 and RK4, we take a reference one-dimensional forward Euler Courant number of one and multiply the corresponding time step by the SSP coefficients of Gottlieb and Shu~\cite{GottliebShu}, $1.00$ and $0.936$, respectively.
Applying the $0.9/d$ scaling in \autoref{eq:cfl_md} gives two-dimensional CFL numbers of $0.45$ for RK3 and $0.4212$ for RK4. The corresponding values for third- and fourth-order ADER--TR are $0.342$ and $0.2565$.
Assuming unchanged per-step costs and characteristic-speed scale, we estimate the ratio of pure-update costs as}
\begin{equation}
\frac{\widehat{T}_{\mathrm{TR},n}}{\widehat{T}_{\mathrm{RK},n}}
\approx
\frac{\tau_{\mathrm{TR},n}}{\tau_{\mathrm{RK},n}}
\frac{\mathrm{CFL}_{\mathrm{RK},d}}{\mathrm{CFL}_{\mathrm{TR},d}}.
\label{eq:cfl_cost_ratio}
\end{equation}
\textcolor{revisiontext}{The projected pure-update cost is lower for ADER--TR at every GPU count tested.
On eight GPUs, the third- and fourth-order ADER--TR schemes require $67.5\%$ and $70.3\%$ of the cost of WENO5--RK3 and WENO7--RK4, respectively, even when the larger time steps allowed by the Runge--Kutta schemes are taken into account.}

\begingroup
\color{costrevision}
\hypersetup{linkcolor=costrevision}
\subsubsection{Resolution of complex wave interactions}
\label{subsubsec:sv_wave_resolution}

In Section~\ref{subsubsec:sv_strong_scaling}, we used the same spatial reconstruction to compare the computational performance of different time integrators. We now fix the time discretisation and assess how well the three reconstruction strategies resolve complex wave interactions. The interaction of the vortex with several oblique shocks gives rise to substantial variations in the flow field both normal and tangential to the cell faces. This test is therefore particularly well suited to assessing whether characteristic reconstruction in the face-normal direction alone can suppress spurious oscillations while retaining the resolution of local flow structures achieved by fully characteristic reconstruction.

We repeat the computation on a uniform $1000\times500$ grid using the fourth-order ADER--TR1W scheme with WENO7 spatial reconstruction. We use the same initial conditions and CFL number ($\mathrm{CFL}=0.2565$) for WENO-Char, WENO-Hybrid and WENO-Cons.

Figure~\ref{fig:sv_hybrid_profiles} compares the density profiles along $y=0.5$ at $t=0.30\,\mathrm{s}$ and $t=0.70\,\mathrm{s}$. The intervals shown encompass regions where several oblique shocks interact with the vortex. At $t=0.30\,\mathrm{s}$, WENO-Cons produces pronounced spurious oscillations in a region of otherwise increasing density. Both WENO-Hybrid and WENO-Char effectively suppress these oscillations and yield nearly coincident density profiles. At $t=0.70\,\mathrm{s}$, the density profile exhibits a more intricate structure. Both WENO-Hybrid and WENO-Char capture the two principal density minima at $x=1.129$ and $x=1.173$. With WENO-Cons, the right-hand minimum is appreciably lower and displaced to the left by three grid cells.

\begin{figure}[!htbp]
\centering
\captionsetup{labelfont+={color=costrevision},textfont+={color=costrevision}}
\includegraphics[width=\linewidth]{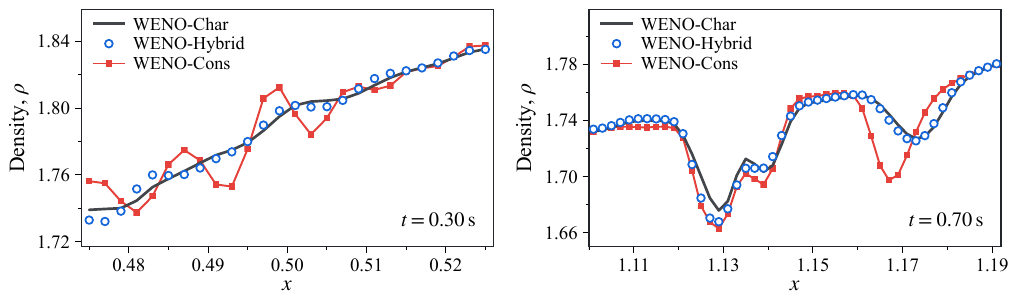}
\caption{Comparison of the three spatial reconstruction strategies for the shock--vortex interaction problem. The fourth-order ADER--TR1W scheme with WENO7 reconstruction is used on a uniform $1000\times500$ grid with $\mathrm{CFL}=0.2565$. The left and right panels show density profiles along $y=0.5$ at $t=0.30\,\mathrm{s}$ and $t=0.70\,\mathrm{s}$, respectively. The profiles are obtained by averaging the densities in the two rows of cells straddling $y=0.5$.}
\label{fig:sv_hybrid_profiles}
\end{figure}

These observations are consistent with those of Sections~\ref{subsec:hybrid_assessment} and~\ref{subsec:2d_riemann}. Even in complex interactions between oblique shocks and vortical structures, the hybrid strategy achieves oscillation control and resolution comparable to those of fully characteristic reconstruction.
\par\endgroup

\subsubsection{Large-scale high-resolution demonstration}
\label{subsubsec:sv_extreme}

Finally, we demonstrate the robustness and resolving capability of the method on a very high-resolution grid. The shock--vortex interaction problem is solved using the fourth-order ADER--TR1W method on four GPUs, using a uniform $20000\times10000$ grid and a CFL number of $0.2565$. Advancing the solution to $\textcolor{revisiontext}{T_{\mathrm{out}}}=0.7\,\mathrm{s}$ requires $95{,}448$ time steps and a total wall-clock time of $50{,}091.5\,\mathrm{s}$. The aggregate sustained throughput is
\begin{equation}
\mathrm{MCUPS}
=\frac{N_xN_yN_{\mathrm{step}}}{T_{\mathrm{wall}}}\times10^{-6}
\approx 381.09.
\end{equation}
\textcolor{revisiontext}{This corresponds to $95.3$~MCUPS per GPU over $95{,}448$ time steps on the 200-million-cell grid.
To visualise shock structures and fine-scale compressible features, we display mock-schlieren images of the field}
\begin{equation}
\mathrm{Sch}=\log_{10}\!\bigl(1+\lvert\nabla \rho\rvert\bigr),
\qquad
\lvert\nabla \rho\rvert=\sqrt{\left(\frac{\partial \rho}{\partial x}\right)^{2}+\left(\frac{\partial \rho}{\partial y}\right)^{2}}.
\label{eq:sv_mock_schlieren}
\end{equation}

\begin{figure}[!htbp]
\centering
\subfloat[$t=0.1\,\mathrm{s}$]{\includegraphics[width=0.405\linewidth]{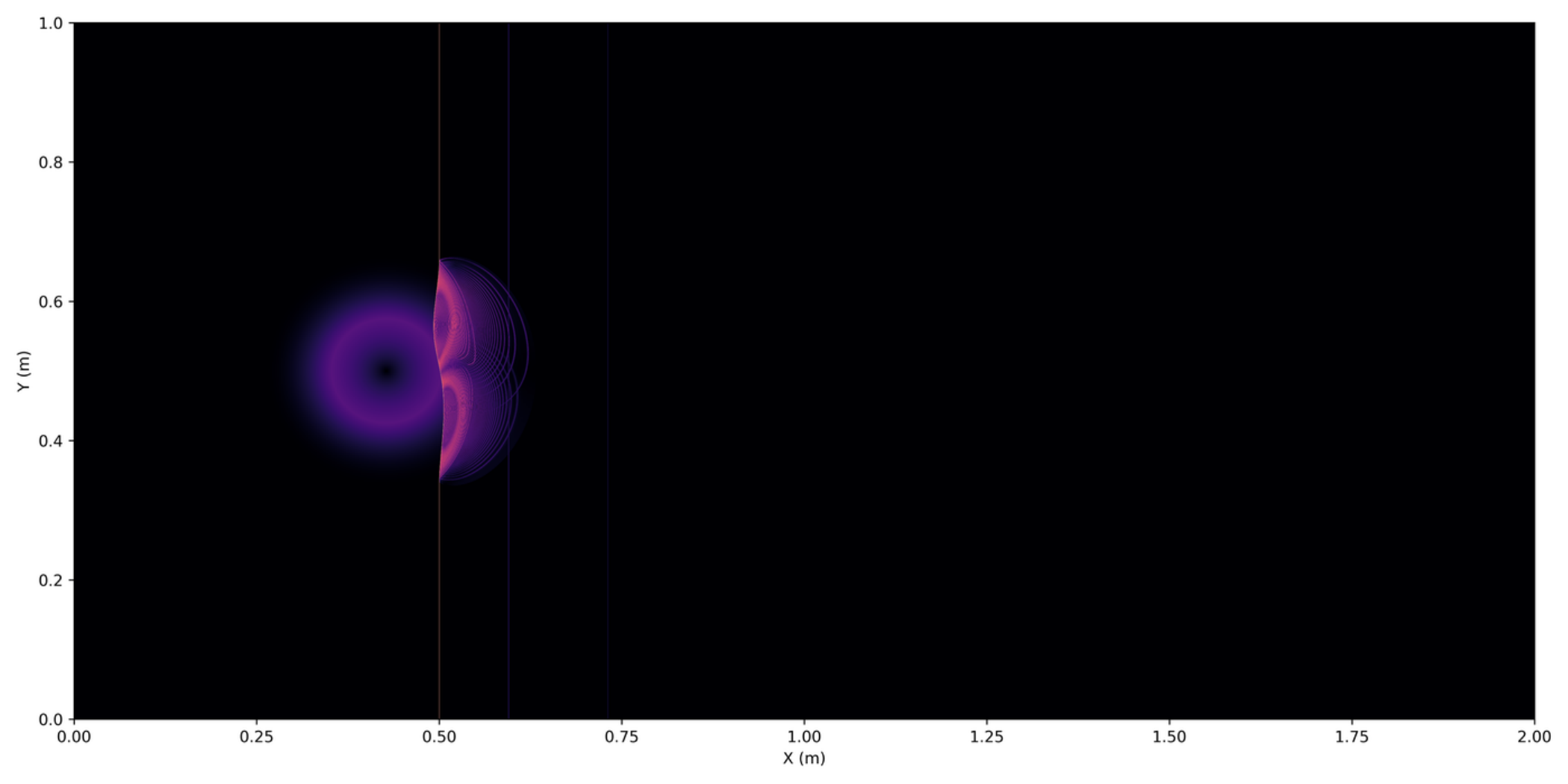}}\hspace{0.025\linewidth}
\subfloat[$t=0.2\,\mathrm{s}$]{\includegraphics[width=0.405\linewidth]{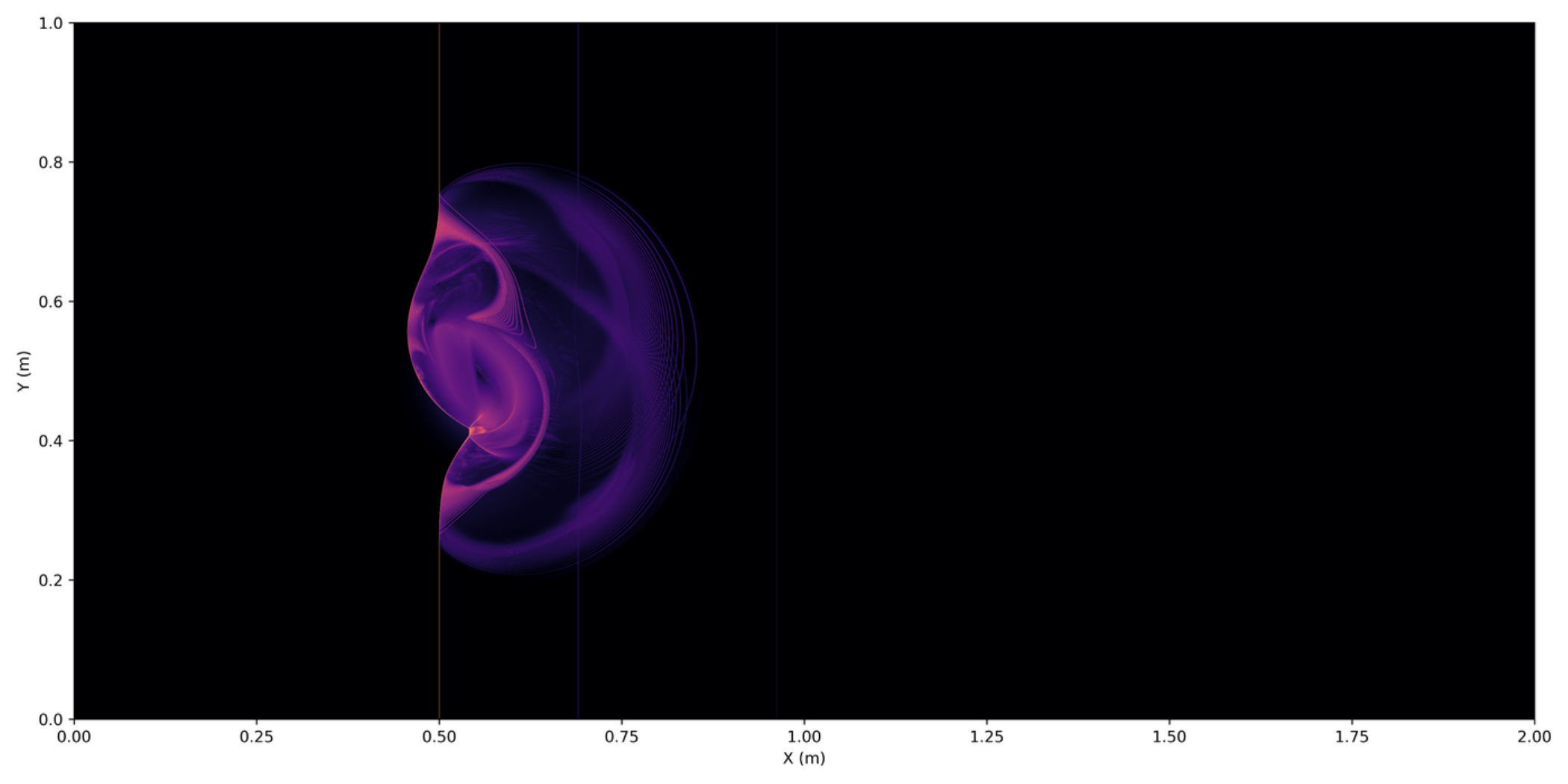}}\\[0.25em]
\subfloat[$t=0.3\,\mathrm{s}$]{\includegraphics[width=0.405\linewidth]{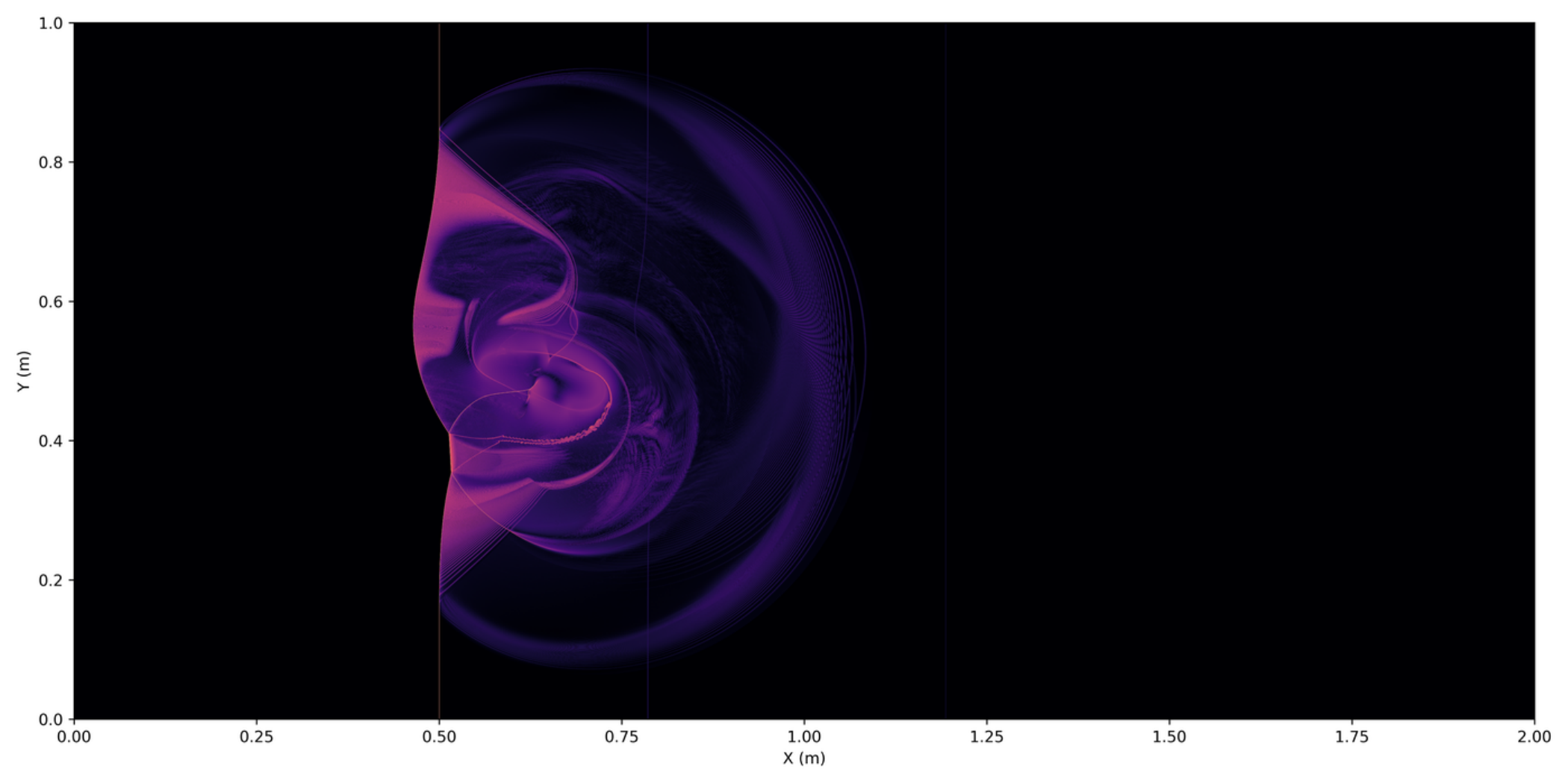}}\hspace{0.025\linewidth}
\subfloat[$t=0.4\,\mathrm{s}$]{\includegraphics[width=0.405\linewidth]{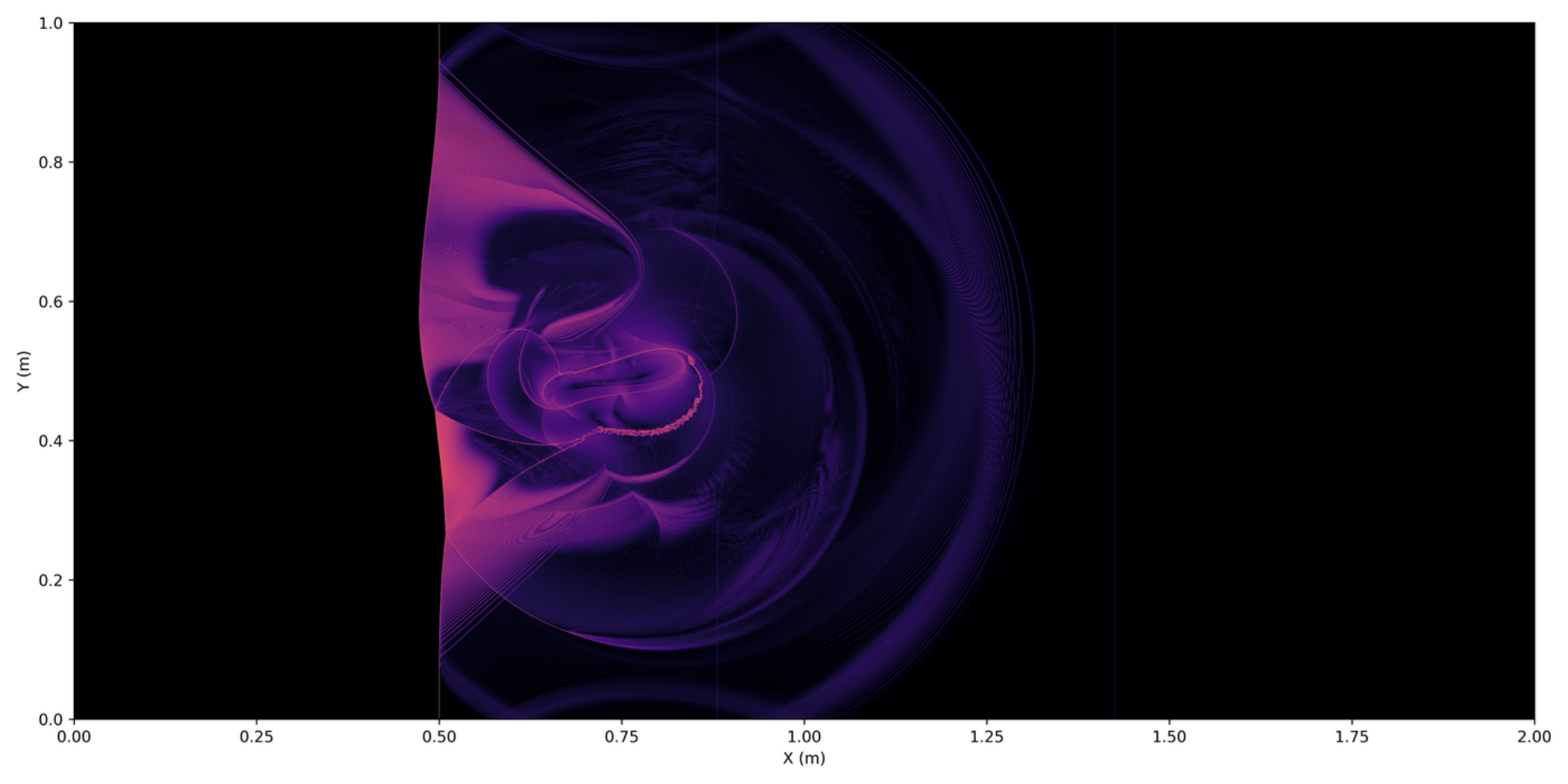}}\\[0.25em]
\subfloat[$t=0.5\,\mathrm{s}$]{\includegraphics[width=0.405\linewidth]{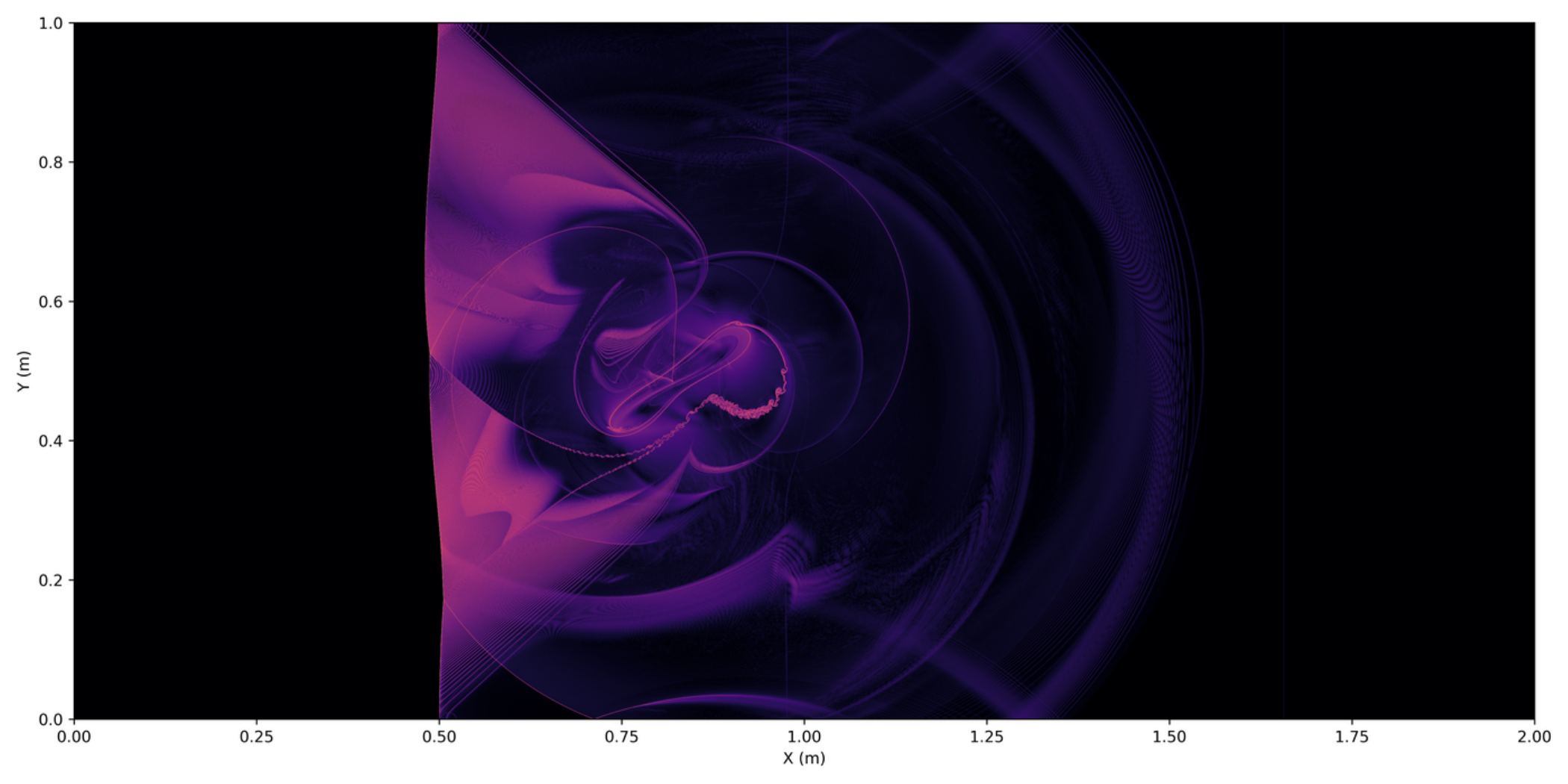}}\hspace{0.025\linewidth}
\subfloat[$t=0.6\,\mathrm{s}$]{\includegraphics[width=0.405\linewidth]{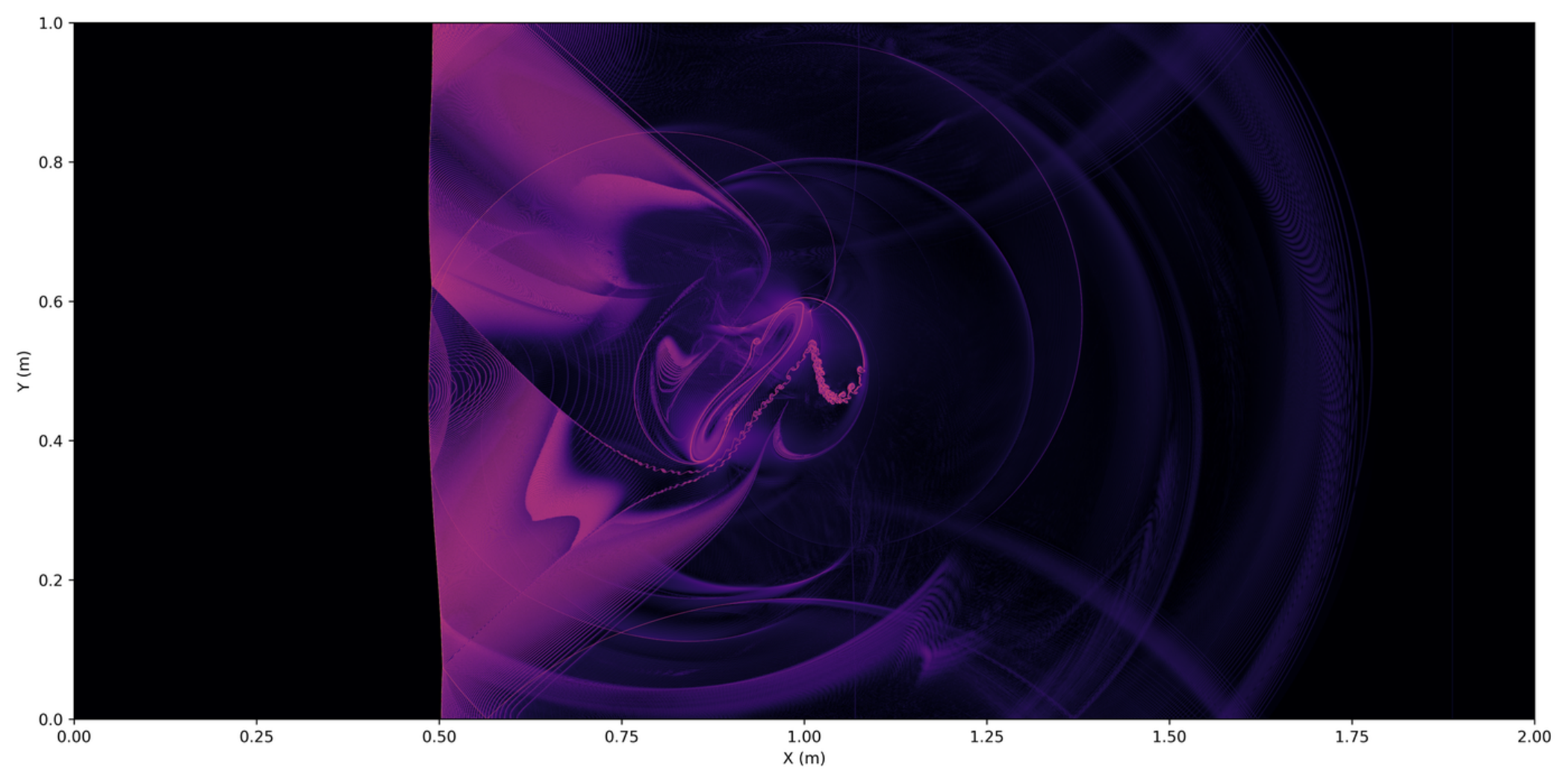}}\\[0.25em]
\includegraphics[width=0.55\linewidth]{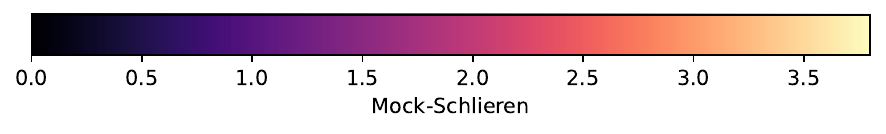}
\caption{Shock--vortex interaction on a $20000\times10000$ grid: temporal evolution of the mock--Schlieren indicator $\mathrm{Sch}$ defined in \autoref{eq:sv_mock_schlieren} at $t=0.1$, $0.2$, $0.3$, $0.4$, $0.5$, and $0.6\,\mathrm{s}$.}
\label{fig:sv_20000x10000_evolution}
\end{figure}

\textcolor{revisiontext}{In particular,} \autoref{fig:sv_20000x10000_evolution} shows the evolution of the flow at several representative times. As the incident vortex approaches the standing shock, the interaction region becomes progressively more distorted, and by $t=0.3\,\mathrm{s}$ the vortex has already crossed the shock, producing a pronounced local bending and loss of symmetry of the shock front. Subsequently, as the transmitted and reflected compressive structures move away from the interaction zone, the large-scale shock geometry gradually re-establishes itself; by $t=0.5\,\mathrm{s}$, the shock front has largely recovered its pre-interaction shape, although fine-scale disturbances persist in its wake. At $t=0.6\,\mathrm{s}$, vortex-core splitting is clearly visible, indicating a substantial reorganisation of the vortical structure after shock passage.

\begin{figure}[!htbp]
\centering
\begin{subfigure}[t]{0.55\linewidth}
\centering\vspace{0pt}
\includegraphics[width=\linewidth]{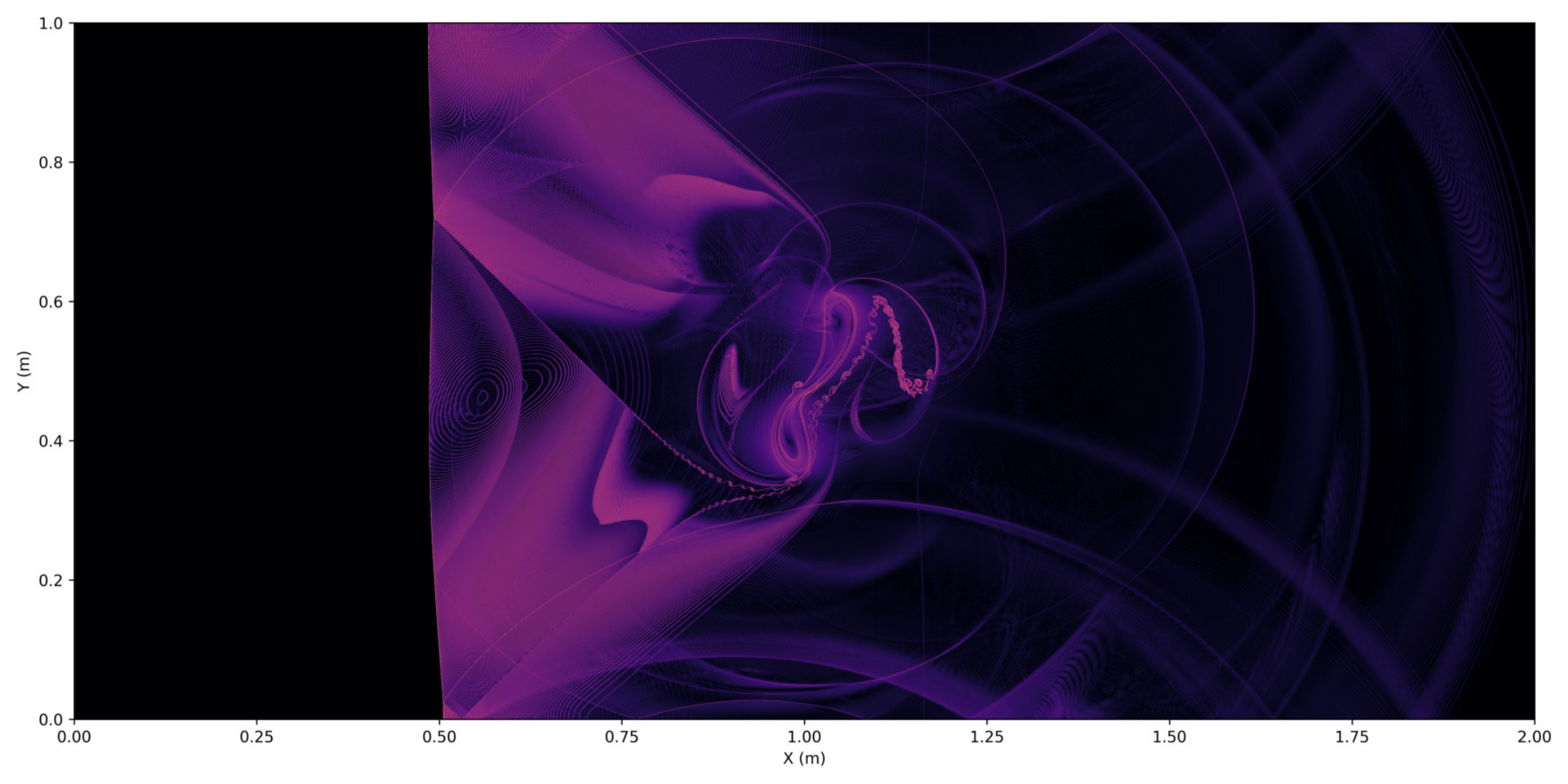}
\caption{Full field at $\textcolor{revisiontext}{T_{\mathrm{out}}}=0.7\,\mathrm{s}$.}
\end{subfigure}\hspace{0.025\linewidth}%
\begin{subfigure}[t]{0.42\linewidth}
\centering\vspace{0pt}
\includegraphics[width=\linewidth]{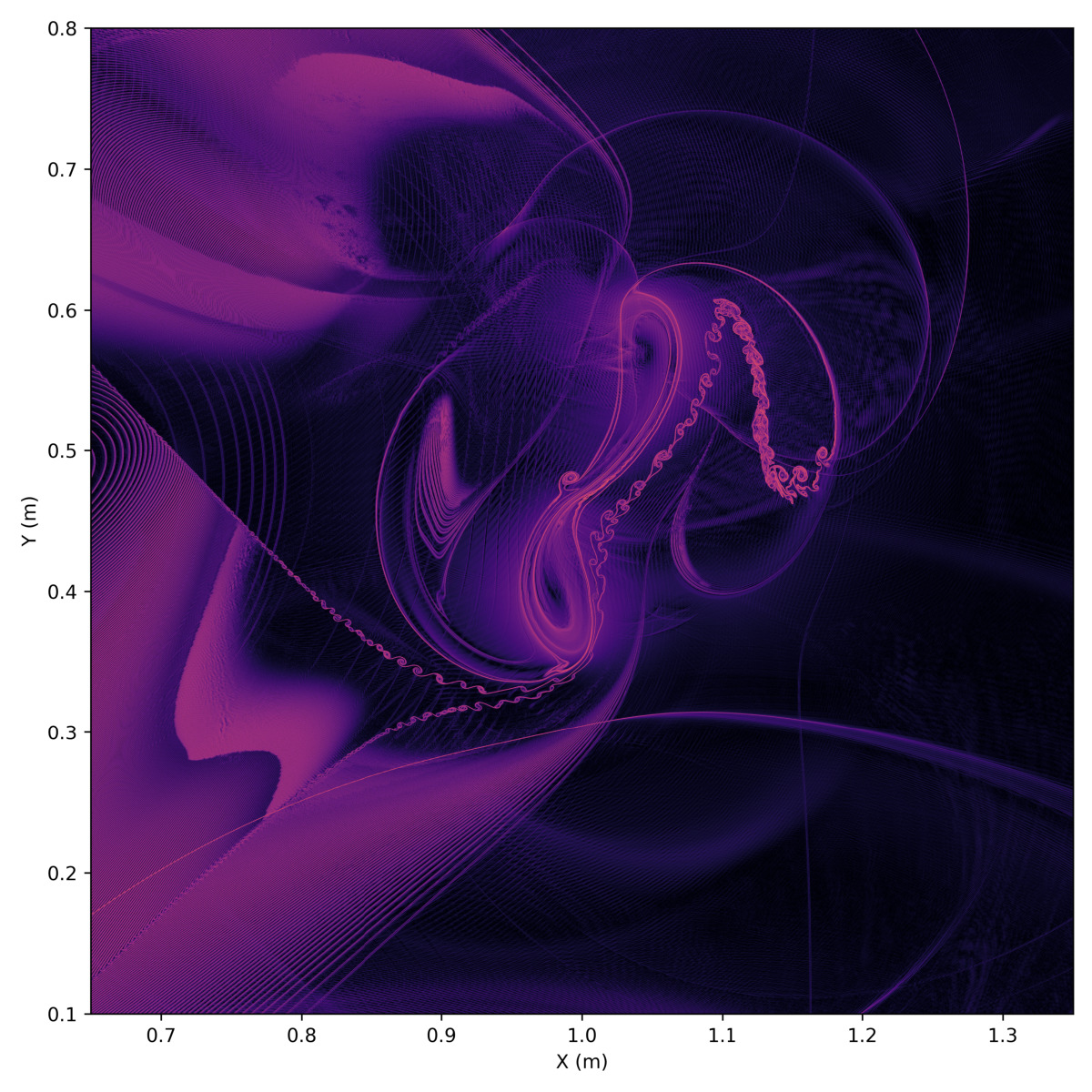}
\caption{Zoomed view of the central interaction region at $\textcolor{revisiontext}{T_{\mathrm{out}}}=0.7\,\mathrm{s}$.}
\end{subfigure}\par\smallskip
\includegraphics[width=0.48\linewidth]{Figs/section4/schlieren_colorbar_horizontal.pdf}
\caption{Shock--vortex interaction on a $20000\times10000$ grid: final mock--Schlieren field at $\textcolor{revisiontext}{T_{\mathrm{out}}}=0.7\,\mathrm{s}$ and a magnified view of the vortex region. The enlarged panel reveals a hierarchy of small-scale structures, including multiple generations of Kelvin--Helmholtz roll-up along the vortex interface and the associated slip line.}
\label{fig:sv_20000x10000_final}
\end{figure}

\begin{samepage}
\autoref{fig:sv_20000x10000_final} shows the flow field at the final time $\textcolor{revisiontext}{T_{\mathrm{out}}}=0.7\,\mathrm{s}$ together with a magnified view of the central vortex region. The full-field image exhibits a rich collection of curved shocks, contact-type layers, and strongly deformed vortex interfaces generated by the long-time interaction. In the zoomed view, the primary vortex is wrapped into thin spiral layers, while both the vortex boundary and the emanating slip line develop successive generations of Kelvin--Helmholtz instability. These nested roll-ups and secondary corrugations span a broad range of scales, demonstrating that the present extreme-resolution computation remains robust while retaining fine-scale structures generated dynamically by the compressible flow.\par
\end{samepage}

\subsection{Bitwise Agreement between CPU and GPU Solutions}
\label{subsec:bitwise_agreement}

With the floating-point settings described in Section~\ref{subsec:cpu_gpu_reproducibility}, the CPU and GPU solutions of both two-dimensional Riemann problems in Section~\ref{subsec:2d_riemann} agree bit for bit at all three orders of accuracy (\autoref{tab:cpu_gpu_error_riemann}).
To examine the sensitivity of the numerical solutions to floating-point arithmetic, we repeat both Riemann problems and the shock--vortex interaction on a single NVIDIA RTX~5080 using fifth-order ADER--TR1W with WENO9 reconstruction.
The two Riemann problems are solved on $256\times256$ grids and the shock--vortex problem on a $1000\times500$ grid.
Each problem is solved twice using the same double-precision code, with only the floating-point compiler settings changed.
The default settings allow the compiler to combine a multiplication and an addition into a fused multiply--add (FMA) operation, rounding only the final result.
Under the controlled settings, the product and the sum are rounded separately, as in the CPU implementation.
Both forms of evaluation are permitted by the IEEE~754 standard~\cite{WhiteheadFitFlorea}.

\begin{samepage}
To examine the evolution of local differences, we compare the density and pressure fields at 200 common physical times for each problem.
For $q\in\{\rho,p\}$, we define the relative difference in cell $i$ and its maximum over the computational domain as
\begin{equation*}
\delta_{q,i}(t)=
\frac{\lvert q_i^{\mathrm{def}}(t)-q_i^{\mathrm{ctrl}}(t)\rvert}
     {\lvert q_i^{\mathrm{ctrl}}(t)\rvert}
\times100\%,
\qquad
M_q(t)=\max_i\delta_{q,i}(t),
\end{equation*}
where the superscripts $\mathrm{def}$ and $\mathrm{ctrl}$ denote the default and controlled builds, respectively.\par
\end{samepage}

\begin{figure}[!htbp]
\centering
\includegraphics[width=0.965\linewidth]{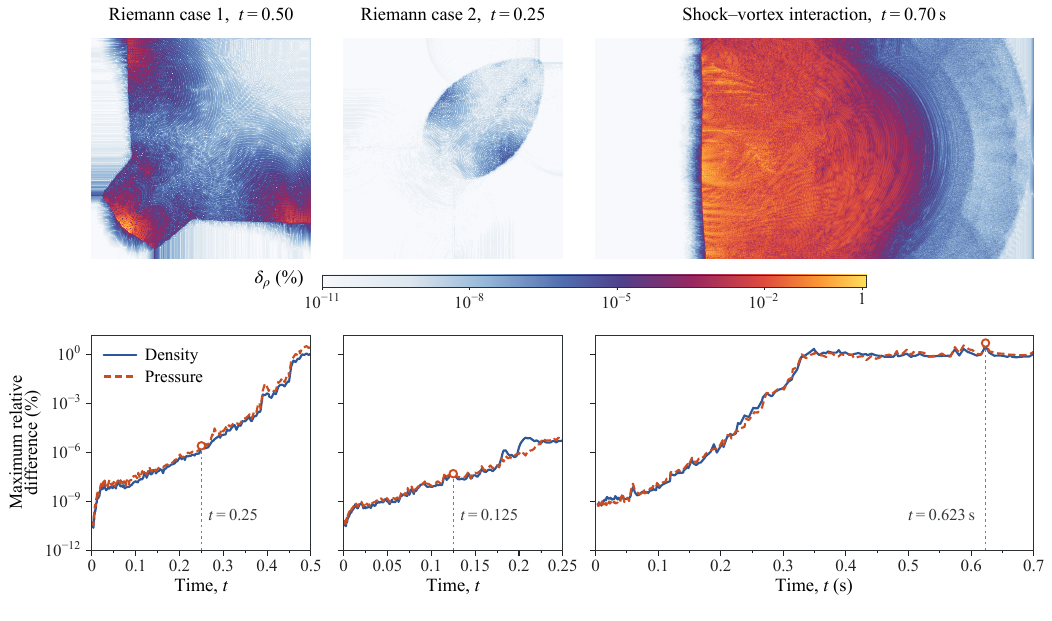}
\caption{Effect of floating-point compiler settings on the double-precision solutions obtained with fifth-order ADER--TR1W on a single NVIDIA RTX~5080. From left to right, the columns show two-dimensional Riemann cases~1 and~2 and the shock--vortex interaction. The upper row shows the local relative density difference $\delta_\rho$ at the respective final times on a common logarithmic colour scale. The lower row shows the evolution of the maximum relative differences in density (solid blue lines) and pressure (dashed orange lines). Open circles indicate the maximum relative pressure difference halfway through each Riemann calculation and the largest sampled pressure difference in the shock--vortex interaction.}
\label{fig:bitwise_agreement}
\end{figure}

\autoref{fig:bitwise_agreement} shows the spatial distribution of the local relative density differences at the final time and the evolution of the maximum relative differences in density and pressure for all three problems.
In Riemann case~2, the maximum relative pressure difference is $4.78\times10^{-8}\%$ halfway through the calculation ($t=0.125$) and reaches only $6.43\times10^{-6}\%$ at the final time $t=0.25$.
At the same time, $t=0.25$, the difference in Riemann case~1 is even smaller, at $2.43\times10^{-6}\%$.
This calculation, however, is only halfway complete.
By $t=0.50$, the maximum relative pressure difference in the shock interaction region has increased by a factor of approximately 1.3~million to $3.16\%$.

A comparison of the final solutions alone can also miss the largest local differences.
In the shock--vortex interaction, the maximum relative differences in pressure and density reach $4.80\%$ and $3.10\%$, respectively, at $t=0.623\,\mathrm{s}$.
Both maxima occur in the same cell, centred at $(0.487,0.859)$.
By the final time $t=0.70\,\mathrm{s}$, the maximum relative pressure difference has fallen to $1.42\%$.
Over the same interval, however, the relative $L^1$ difference in pressure over the entire domain increases from $7.28\times10^{-5}$ to $9.13\times10^{-5}$.
These results show that initially small rounding differences can be substantially amplified during nonlinear wave interactions and that the largest local differences can evolve quite differently from those measured by a global norm.

Even with FMA contraction disabled, the order of summation affects the numerical solution.
We repeat the two Riemann problems on $32\times32$ grids, changing only the grouping of a single sum of WENO9 weights in the GPU implementation.
After just one time step, 304 and 357 of the 4,096 conserved-variable values differ from their CPU counterparts in cases~1 and~2, respectively.
All discrepancies disappear when the same grouping is used on both platforms.
The locality of the ADER formulation allows the fluxes at different faces to be evaluated in parallel while preserving the order of operations at each face.
The CPU and GPU implementations accumulate the WENO weights and the flux contributions from the quadrature points in the same order, round products and sums separately and share the same implementations of the logarithm and exponential functions.
By matching these arithmetic operations, we obtain bitwise-identical CPU and GPU solutions.

To assess reproducibility across hardware architectures, we further compare the solutions computed on an Intel Core i9-14900K processor with those obtained on NVIDIA A100, \textcolor{costrevision}{A800}, H100, H200, RTX~4090~D and RTX~5080 GPUs.
On each GPU, all 2,524,288 conserved-variable values in the final solutions of the three problems agree bit for bit with the CPU results, including those of the shock--vortex interaction after 6,121 time steps.
Bitwise agreement is also obtained in the 36 smooth isentropic vortex tests of Section~\ref{subsec:isentropic_vortex} and in the third- and fourth-order three-dimensional Riemann calculations presented in Section~\ref{subsec:3d_riemann}.
On a single NVIDIA A100, disabling FMA contraction increases the mean wall-clock time per TR1W step by only $16.7\%$, $17.3\%$ and $18.6\%$ for Riemann cases~1 and~2 and the shock--vortex interaction, respectively.

\section{Three-Dimensional Numerical Tests and Performance Analysis}
\label{sec:3d_tests}

\textcolor{entropyrevision}{Building upon the two-dimensional results, this section extends the numerical validation of the proposed schemes to three dimensions.
We first verify the order of accuracy of the schemes using a smooth entropy wave and then investigate a three-dimensional Riemann problem to assess their stability and multidimensional robustness.}
\textcolor{revisiontext}{For the shock--bubble benchmark, we compare the CPU-to-GPU speedups of ADER--TR and HEOC.
Subsequently, we evaluate the parallel scalability of ADER--TR in three dimensions, using the method-of-lines schemes WENO5--RK3 and WENO7--RK4 as the respective third- and fourth-order baselines for strong scaling.
We conclude with a large-scale three-dimensional simulation of the shock--bubble interaction, demonstrating the scheme's practical efficiency and robust shock-capturing capabilities on multi-GPU architectures.
The resulting fine-grid solution serves as the reference for the quantitative comparison of density profiles.}

\begingroup
\color{entropyrevision}
\hypersetup{linkcolor=entropyrevision,citecolor=entropyrevision}
\subsection{Three-Dimensional Advection of a Smooth Entropy Wave}
\label{subsec:3d_entropy_wave}

Following Yang, Pan and Xu~\cite{YangPanXu2025}, we consider the advection of a smooth entropy wave on the periodic domain $\Omega=[0,2]^3$, with constant velocity $(u,v,w)=(1,1,1)$, pressure $p=1$ and $\gamma=1.4$.
The exact density is~given~by
\[
\rho(x,y,z,t)=1+0.2\sin\!\bigl(\pi(x+y+z-3t)\bigr).
\]

Having established the bitwise agreement between the CPU and GPU solutions in Section~\ref{subsec:bitwise_agreement}, we perform all computations for this test on a single NVIDIA RTX~5080 GPU.
We employ third-order ADER--TR1 with WENO5 and fourth-order ADER--TR1W with WENO7 on a sequence of four uniformly refined Cartesian grids, using HEOC--EVILIN for start-up.
The conserved variables are initialised with their exact cell averages.
At $T_{\mathrm{out}}=2$, we evaluate the density errors in the discrete $L^1$ and $L^2$ norms using the exact cell averages as reference.
As shown in Table~\ref{tab:3d_entropy_convergence}, both schemes attain their respective design orders of accuracy in three dimensions.

\begin{table}[!htbp]
\centering
\small
\color{entropyrevision}
\captionsetup{position=top,labelfont+={color=entropyrevision},textfont+={color=entropyrevision}}
\setlength{\tabcolsep}{4.5pt}
\renewcommand{\arraystretch}{1.16}
\caption{Density errors and observed convergence rates for the three-dimensional advection of a smooth entropy wave at $T_{\mathrm{out}}=2$.}
\label{tab:3d_entropy_convergence}
\begin{tabular}{@{}rrrrr@{\hspace{10pt}}rrrr@{}}
\toprule
 & \multicolumn{4}{c}{ADER--TR1 / WENO5} & \multicolumn{4}{c}{ADER--TR1W / WENO7} \\
\cmidrule(lr){2-5}\cmidrule(lr){6-9}
Grid & $E_1$ & $\mathcal O_1$ & $E_2$ & $\mathcal O_2$
     & $E_1$ & $\mathcal O_1$ & $E_2$ & $\mathcal O_2$ \\
\midrule
$16^3$  & $1.87134\times10^{-2}$ & --    & $7.17654\times10^{-3}$ & --    & $1.32186\times10^{-3}$ & --    & $5.78056\times10^{-4}$ & --    \\
$32^3$  & $1.36603\times10^{-3}$ & 3.776 & $5.28601\times10^{-4}$ & 3.763 & $2.97008\times10^{-5}$ & 5.476 & $1.29967\times10^{-5}$ & 5.475 \\
$64^3$  & $1.33075\times10^{-4}$ & 3.360 & $5.21835\times10^{-5}$ & 3.341 & $1.13974\times10^{-6}$ & 4.704 & $4.30170\times10^{-7}$ & 4.917 \\
$128^3$ & $1.54718\times10^{-5}$ & 3.105 & $6.07479\times10^{-6}$ & 3.103 & $6.16620\times10^{-8}$ & 4.208 & $2.38669\times10^{-8}$ & 4.172 \\
\bottomrule
\end{tabular}
\end{table}
\endgroup

\subsection{Three-Dimensional Eight-Octant Riemann Problem}
\label{subsec:3d_riemann}

{\color{revisiontext}\hypersetup{linkcolor=revisiontext,citecolor=revisiontext}%
We consider Case~10 of Hoppe et al.~\cite{3DRie} on the unit cube \(\Omega=[0,1]^3\).
The initial states in \autoref{tab:3d_riemann_ic} generate a shock at each of the twelve interfaces between adjacent octants.}
The computation uses a uniform Cartesian mesh of \(256\times256\times256\) cells, and the solution is advanced to the final time \(t=0.2\). Transmissive boundary conditions are imposed on all domain boundaries.

\begin{table}[!htbp]
\centering
\small
\setlength{\tabcolsep}{6pt}
\renewcommand{\arraystretch}{1.08}
\caption{Initial states for the three-dimensional eight-octant Riemann problem. The primitive variables are $(\rho,u,v,w,p)$.}
\label{tab:3d_riemann_ic}
\begin{tabular}{cccccccccc}
\toprule
Octant & $x$ & $y$ & $z$ & $\rho$ & $u$ & $v$ & $w$ & $p$ \\
\midrule
1 & $[0.5,1]$   & $[0.5,1]$   & $[0,0.5)$   & 0.137993 & 0.000000 & 0.000000 & 1.206045 & 0.029032 \\
2 & $[0,0.5)$   & $[0.5,1]$   & $[0,0.5)$   & 0.532258 & 1.206045 & 0.000000 & 1.206045 & 0.300000 \\
3 & $[0,0.5)$   & $[0,0.5)$   & $[0,0.5)$   & 1.500000 & 1.206045 & 1.206045 & 1.206045 & 1.500000 \\
4 & $[0.5,1]$   & $[0,0.5)$   & $[0,0.5)$   & 0.532258 & 0.000000 & 1.206045 & 1.206045 & 0.300000 \\
5 & $[0.5,1]$   & $[0.5,1]$   & $[0.5,1]$   & 0.532258 & 0.000000 & 0.000000 & 0.000000 & 0.300000 \\
6 & $[0,0.5)$   & $[0.5,1]$   & $[0.5,1]$   & 0.137993 & 1.206045 & 0.000000 & 0.000000 & 0.029032 \\
7 & $[0,0.5)$   & $[0,0.5)$   & $[0.5,1]$   & 0.532258 & 1.206045 & 1.206045 & 0.000000 & 0.300000 \\
8 & $[0.5,1]$   & $[0,0.5)$   & $[0.5,1]$   & 0.137993 & 0.000000 & 1.206045 & 0.000000 & 0.029032 \\
\bottomrule
\end{tabular}
\end{table}

We run third-order ADER--TR1 and fourth-order ADER--TR1W on both the CPU and a single GPU of the same platform.
For both schemes, the CPU and GPU solutions are bitwise identical in all components.
\autoref{tab:cpu_gpu_error_3d_riemann} reports the density discrepancies over the full three-dimensional mesh as a representative comparison, using the measures in \autoref{eq:error}.
All four statistics are zero for both schemes; the visualisations below therefore show only the GPU solution fields.

\begin{table}[!t]
\centering
\small
\setlength{\tabcolsep}{10pt}
\renewcommand{\arraystretch}{1.05}
\begin{tabular}{lcccc}
\hline
Scheme & $\Delta_{\max}$ & $\Delta_{\text{avg}}$ & RMSE & $\Delta_{\max\%}$ \\ \hline
ADER--TR1, third order & $0.0$ & $0.0$ & $0.0$ & $0.0$ \\
ADER--TR1W, fourth order & $0.0$ & $0.0$ & $0.0$ & $0.0$ \\
\hline
\end{tabular}
\caption{CPU--GPU density discrepancies for the three-dimensional eight-octant Riemann problem, illustrating bitwise reproducibility for the ADER--TR schemes considered.}
\label{tab:cpu_gpu_error_3d_riemann}
\end{table}

\begin{figure}[!htbp]
\centering
\includegraphics[width=0.775\linewidth]{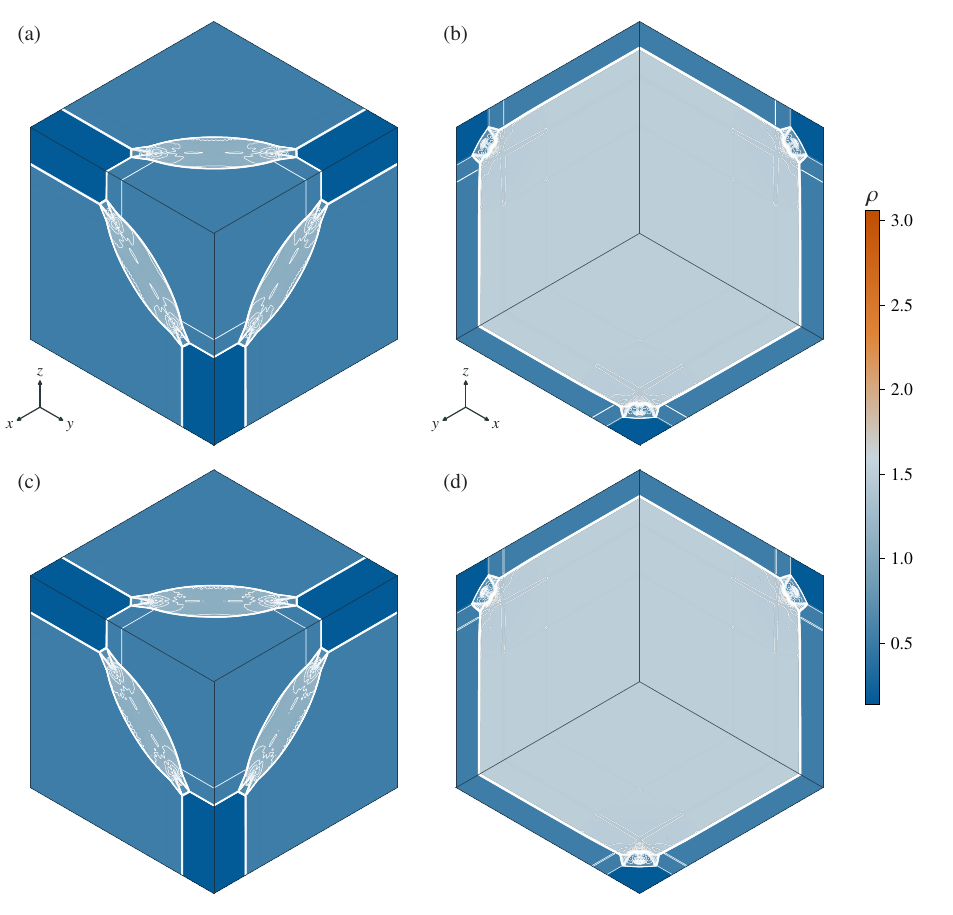}
\captionsetup{labelfont+={color=revisiontext},textfont+={color=revisiontext}}
\caption{Density on the cube faces for Case~10 at \(T_{\mathrm{out}}=0.2\) on a \(256^3\) mesh.
The upper row shows third-order ADER--TR1 (\(\mathrm{CFL}=0.2280\)) and the lower row shows fourth-order ADER--TR1W (\(\mathrm{CFL}=0.1710\)).
The \((1,1,1)\) view in (a) and (c) shows the lens-shaped regions between curved shocks. The \((-1,-1,-1)\) view in (b) and (d) shows the low-density edge bands.
All four panels share one density scale. White contour levels are specified at intervals of \(0.05\) from \(0.16\) to \(1.71\) in the left column and from \(0.52\) to \(1.92\) in the right column.}
\label{fig:3d_riemann_views}
\end{figure}

{\color{revisiontext}\hypersetup{linkcolor=revisiontext,citecolor=revisiontext}%
\autoref{fig:3d_riemann_views} shows the density on the cube faces at \(T_{\mathrm{out}}=0.2\) for third-order ADER--TR1 and fourth-order ADER--TR1W.
In panels (a) and (c), two curved shock fronts enclose a lens-shaped region of elevated density on each visible face.
In panels (b) and (d), planar shocks separate broad regions of nearly uniform density from lower-density bands along the cube edges.
Weak localised artefacts remain visible along parts of the initial discontinuity planes as start-up errors generated by the sharp jumps in the initial data.
Kucha\v{r}\'{i}k et al.~\cite{Kucharik2006} and Popov~\cite{Popov2025} also found a lens-shaped high-density region on a cube face in a related eight-octant problem with two initial density levels.
At both orders, the shape and arrangement of the shock fronts are in good qualitative agreement with those in the Case~10 reference solution of Hoppe et al.~\cite{3DRie}.}

\subsection{Three-Dimensional Single-Material Shock--Bubble Benchmark}
\label{subsec:3d_shock_bubble}

\begin{figure}[!htbp]
\centering
\includegraphics[width=0.923\textwidth]{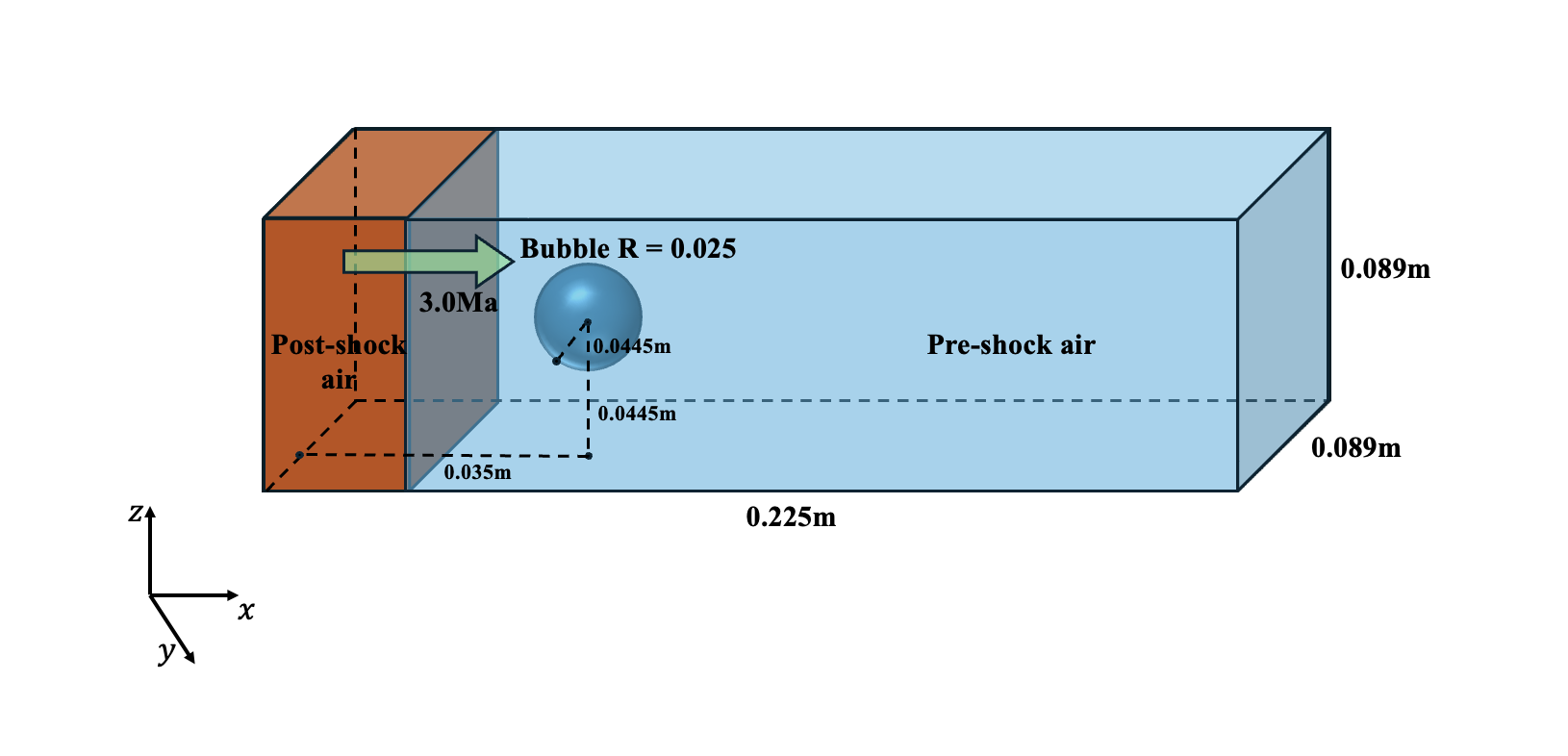}
\caption{Initial configuration of the three-dimensional single-material shock--bubble benchmark. A planar Mach $3$ shock, initially located at $x=x_s$, propagates in the positive $x$-direction through air and impacts a spherical light bubble of radius $R$ centred at $(x_c,y_c,z_c)$.}
\label{fig:3d_shock_bubble_setup}
\end{figure}

\reviewchange{For the remaining performance tests and the subsequent large-scale run, we extend the two-dimensional shock--bubble configuration of Bagabir and Drikakis~\cite{Bagabir2001} to three dimensions using a spherical low-density bubble.} This configuration combines simple Cartesian geometry, strong compressibility, and genuinely three-dimensional deformation of a density interface after shock impact, making it suitable for both throughput-oriented measurements and large-scale robustness studies. The initial configuration is shown in \autoref{fig:3d_shock_bubble_setup}.

A planar Mach-$3$ shock propagates in the positive $x$-direction and interacts with a spherical low-density bubble initially at rest and in pressure equilibrium with the surrounding gas.
A single ideal-gas equation of state with $\gamma=1.4$ is used throughout the domain.
The post-shock state follows from the Rankine--Hugoniot relations.

{\color{revisiontext}The initial condition is
\[
(\rho,u,v,w,p)(x,y,z,0)=
\begin{cases}
(\rho_s,u_s,0,0,p_s), & x<x_s,\\[2pt]
(\rho_b,0,0,0,p_b), & (x,y,z)\in B,\\[2pt]
(\rho_0,0,0,0,p_0), & x\ge x_s,\ (x,y,z)\notin B,
\end{cases}
\]
where $B$ is the spherical bubble of radius $R=0.025\,\mathrm{m}$ centred at
$(x_c,y_c,z_c)=(0.035,\,0.0445,\,0.0445)\,\mathrm{m}$.}
The geometric and thermodynamic parameters are listed in \autoref{tab:3d_shock_bubble_ic}.
Transmissive boundary conditions are imposed on all six domain boundaries.

\begin{table}[!htbp]
\centering
\small
\setlength{\tabcolsep}{8pt}
\renewcommand{\arraystretch}{1.08}
\begin{tabular}{lll}
\toprule
Category & Quantity & Value \\
\midrule
Global parameters & $\gamma$ & $1.4$ \\
& $\Omega$ & $[0,0.225]\times[0,0.089]\times[0,0.089]$ \\
& $M_s$ & $3.0$ \\
& $x_s$ & $0.005$ \\
& $(x_c,y_c,z_c)$ & $(0.035,\,0.0445,\,0.0445)$ \\
& $R$ & $0.025$ \\
\midrule
Pre-shock air & $(\rho_0,u_0,v_0,w_0,p_0)$ & $(1.29,\,0,\,0,\,0,\,101325)$ \\
Post-shock air & $(\rho_s,u_s,v_s,w_s,p_s)$ & $(4.975714,\,736.911,\,0,\,0,\,1.047025\times10^{6})$ \\
Bubble state & $(\rho_b,u_b,v_b,w_b,p_b)$ & $(0.214,\,0,\,0,\,0,\,101325)$ \\
\bottomrule
\end{tabular}
\caption{Initial data for the three-dimensional single-material shock--bubble benchmark. Primitive variables are $(\rho,u,v,w,p)$. All dimensional quantities are given in SI units.}
\label{tab:3d_shock_bubble_ic}
\end{table}

\subsubsection{GPU speedup comparison on a large grid}
\label{subsubsec:3d_sb_speedup}

We next compare how effectively the HEOC and ADER--TR methods benefit from GPU execution using the
three-dimensional single-material shock--bubble benchmark introduced above. \textcolor{costrevision}{For the speedup measurements, we advance the solution for 50 time steps on a uniform $512\times224\times224$ grid.} For each order, we measure the
wall-clock times on CPU and GPU and define the CPU--GPU speedup by
\(
S=t_{\mathrm{CPU}}/t_{\mathrm{GPU}}.
\)
{\color{costrevision}\hypersetup{linkcolor=costrevision,citecolor=costrevision}%
Table~\ref{tab:3d_sb_runtime_spill} reports the register spill counts measured on the same grid. Although both the third- and fourth-order HEOC schemes use four quadrature points per face, the number of spill instructions per time step increases from $4.15\times10^9$ at third order to $1.93\times10^{10}$ at fourth order. Neither ADER--TR kernel executes any register spill loads or stores after start-up. Table~\ref{tab:3d_sb_speedup_ratio} compares the CPU--GPU speedups of the two methods through the ratio $S_{\mathrm{TR}}/S_{\mathrm{HEOC}}$.}

\begin{table}[!htbp]
\centering
\small
\setlength{\tabcolsep}{9pt}
\renewcommand{\arraystretch}{1.10}
\captionsetup{labelfont+={color=costrevision},textfont+={color=costrevision}}
{\color{costrevision}
\begin{tabular}{@{}clrrr@{}}
\toprule
Order & Scheme & Spill loads & Spill stores & Total \\
\midrule
3 & ADER--HEOC & 2,191,472,640 & 1,953,889,920 & 4,145,362,560 \\
 & ADER--TR1 & 0 & 0 & 0 \\
\addlinespace[2pt]
4 & ADER--HEOC & 8,323,897,344 & 10,964,760,576 & 19,288,657,920 \\
 & ADER--TR1W & 0 & 0 & 0 \\
\bottomrule
\end{tabular}}
\caption{Warp-level register spill loads and stores on the A800 for the three-dimensional shock--bubble interaction. Counts are summed over all quadrature points on $x$-normal faces during the first HEOC start-up step and the first ADER--TR step after start-up.}
\label{tab:3d_sb_runtime_spill}
\end{table}

\begin{table}[!htbp]
\centering
\small
\setlength{\tabcolsep}{14pt}
\renewcommand{\arraystretch}{1.16}
\begin{tabular}{cc}
\hline
Order & $S_{\mathrm{TR}}/S_{\mathrm{HEOC}}$ \\
\hline
3 & 1.251 \\
4 & 3.682 \\
\hline
\end{tabular}
\caption{Three-dimensional single-material shock--bubble benchmark ($512\times224\times224$):
ratio of GPU speedups $S=t_{\mathrm{CPU}}/t_{\mathrm{GPU}}$ between TR and HEOC on the same
CPU/GPU platform.}
\label{tab:3d_sb_speedup_ratio}
\end{table}

{\color{revisiontext}
The three-dimensional results reveal a clear order-dependent shift in the dominant GPU
bottleneck. At third order, the advantage of TR over HEOC remains visible but is noticeably
less pronounced than in the corresponding two-dimensional test. The reason is that, although
the Cauchy--Kovalevskaya (CK) procedure in HEOC already generates enough intermediate
quantities to exceed the available per-thread private storage, the excess at this order is still
moderate. After moving from two to three dimensions, however, the additional $z$-direction
substantially increases the amount of state data that must be loaded and stored during each
update. At third order, this increase in raw data traffic becomes a stronger performance limiter
than the still-manageable growth of CK temporaries, thereby reducing the relative GPU-speedup
advantage of TR over HEOC.

The situation changes markedly at fourth order. Once the extra spatial dimension is introduced,
the number of CK-generated intermediate variables in HEOC grows much more rapidly than in
the two-dimensional case, leading to severe register pressure in the GPU kernels. As a result, a
substantial fraction of these temporaries can no longer be retained in fast on-chip storage and
are spilled to slower off-chip memory, where access is far more expensive. This spilling contributes to the loss of GPU efficiency in HEOC. By contrast, the TR formulation
avoids the heavy accumulation of CK intermediate quantities and therefore remains much less
sensitive to the dimensional increase. Consequently, the ratio
\(
S_{\mathrm{TR}}/S_{\mathrm{HEOC}}
\)
rises sharply to $3.682$ at fourth order. Overall, these results indicate that in three dimensions
the relative benefit of TR is modest at moderate order, where increased raw data movement is
still influential, but becomes substantial at higher order, where the rapid growth of CK
intermediate variables makes HEOC increasingly unfavourable for GPU execution.}

\subsubsection{Strong scaling on multi-GPU systems}
\label{subsubsec:3d_sb_strong_scaling}

The three-dimensional shock--bubble benchmark uses a uniform $512\times224\times224$ grid and $50$ time steps on one, two, four and eight GPUs.
The reported timings are arithmetic means of three runs.
The third-order TR--RK pair uses WENO5 and the fourth-order pair uses WENO7, with the same spatial reconstruction and EVILIN solver within each pair.
The timing and scaling definitions follow \autoref{eq:pure_step_time} and \autoref{eq:pure_scaling}; third- and fourth-order TR use $49$ and $48$ pure-update steps, respectively.
The three-dimensional throughput is
\begin{equation}
\mathrm{MCUPS}_n^{\mathrm{pure}}=\frac{N_xN_yN_z}{\tau_n}\times10^{-3},
\end{equation}
where $\tau_n$ is measured in milliseconds.
The results are summarised in \autoref{tab:3d_sb_strong_scaling}.

\begin{table}[!htbp]
\centering
\small
\setlength{\tabcolsep}{6pt}
\renewcommand{\arraystretch}{1.11}
\begin{tabular}{crrrrr}
\hline
\#GPUs & $T_n$ (ms) & $T_n^{\mathrm{pure}}$ (ms) & $S_n^{\mathrm{pure}}$ & $\eta_n^{\mathrm{pure}}$ & MCUPS$^{\mathrm{pure}}$ \\
\hline
\multicolumn{6}{c}{\textbf{ADER--TR1, third order}}\\
\hline
1 & 60751.589 & 54901.497 & 1.000 & 100.0\% & 22.93 \\
2 & 30980.469 & 28015.479 & 1.960 & 98.0\% & 44.93 \\
4 & 16211.224 & 14687.376 & 3.738 & 93.5\% & 85.71 \\
8 & 9007.961 & 8172.584 & 6.718 & 84.0\% & 154.03 \\
\hline
\multicolumn{6}{c}{\textbf{WENO5--RK3}}\\
\hline
1 & 81616.035 & 81616.035 & 1.000 & 100.0\% & 15.74 \\
2 & 42064.517 & 42064.517 & 1.940 & 97.0\% & 30.54 \\
4 & 22812.703 & 22812.703 & 3.578 & 89.4\% & 56.31 \\
8 & 12750.649 & 12750.649 & 6.401 & 80.0\% & 100.74 \\
\hline
\multicolumn{6}{c}{\textbf{ADER--TR1W, fourth order}}\\
\hline
1 & 182290.410 & 102350.441 & 1.000 & 100.0\% & 12.05 \\
2 & 93213.092 & 52613.006 & 1.945 & 97.3\% & 23.44 \\
4 & 48359.572 & 27551.934 & 3.715 & 92.9\% & 44.76 \\
8 & 25061.941 & 14590.151 & 7.015 & 87.7\% & 84.52 \\
\hline
\multicolumn{6}{c}{\textbf{WENO7--RK4}}\\
\hline
1 & 177749.354 & 177749.354 & 1.000 & 100.0\% & 7.23 \\
2 & 93166.747 & 93166.747 & 1.908 & 95.4\% & 13.79 \\
4 & 49493.708 & 49493.708 & 3.591 & 89.8\% & 25.95 \\
8 & 26926.059 & 26926.059 & 6.601 & 82.5\% & 47.70 \\
\hline
\end{tabular}
\caption{Three-dimensional shock--bubble benchmark \textcolor{revisiontext}{($512\times224\times224$, $50$ steps)}: three-run mean timings and pure-update strong scaling on one, two, four and eight GPUs. Columns follow \autoref{tab:sv_strong_scaling_tr_heoc}; third- and fourth-order TR use $49$ and $48$ pure-update steps, respectively.}
\label{tab:3d_sb_strong_scaling}
\end{table}

The TR schemes retain a clear per-step cost advantage in three dimensions.
\textcolor{revisiontext}{A complete pure-update step of third-order TR} requires only $68.6\%$ of the WENO5--RK3 time on one GPU and $65.4\%$ on eight GPUs.
For fourth-order TR, the corresponding fractions of the WENO7--RK4 time are $60.0\%$ and $56.4\%$.
The relative cost advantage therefore grows with GPU count for both orders.
On eight GPUs, third- and fourth-order TR \textcolor{revisiontext}{reach} pure-update efficiencies of $84.0\%$ and $87.7\%$, exceeding the corresponding RK efficiencies of $80.0\%$ and $82.5\%$.
\textcolor{revisiontext}{ADER--TR1W} sustains $84.52$~MCUPS, compared with $47.70$~MCUPS for \textcolor{revisiontext}{WENO7--RK4}.
These results show that the one-step formulation combines lower update cost with efficient multi-GPU scaling.

\textcolor{revisiontext}{For the cost estimate at a common physical time}, the same $0.9$ safety factor and multidimensional scaling give CFL values of $0.30$ for RK3 and $0.2808$ for RK4, while third- and fourth-order TR use $0.228$ and $0.171$\textcolor{revisiontext}{, respectively}.
The cost projection in \autoref{eq:cfl_cost_ratio} shows that TR remains less expensive at every tested GPU count.
On eight GPUs, its projected pure-advancement cost to the same physical time is $86.1\%$ of \textcolor{revisiontext}{the WENO5--RK3 cost} at third order and $92.7\%$ of \textcolor{revisiontext}{the WENO7--RK4 cost} at fourth order, retaining an advantage even when the larger RK time steps are taken into account.

\subsubsection{Large-scale simulation on eight GPUs}
\label{subsubsec:3d_sb_large_scale}

\textcolor{revisiontext}{Finally, to further assess the method in a large and computationally demanding
three-dimensional setting, we perform a substantially larger simulation of the
single-material shock--bubble benchmark using the fourth-order ADER--TR1W
scheme. The computation is carried out on eight GPUs with a uniform
$1120 \times 440 \times 440$ mesh, corresponding to $2.16832 \times 10^{8}$
cells. The solution is advanced to $t = 10^{-4}$~s, which requires 7048 time
steps and a total wall-clock time of 15797~s. Including the HEOC start-up, this
corresponds to an aggregate sustained throughput of 96.74 MCUPS, or
equivalently 12.09 MCUPS per GPU.}

\begin{figure}[!htbp]
\centering
\includegraphics[width=0.45\textwidth]{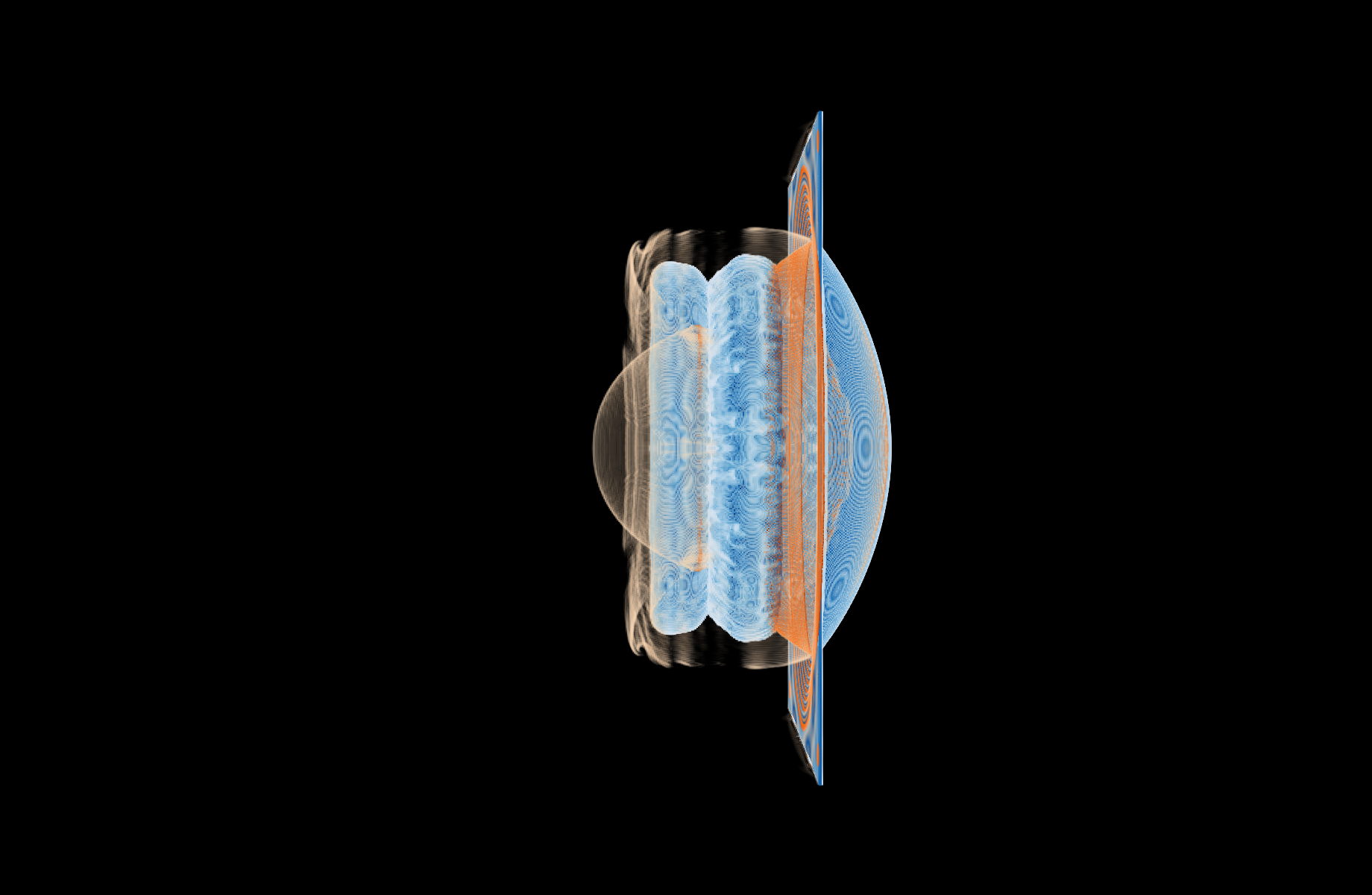}\hspace{0.014\textwidth}%
\includegraphics[width=0.45\textwidth]{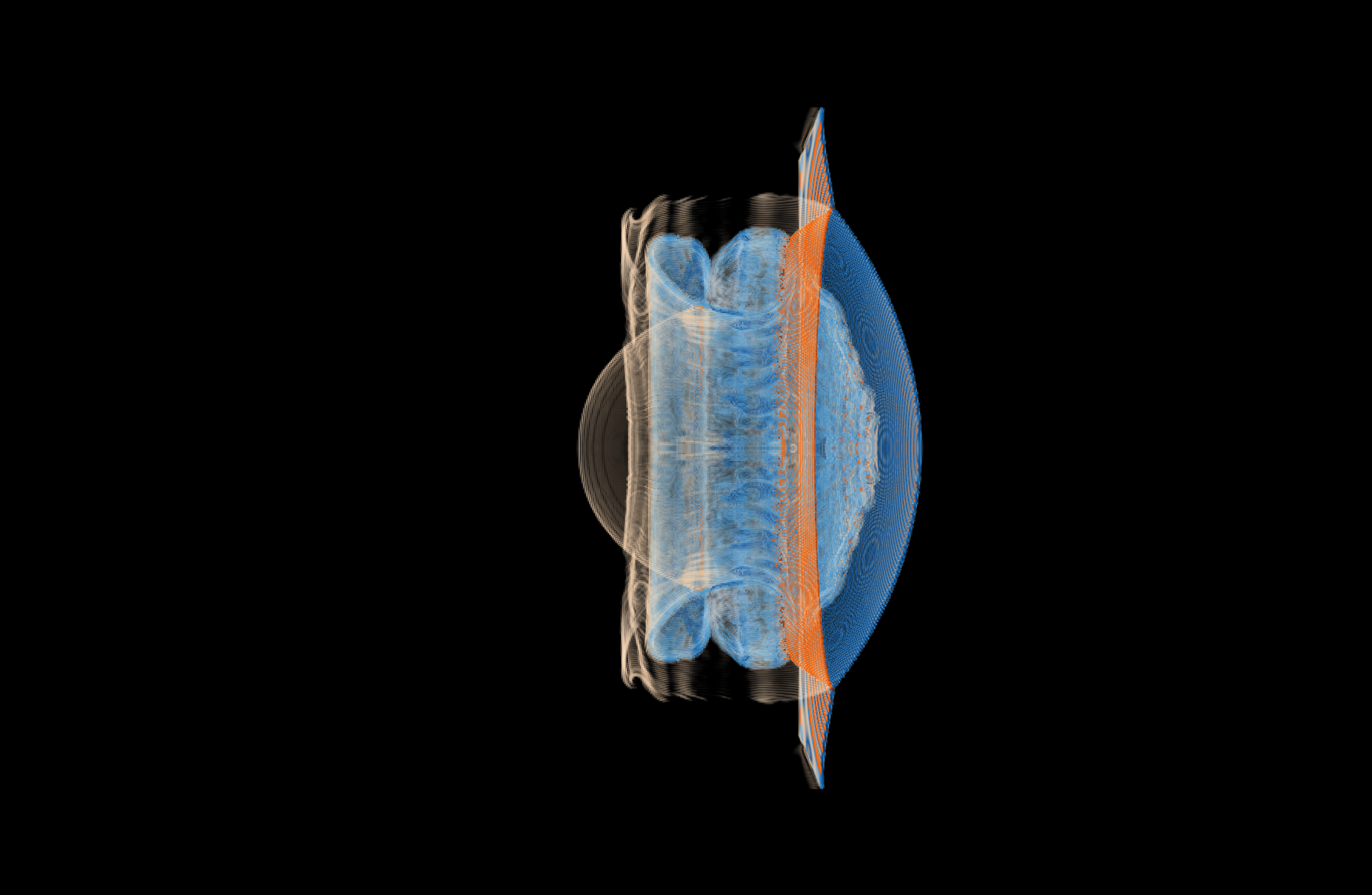}\par
\smallskip
\includegraphics[width=0.86\textwidth]{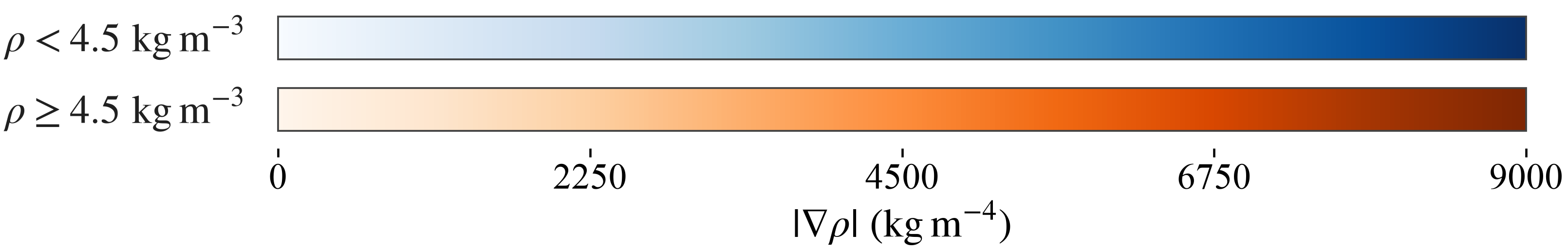}\par
\smallskip
\includegraphics[width=0.85\textwidth]{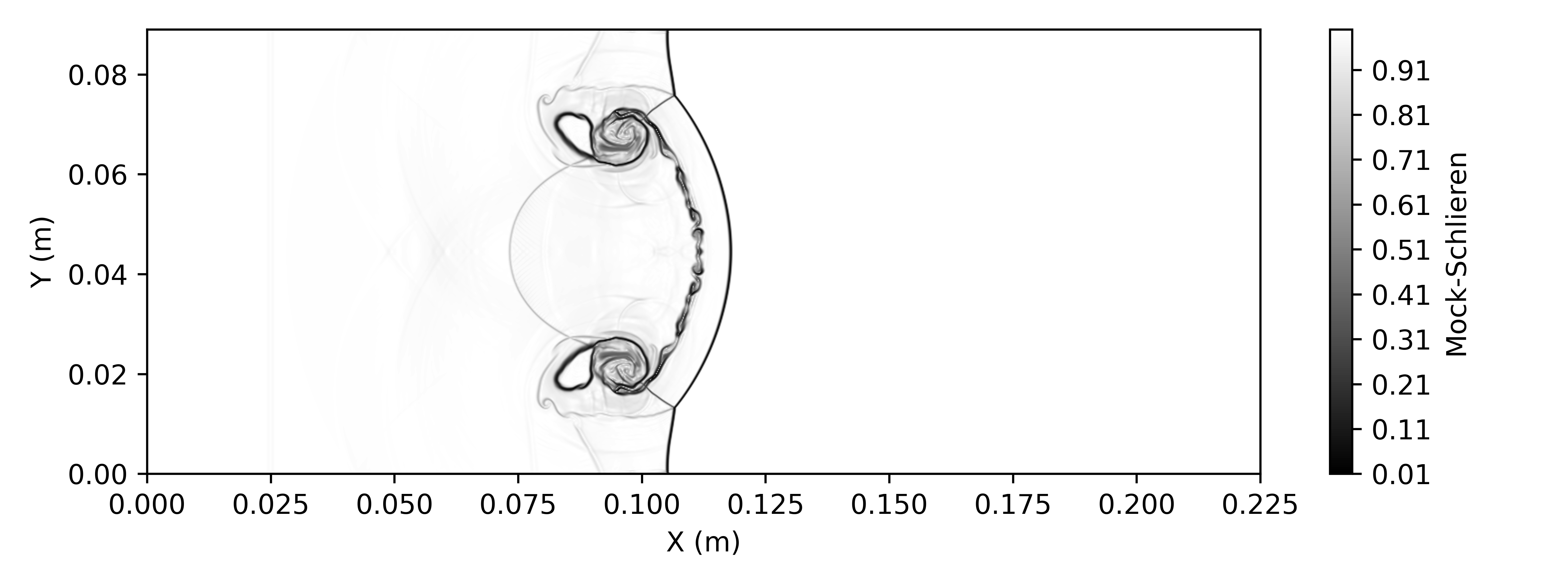}
\caption{Large-scale three-dimensional single-material shock--bubble simulation on the
$1120\times440\times440$ mesh at $t=10^{-4}\,\mathrm{s}$ using eight GPUs and the
fourth-order ADER--TR1W scheme. Top left: front-view dual-colour schlieren
volume rendering. Top right: cutaway view exposing the central $x$--$y$ plane. The two
upper volume renderings are restricted to $0.05\le x\le 0.125\,\mathrm{m}$ to emphasise
the primary interaction region. Bottom: mock-schlieren field on the central $x$--$y$
slice, computed as $S=\exp\!\left(-5|\nabla \rho|/(5000\,\rho)\right)$. In the
dual-colour renderings, blue denotes \textcolor{revisiontext}{$\rho<4.5\,\mathrm{kg\,m^{-3}}$} and orange denotes \textcolor{revisiontext}{$\rho\geq4.5\,\mathrm{kg\,m^{-3}}$}.
The solution exhibits a high degree of symmetry while sharply resolving the major
shock and density-interface structures.}
\label{fig:3d_sb_large_scale}
\end{figure}

\autoref{fig:3d_sb_large_scale} presents three views of the final solution.
To focus on the main shock--bubble interaction region, the front-view and
cutaway volume renderings are restricted to the streamwise interval
$0.05\le x\le 0.125\,\mathrm{m}$. These two views use a dual-colour schlieren
rendering based on the density-gradient magnitude
\[
|\nabla \rho|=\sqrt{\left(\frac{\partial \rho}{\partial x}\right)^2+
\left(\frac{\partial \rho}{\partial y}\right)^2+
\left(\frac{\partial \rho}{\partial z}\right)^2},
\]
with blue used for \textcolor{revisiontext}{$\rho<4.5\,\mathrm{kg\,m^{-3}}$} and orange for \textcolor{revisiontext}{$\rho\geq4.5\,\mathrm{kg\,m^{-3}}$}. The central
$x$--$y$ slice is shown using the mock-schlieren field
\[
S=\exp\!\left(-\frac{5|\nabla \rho|}{5000\,\rho}\right).
\]
The front-view and cutaway dual-colour schlieren renderings show a highly
symmetric three-dimensional shock--density-interface interaction pattern. In
particular, the deformed transmitted shock, the compressed high-density layer,
and the rolled-up interface structures remain well balanced about the bubble
centreline, indicating that no discernible directional bias is introduced by the
numerical discretisation. The central $x$--$y$ mock-schlieren slice further
reveals the fine internal structure of the flow, including the thin compression
layer ahead of the bubble, the strongly stretched density interface, and the
pair of nearly mirror-symmetric vortex roll-ups generated near the upper and
lower flanks. Overall, these results confirm that the fourth-order ADER--TR1W
scheme remains robust, symmetric, and computationally efficient in a simulation
involving more than two hundred million cells.

\subsubsection{Quantitative line-profile comparison}
\label{subsubsec:3d_sb_linecuts}

\begin{figure}[!htbp]
\centering
\includegraphics[width=0.87\textwidth]{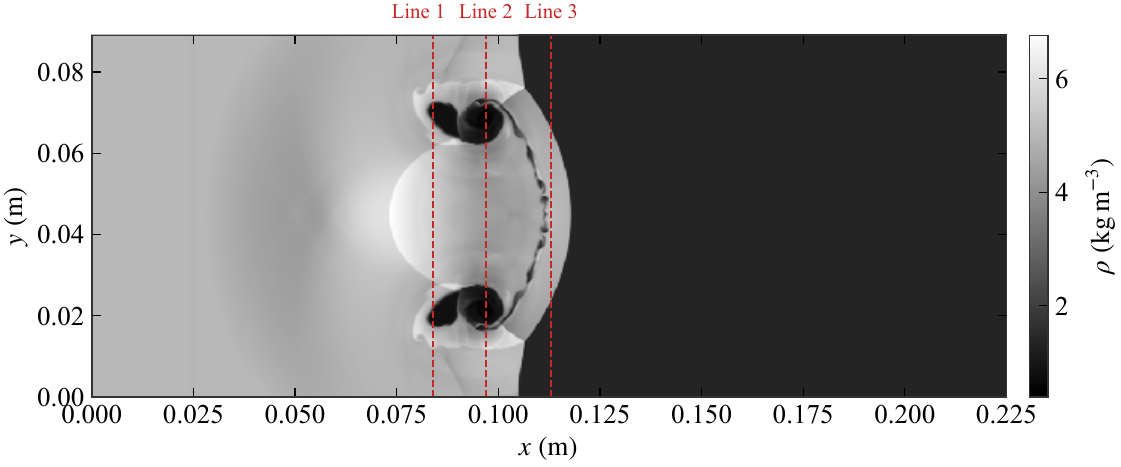}
\caption{Density field on a near-central $x$--$y$ slice of the large-scale reference solution, with the nominal profile locations marked by red dashed lines: Line~1 at $x\approx0.084$, Line~2 at $x\approx0.097$, and Line~3 at $x\approx0.113$. The fixed sampling coordinates are aligned across grids as described in the text.}
\label{fig:3d_sb_linesetup}
\end{figure}

{\color{revisiontext}\hypersetup{linkcolor=revisiontext}%
We now assess quantitatively how accurately the ADER--TR schemes and their same-order Runge--Kutta counterparts resolve the main density features of the deformed bubble.
We compare third-order ADER--TR1 with WENO5--RK3, and fourth-order ADER--TR1W with WENO7--RK4, on two meshes, $224\times88\times88$ and $448\times176\times176$.
Each same-order pair uses the same WENO reconstruction and the same CFL number, namely $\mathrm{CFL}=0.228$ at third order and $\mathrm{CFL}=0.171$ at fourth order.
Since the WENO5 and WENO7 reconstructions are of higher order than the corresponding time integrators, this common CFL number is chosen below the stability limit of the Runge--Kutta schemes, in order to limit the temporal error in smooth regions.

The comparison is made along the three density profiles shown in \autoref{fig:3d_sb_linesetup}.
The profiles run parallel to the $y$-axis near the central plane $z=z_c$, at $x\approx0.084$ (Line~1), $x\approx0.097$ (Line~2) and $x\approx0.113$ (Line~3), with coordinates expressed in metres.
They pass through the low-density core at the rear of the deformed bubble, its internal structure and the high-density plateau at the front, respectively.
To align the profile locations across grids, we use bilinear interpolation at the centre of the local $x$--$z$ stencil on the $448\times176\times176$ grid.
For each profile, we quantify agreement with the fourth-order ADER--TR1W solution on the $1120\times440\times440$ reference mesh using the relative $L^1$ density error.
This choice of reference may favour ADER--TR1W in the comparison.}

\begin{figure}[!htbp]
\centering
\includegraphics[width=0.795\textwidth]{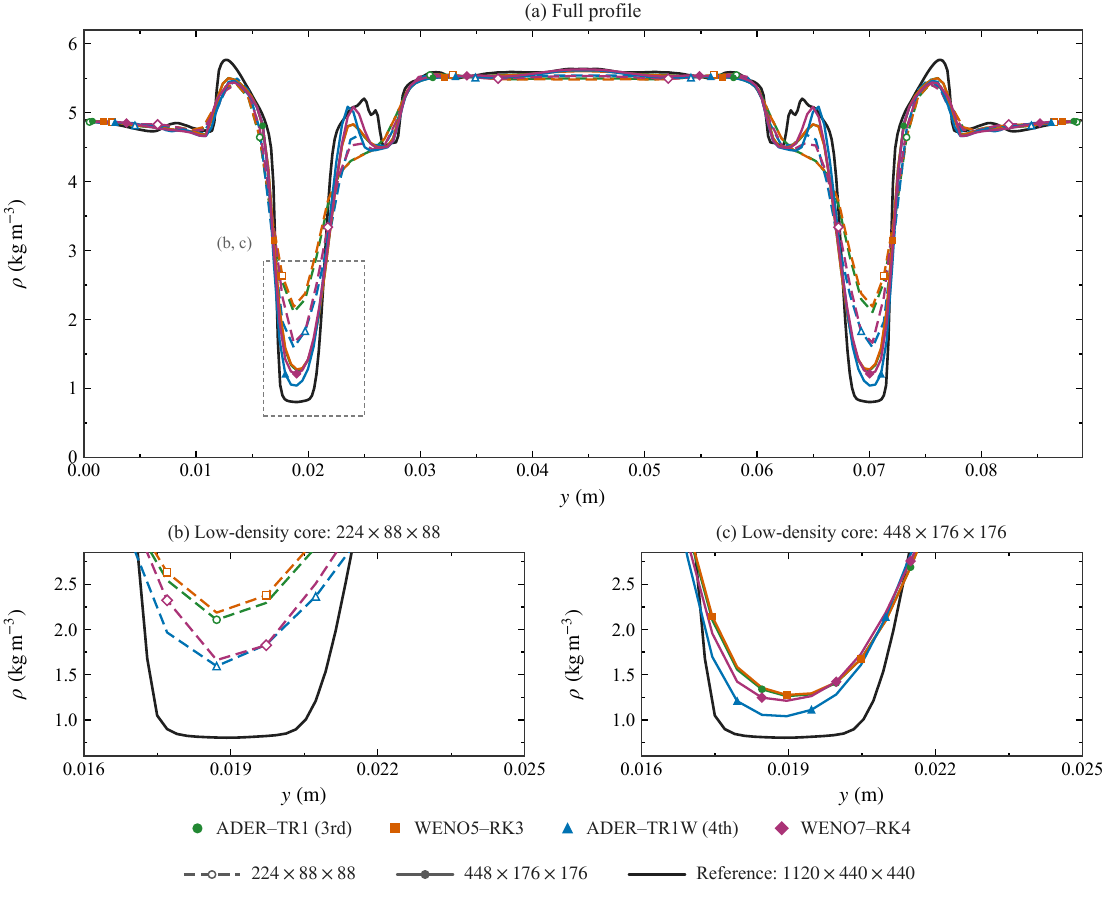}
\caption{Density profiles along Line~1 at $x\approx0.084$. (a) Full profiles; (b,c) enlarged views of the low-density core on the $224\times88\times88$ and $448\times176\times176$ meshes, respectively. Dashed lines with open symbols denote the coarse mesh; solid lines with filled symbols denote the finer mesh. The black curve is the $1120\times440\times440$ ADER--TR1W reference.}
\label{fig:3d_sb_line1}
\end{figure}

\autoref{fig:3d_sb_line1} compares the profiles through the rear part of the deformed bubble. The WENO7 results reproduce the low-density cores around $y\approx0.018$--$0.022$ and $y\approx0.068$--$0.072$ more closely than the WENO5 results. \textcolor{revisiontext}{The enlarged views in panels~(b,c) show this improvement on both meshes.} \textcolor{revisiontext}{On the finer mesh, the left-hand density minimum is $1.0407\,\mathrm{kg\,m^{-3}}$ with ADER--TR1W and $1.2115\,\mathrm{kg\,m^{-3}}$ with WENO7--RK4, compared with $0.8030\,\mathrm{kg\,m^{-3}}$ in the reference solution.} All methods preserve the expected symmetry of the profile to a high degree.

\begin{figure}[!htbp]
\centering
\includegraphics[width=0.795\textwidth]{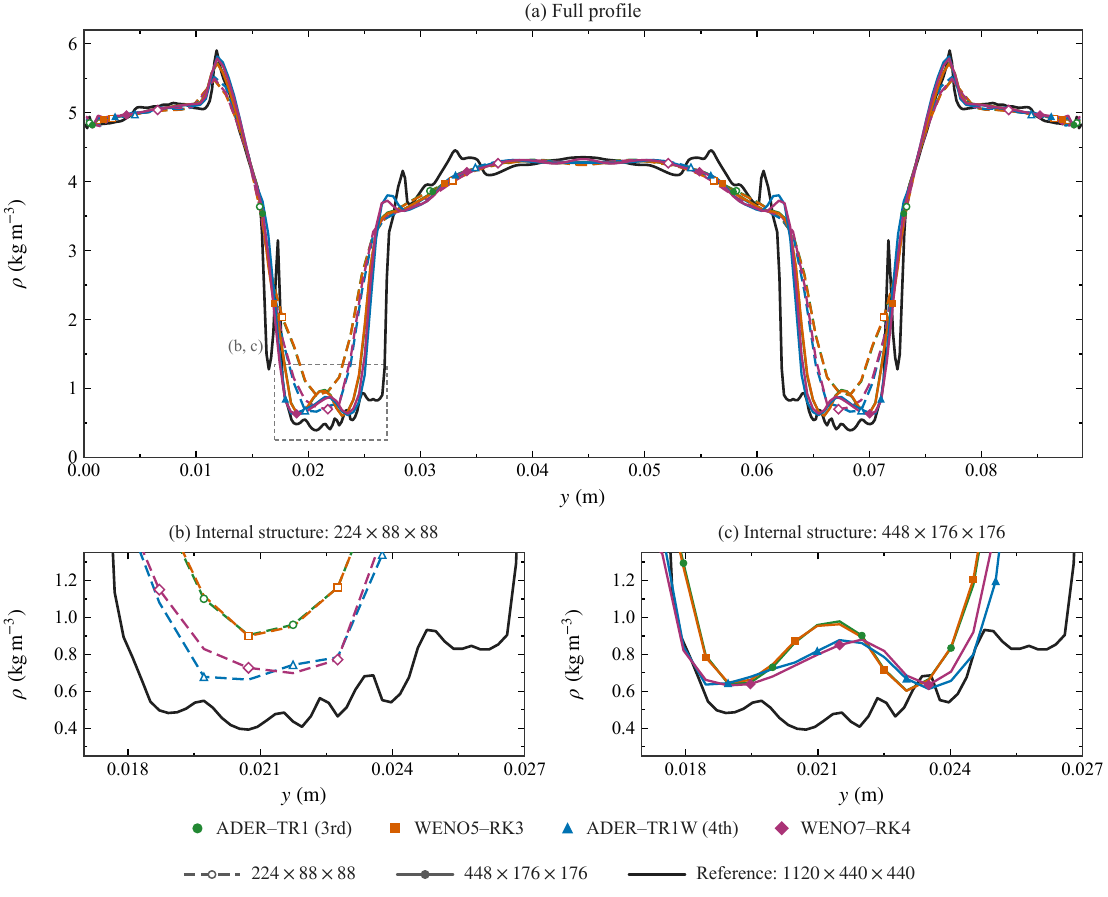}
\caption{Density profiles along Line~2 at $x\approx0.097$. (a) Full profiles; (b,c) enlarged views of the internal low-density region on the coarse and finer meshes, respectively. Meshes, line styles, and the reference solution are as in \autoref{fig:3d_sb_line1}.}
\label{fig:3d_sb_line2}
\end{figure}

\begin{samepage}
\autoref{fig:3d_sb_line2} compares the profiles through the internal structure of the deformed bubble. On the coarse mesh, the WENO7 results better reproduce the low density levels in the regions around $y\approx0.018$--$0.026$ and $y\approx0.064$--$0.072$ than the WENO5 results. Grid refinement reveals additional density variations within these regions, as shown in panels~(b,c). On both meshes, the WENO7 results have smaller full-profile relative $L_1$ errors than the corresponding WENO5 results, with ADER--TR1W giving the smallest error among all four methods.\par
\end{samepage}

\begin{figure}[!htbp]
\centering
\includegraphics[width=0.795\textwidth]{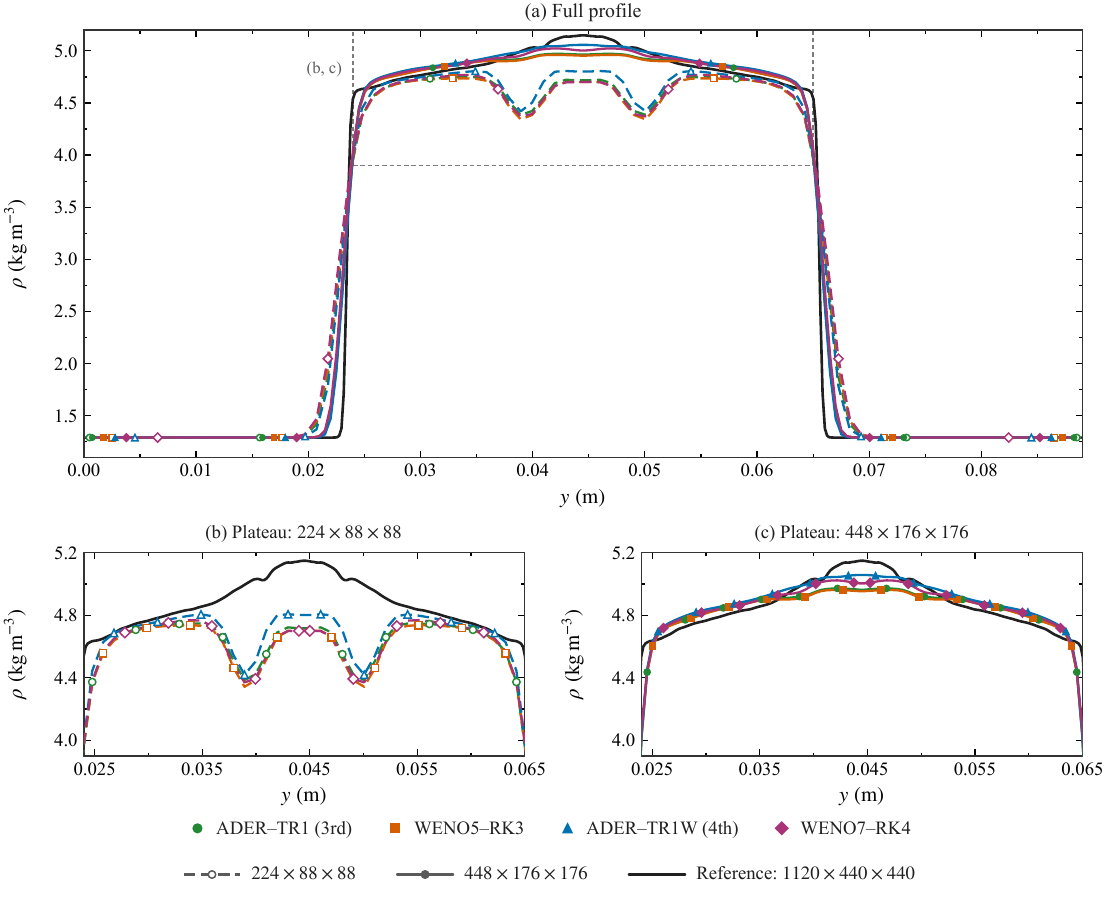}
\caption{Density profiles along Line~3 at $x\approx0.113$. (a) Full profiles; (b,c) enlarged views of the plateau over $0.024\le y\le0.065\,\mathrm{m}$ on the coarse and finer meshes, respectively. Meshes, line styles, and the reference solution are as in \autoref{fig:3d_sb_line1}.}
\label{fig:3d_sb_line3}
\end{figure}

\autoref{fig:3d_sb_line3} shows the profiles through the front region, with panels~(b,c) enlarging the high-density plateau over $0.024\le y\le0.065\,\mathrm{m}$. On the coarse mesh, ADER--TR1W produces shallower density depressions and a central plateau closer to the reference than the other methods. On the finer mesh, the WENO7 results reproduce the central density maximum more accurately than the WENO5 results, with ADER--TR1W \textcolor{revisiontext}{again} providing the closest agreement. Relative to \textcolor{revisiontext}{WENO7--RK4}, ADER--TR1W reduces the full-profile relative $L_1$ error by $23.0\%$ and $7.8\%$ on the coarse and finer meshes, respectively.

For a quantitative comparison, we measure the relative density error along each profile as
\begin{equation}
E_{\rho,L_1}^{\mathrm{rel}}
=\frac{\displaystyle\int_I\left|\rho_h(y)-\rho_{\mathrm{ref}}(y)\right|\,\mathrm{d}y}
{\displaystyle\int_I\left|\rho_{\mathrm{ref}}(y)\right|\,\mathrm{d}y},
\label{eq:3d_sb_profile_error}
\end{equation}
where $I$ spans the full common sampling interval of each profile. The numerical profiles are linearly interpolated onto the reference sampling points, and the integrals are evaluated with the trapezoidal rule. The enlarged panels show local details; all tabulated errors are evaluated over the full profiles.

\autoref{tab:3d_sb_profile_errors} reports these errors for the three profiles.

\begin{table}[!htbp]
\centering
\small
\setlength{\tabcolsep}{7pt}
\renewcommand{\arraystretch}{1.11}
\caption{Relative $L_1$ density errors along the three profiles, reported as $100E_{\rho,L_1}^{\mathrm{rel}}$ (\%). The reference is the fourth-order ADER--TR1W solution on the $1120\times440\times440$ mesh. Bold values mark the smallest error for each mesh and profile.}
\label{tab:3d_sb_profile_errors}
\begin{tabular}{llrrr}
\toprule
Mesh & Method & Line~1 & Line~2 & Line~3 \\
\midrule
\multirow{4}{*}{$224\times88\times88$}
& ADER--TR1 (3rd) & 6.5757 & 10.1710 & 5.8027 \\
& \textcolor{revisiontext}{WENO5--RK3} & 6.7574 & 10.1878 & 6.2190 \\
& ADER--TR1W (4th) & \textbf{5.0376} & \textbf{8.4930} & \textbf{4.7366} \\
& \textcolor{revisiontext}{WENO7--RK4} & 5.3962 & 8.9801 & 6.1541 \\
\midrule
\multirow{4}{*}{$448\times176\times176$}
& ADER--TR1 (3rd) & 3.4607 & 7.1056 & 2.2588 \\
& \textcolor{revisiontext}{WENO5--RK3} & 3.4980 & 7.1241 & 2.3246 \\
& ADER--TR1W (4th) & \textbf{3.1619} & \textbf{6.9479} & \textbf{2.0085} \\
& \textcolor{revisiontext}{WENO7--RK4} & 3.3434 & 7.0702 & 2.1790 \\
\bottomrule
\end{tabular}
\end{table}

Under these matched conditions, ADER--TR1 and ADER--TR1W yield smaller full-profile relative $L_1$ density errors than their same-order Runge--Kutta counterparts on both meshes and along all three lines, with ADER--TR1W giving the smallest errors throughout this comparison.
The WENO7 results also have smaller errors than the corresponding WENO5 results, and all four methods improve under grid refinement.
\par

\FloatBarrier
\section{Conclusions}
\label{sec:conclusions}

This work has developed an efficient multi-GPU implementation of high-order ADER--TR finite-volume schemes for the multidimensional compressible Euler equations on Cartesian meshes and has extended ADER--TR to three space dimensions for the first time.
Schemes of third to fifth order in two dimensions and third to fourth order in three dimensions were constructed and assessed.
They build on the time-reconstruction GRP solver proposed by Dematt\`e et al.\ \cite{Dematte2019,Dematte2026Systems}, which recovers the higher time derivatives at the interface from a short history of first time derivatives.
The resulting regular algebraic update, free of high-order CK recursion and iterative predictor solves, is well suited to GPU execution.

We also introduced a hybrid WENO reconstruction for multidimensional systems that uses characteristic variables in the face-normal direction, where the local Riemann problem is posed, and reconstructs the conservative variables component-wise in the transverse directions.
This removes the transverse characteristic projections, allows the conservative intermediate data to be reused across transverse stencils, and lets the normal and transverse stages run in separate kernels with single-direction halos.
In the circular Sod explosion and the two-dimensional Riemann problems, the hybrid strategy gave shock resolution and oscillation control comparable to fully characteristic reconstruction.
In the circular Sod test, the hybrid reconstruction reduced CPU wall-clock time by \(35.6\%\) relative to fully characteristic reconstruction and cost only \(3.4\%\) more than component-wise reconstruction.

The proposed method was implemented in a unified CPU/GPU solver and extended to distributed multi-GPU execution using CUDA, CUDA-aware MPI, and direct device-to-device halo exchange. Under controlled floating-point compilation settings, the verification cases considered in this work produced bitwise-identical CPU and GPU solutions, providing a strict reproducibility check for the implementation. The numerical tests confirm the designed high-order accuracy on smooth solutions and demonstrate robust shock-capturing behaviour in demanding two- and three-dimensional problems, including multidimensional Riemann problems, shock--vortex interaction, and a three-dimensional shock--bubble benchmark. The shock--bubble profiles further show the improved resolution obtained with WENO7 over WENO5.

The performance results show that time reconstruction is particularly advantageous at high order.
\textcolor{costrevision}{On the A800, the number of register spill instructions per step increased with order in the CK-based HEOC kernels. After start-up, the corresponding TR kernels executed no spill loads or stores at any order tested.}
Correspondingly, ADER--TR gains more from the GPU than HEOC, and increasingly so at higher order: its CPU-to-GPU speedup is about 3.7 times that of HEOC at the highest orders tested in two and three dimensions.
ADER--TR was also compared with Runge--Kutta schemes that use the same WENO reconstruction and Riemann solver: one fourth-order ADER--TR step costs roughly half of one WENO7--RK4 step.
Although WENO7--RK4 admits a larger time step, the estimated cost of reaching the same physical time is still lower for ADER--TR, by about 30\% in two dimensions and 7\% in three on eight GPUs.
This estimate compares the schemes at the same physical time, not at the same error; at matched CFL, ADER--TR also gave the smaller density-profile errors in the three-dimensional shock--bubble test.
In the strong-scaling tests, the highest-order schemes retain pure-update parallel efficiencies of about 98\% in two dimensions and 88\% in three on eight GPUs, and the fourth-order scheme was run on grids of about 200 million cells in each case.

Overall, the results show that ADER--TR provides an effective route to high-order one-step compressible-flow simulation on GPU and multi-GPU platforms. By reducing CK-induced temporary-state growth, combining normal-direction characteristic reconstruction with efficient transverse interpolation, and maintaining a communication pattern compatible with distributed accelerator execution, the present formulation achieves a favourable balance between accuracy, robustness, reproducibility, and throughput.

Storing temporal histories at every face quadrature point incurs a substantial memory cost in high-order multidimensional ADER--TR computations. Future work will therefore investigate time reconstruction of the face-averaged numerical flux using histories of its first time derivative. Maintaining one set of histories and performing one temporal reconstruction per face would reduce both storage and repeated reconstruction work. We will also assess whether the ADER--TR\(\kappa\) family discussed by Dematt\`e et al.\ \cite{Dematte2026Systems} can further reduce the number of time levels stored per face. Suitable nonlinear temporal weights will be developed to preserve high-order accuracy and robust shock capturing. Coupling this formulation with gas-kinetic solvers~\cite{LiXuFu2010GKS,PanEtAl2016GKS,JiEtAl2018GKS} will also be explored for compressible Navier--Stokes flows.

\begingroup
\color{revisiontext}
\fontencoding{T1}\selectfont
\section*{CRediT authorship contribution statement}
\textbf{Ruijie~Liu}\enspace Writing -- original draft, Writing -- review \& editing, Methodology, Formal analysis, Data curation, \mbox{Visualization}, Conceptualization.
\textbf{Riccardo~Dematt\`e}\enspace Writing -- review \& editing, Visualization, Conceptualization.
\textbf{Jidong~Zhao}\enspace Writing -- review \& editing, Supervision, Funding acquisition.

\section*{Declaration of competing interest}
The authors declare that they have no known competing financial interests or personal relationships that could have appeared to influence the work reported in this paper.

\section*{Data availability}
All code and datasets are available upon reasonable request.

\section*{Acknowledgment}
This work was financially supported by the National Natural Science Foundation of China (Project No.~52439001), the Research Grants Council of Hong Kong (GRF Projects No.~16214525, RIF Project No.~\mbox{R6008-24}, and TRS Project No.~\mbox{T22-607/24N}), and the State Key Laboratory of Climate Resilience for Coastal Cities (SKLCRCC) (via Project \mbox{ITC-SKLCRCC26EG01}).

\section*{Declaration of generative AI and AI-assisted technologies in the manuscript preparation process}
The authors used ChatGPT to improve the language and readability of the manuscript. They reviewed and edited the resulting text and take full responsibility for the content of the published article.
\par
\endgroup

\renewcommand{\bibfont}{\fontsize{8}{8.8}\selectfont}
\setlength{\bibsep}{0pt}

\appendix

\begingroup
\small
\setlength{\jot}{0.6pt}
\setlength{\abovedisplayskip}{3.5pt plus 1pt minus 1pt}
\setlength{\belowdisplayskip}{3.5pt plus 1pt minus 1pt}
\section{Smoothness Matrices for the ADER--TR1W Reconstruction}
\label{app:TR1W_matrices}

The variable-step matrices $\mathbf{B}_1$, $\mathbf{B}_2$ and $\mathbf{B}_3$ in \autoref{eq:TR1W_beta_quadratic} are given below for the third- to fifth-order schemes.
Define the current and backward time intervals by
\begin{equation}
\label{eq:app_B_steps}
h_0=t^{n+1}-t^n,\qquad h_j=t^{n-j+1}-t^{n-j},\quad j=1,2,3.
\end{equation}

\begingroup
\allowdisplaybreaks[4]
\noindent$\bullet$\enspace\textbf{Two-point stencil.}
For $\mathcal{T}_2^n=\{t^n,t^{n-1}\}$,
\begin{equation}
\label{eq:app_Br_L1}
\mathbf{B}_1=\frac{h_0^2}{h_1^2}
\begin{bmatrix}
1 & -1\\[2pt]
-1 & 1
\end{bmatrix}.
\end{equation}

\noindent$\bullet$\enspace\textbf{Three-point stencil.}
For $\mathcal{T}_3^n=\{t^n,t^{n-1},t^{n-2}\}$,
\begin{equation}
\label{eq:app_Br_L2}
\mathbf{B}_2=h_0^2
\begin{bmatrix}
b_{00} & b_{01} & b_{02}\\[2pt]
b_{01} & b_{11} & b_{12}\\[2pt]
b_{02} & b_{12} & b_{22}
\end{bmatrix},
\end{equation}
with the six independent entries
\begin{subequations}\label{eq:app_Br_L2_entries}
\begin{align}
b_{00}&=\Bigl(\tfrac{16}{3}h_0^2+2h_0(2h_1+h_2)+(2h_1+h_2)^2\Bigr)\,\big/\,\bigl(h_1^2(h_1+h_2)^2\bigr),\\[1pt]
b_{01}&=-\Bigl(\tfrac{16}{3}h_0^2+h_0(3h_1+2h_2)+(h_1+h_2)(2h_1+h_2)\Bigr)\,\big/\,\bigl(h_1^2h_2(h_1+h_2)\bigr),\\[1pt]
b_{02}&=\Bigl(\tfrac{16}{3}h_0^2+h_0(3h_1+h_2)+h_1(2h_1+h_2)\Bigr)\,\big/\,\bigl(h_1h_2(h_1+h_2)^2\bigr),\\[1pt]
b_{11}&=\Bigl(\tfrac{16}{3}h_0^2+2h_0(h_1+h_2)+(h_1+h_2)^2\Bigr)\,\big/\,\bigl(h_1^2h_2^2\bigr),\\[1pt]
b_{12}&=-\Bigl(\tfrac{16}{3}h_0^2+h_0(2h_1+h_2)+h_1(h_1+h_2)\Bigr)\,\big/\,\bigl(h_1h_2^2(h_1+h_2)\bigr),\\[1pt]
b_{22}&=\Bigl(\tfrac{16}{3}h_0^2+2h_0h_1+h_1^2\Bigr)\,\big/\,\bigl(h_2^2(h_1+h_2)^2\bigr).
\end{align}
\end{subequations}

\noindent$\bullet$\enspace\textbf{Four-point stencil.}
For $\mathcal{T}_4^n=\{t^n,t^{n-1},t^{n-2},t^{n-3}\}$, the additional matrix required by the fifth-order scheme is
\begin{equation}
\label{eq:app_Br_L3}
\mathbf{B}_3=h_0^2
\begin{bmatrix}
c_{00} & c_{01} & c_{02} & c_{03}\\[2pt]
c_{01} & c_{11} & c_{12} & c_{13}\\[2pt]
c_{02} & c_{12} & c_{22} & c_{23}\\[2pt]
c_{03} & c_{13} & c_{23} & c_{33}
\end{bmatrix}.
\end{equation}
Its ten independent entries are
\begin{subequations}\label{eq:app_Br_L3_entries}
\begin{align}
c_{00} &= \begin{aligned}[t]
&\Bigl(\tfrac{249}{5}h_0^{4}+15h_0^{3}\bigl(3 h_1 + 2 h_2 + h_3\bigr)+\tfrac{2}{3}h_0^{2}\bigl(81 h_1^{2} + 54 h_1 \left(2 h_2 + h_3\right) + 35 h_2 \left(h_2 + h_3\right) + 8 h_3^{2}\bigr)\\[-1pt]
&\quad {}+2h_0\left(3 h_1 + 2 h_2 + h_3\right) \left(3 h_1^{2} + 2 h_1 \left(2 h_2 + h_3\right) + h_2 \left(h_2 + h_3\right)\right)\\[-1pt]
&\quad {}+\left(3 h_1^{2} + 2 h_1 \left(2 h_2 + h_3\right) + h_2 \left(h_2 + h_3\right)\right)^{2}\Bigr)\\[1pt]
&\quad\,\big/\,\bigl(h_1^{2} \left(h_1 + h_2\right)^{2} \left(h_1 + h_2 + h_3\right)^{2}\bigr),
\end{aligned}\\[2pt]
c_{01} &= \begin{aligned}[t]
&-\Bigl(\tfrac{249}{5}h_0^{4}+\tfrac{15}{2}h_0^{3}\bigl(5 h_1 + 4 h_2 + 2 h_3\bigr)+\tfrac{1}{3}h_0^{2}\bigl(108 h_1^{2} + 89 h_1 \left(2 h_2 + h_3\right) + 70 h_2 \left(h_2 + h_3\right) + 16 h_3^{2}\bigr)\\[-1pt]
&\quad {}+h_0\bigl(9 h_1^{3} + 11 h_1^{2} \left(2 h_2 + h_3\right) + h_1 \left(17 h_2^{2} + 17 h_2 h_3 + 3 h_3^{2}\right) + 2 h_2 \left(h_2 + h_3\right) \left(2 h_2 + h_3\right)\bigr)\\[-1pt]
&\quad {}+\left(h_1 + h_2\right) \left(h_1 + h_2 + h_3\right) \left(3 h_1^{2} + 2 h_1 \left(2 h_2 + h_3\right) + h_2 \left(h_2 + h_3\right)\right)\Bigr)\\[1pt]
&\quad\,\big/\,\bigl(h_1^{2} h_2 \left(h_1 + h_2\right) \left(h_2 + h_3\right) \left(h_1 + h_2 + h_3\right)\bigr),
\end{aligned}\\[2pt]
c_{02} &= \begin{aligned}[t]
&\Bigl(\tfrac{249}{5}h_0^{4}+\tfrac{15}{2}h_0^{3}\bigl(5 h_1 + 3 h_2 + 2 h_3\bigr)+\tfrac{1}{3}h_0^{2}\bigl(108 h_1^{2} + h_1 \left(127 h_2 + 89 h_3\right) + \left(h_2 + h_3\right) \left(35 h_2 + 16 h_3\right)\bigr)\\[-1pt]
&\quad {}+h_0\bigl(9 h_1^{3} + h_1^{2} \left(16 h_2 + 11 h_3\right) + h_1 \left(8 h_2^{2} + 11 h_2 h_3 + 3 h_3^{2}\right) + h_2 \left(h_2 + h_3\right)^{2}\bigr)\\[-1pt]
&\quad {}+h_1 \left(h_1 + h_2 + h_3\right) \left(3 h_1^{2} + 2 h_1 \left(2 h_2 + h_3\right) + h_2 \left(h_2 + h_3\right)\right)\Bigr)\\[1pt]
&\quad\,\big/\,\bigl(h_1 h_2 h_3 \left(h_1 + h_2\right)^{2} \left(h_1 + h_2 + h_3\right)\bigr),
\end{aligned}\\[2pt]
c_{03} &= \begin{aligned}[t]
&-\Bigl(\tfrac{249}{5}h_0^{4}+\tfrac{15}{2}h_0^{3}\bigl(5 h_1 + 3 h_2 + h_3\bigr)+\tfrac{1}{3}h_0^{2}\bigl(108 h_1^{2} + h_1 \left(127 h_2 + 38 h_3\right) + h_2 \left(35 h_2 + 19 h_3\right)\bigr)\\[-1pt]
&\quad {}+h_0\bigl(9 h_1^{3} + h_1^{2} \left(16 h_2 + 5 h_3\right) + h_1 h_2 \left(8 h_2 + 5 h_3\right) + h_2^{2} \left(h_2 + h_3\right)\bigr)\\[-1pt]
&\quad {}+h_1 \left(h_1 + h_2\right) \left(3 h_1^{2} + 2 h_1 \left(2 h_2 + h_3\right) + h_2 \left(h_2 + h_3\right)\right)\Bigr)\\[1pt]
&\quad\,\big/\,\bigl(h_1 h_3 \left(h_1 + h_2\right) \left(h_2 + h_3\right) \left(h_1 + h_2 + h_3\right)^{2}\bigr),
\end{aligned}\\[2pt]
c_{11} &= \begin{aligned}[t]
&\Bigl(\tfrac{249}{5}h_0^{4}+15h_0^{3}\bigl(2 h_1 + 2 h_2 + h_3\bigr)+\tfrac{2}{3}h_0^{2}\bigl(8 h_3^{2} + 35 h_3 \left(h_1 + h_2\right) + 35 \left(h_1 + h_2\right)^{2}\bigr)\\[-1pt]
&\quad {}+2h_0\left(h_1 + h_2\right) \left(h_1 + h_2 + h_3\right) \left(2 h_1 + 2 h_2 + h_3\right)+\left(h_1 + h_2\right)^{2} \left(h_1 + h_2 + h_3\right)^{2}\Bigr)\\[1pt]
&\quad\,\big/\,\bigl(h_1^{2} h_2^{2} \left(h_2 + h_3\right)^{2}\bigr),
\end{aligned}\\[2pt]
c_{12} &= \begin{aligned}[t]
&-\Bigl(\tfrac{249}{5}h_0^{4}+\tfrac{15}{2}h_0^{3}\bigl(4 h_1 + 3 h_2 + 2 h_3\bigr)+\tfrac{1}{3}h_0^{2}\bigl(70 h_1^{2} + 35 h_1 \left(3 h_2 + 2 h_3\right) + \left(h_2 + h_3\right) \left(35 h_2 + 16 h_3\right)\bigr)\\[-1pt]
&\quad {}+h_0\left(h_1 + h_2 + h_3\right) \left(4 h_1^{2} + 5 h_1 h_2 + 2 h_1 h_3 + h_2^{2} + h_2 h_3\right)+h_1 \left(h_1 + h_2\right) \left(h_1 + h_2 + h_3\right)^{2}\Bigr)\\[1pt]
&\quad\,\big/\,\bigl(h_1 h_2^{2} h_3 \left(h_1 + h_2\right) \left(h_2 + h_3\right)\bigr),
\end{aligned}\\[2pt]
c_{13} &= \begin{aligned}[t]
&\Bigl(\tfrac{249}{5}h_0^{4}+\tfrac{15}{2}h_0^{3}\bigl(4 h_1 + 3 h_2 + h_3\bigr)+\tfrac{1}{3}h_0^{2}\bigl(70 h_1^{2} + 35 h_1 \left(3 h_2 + h_3\right) + h_2 \left(35 h_2 + 19 h_3\right)\bigr)\\[-1pt]
&\quad {}+h_0\left(h_1 + h_2\right) \left(4 h_1^{2} + 5 h_1 h_2 + 3 h_1 h_3 + h_2^{2} + h_2 h_3\right)+h_1 \left(h_1 + h_2\right)^{2} \left(h_1 + h_2 + h_3\right)\Bigr)\\[1pt]
&\quad\,\big/\,\bigl(h_1 h_2 h_3 \left(h_2 + h_3\right)^{2} \left(h_1 + h_2 + h_3\right)\bigr),
\end{aligned}\\[2pt]
c_{22} &= \begin{aligned}[t]
&\Bigl(\tfrac{249}{5}h_0^{4}+15h_0^{3}\bigl(2 h_1 + h_2 + h_3\bigr)+\tfrac{2}{3}h_0^{2}\bigl(35 h_1^{2} + 35 h_1 \left(h_2 + h_3\right) + 8 \left(h_2 + h_3\right)^{2}\bigr)\\[-1pt]
&\quad {}+2h_0h_1 \left(h_1 + h_2 + h_3\right) \left(2 h_1 + h_2 + h_3\right)+h_1^{2} \left(h_1 + h_2 + h_3\right)^{2}\Bigr)\\[1pt]
&\quad\,\big/\,\bigl(h_2^{2} h_3^{2} \left(h_1 + h_2\right)^{2}\bigr),
\end{aligned}\\[2pt]
c_{23} &= \begin{aligned}[t]
&-\Bigl(\tfrac{249}{5}h_0^{4}+\tfrac{15}{2}h_0^{3}\bigl(4 h_1 + 2 h_2 + h_3\bigr)+\tfrac{1}{3}h_0^{2}\bigl(70 h_1^{2} + 35 h_1 \left(2 h_2 + h_3\right) + 16 h_2 \left(h_2 + h_3\right)\bigr)\\[-1pt]
&\quad {}+h_0h_1 \left(4 h_1^{2} + 6 h_1 h_2 + 3 h_1 h_3 + 2 h_2^{2} + 2 h_2 h_3\right)+h_1^{2} \left(h_1 + h_2\right) \left(h_1 + h_2 + h_3\right)\Bigr)\\[1pt]
&\quad\,\big/\,\bigl(h_2 h_3^{2} \left(h_1 + h_2\right) \left(h_2 + h_3\right) \left(h_1 + h_2 + h_3\right)\bigr),
\end{aligned}\\[2pt]
c_{33} &= \begin{aligned}[t]
&\Bigl(\tfrac{249}{5}h_0^{4}+15h_0^{3}\bigl(2 h_1 + h_2\bigr)+\tfrac{2}{3}h_0^{2}\bigl(35 h_1^{2} + 35 h_1 h_2 + 8 h_2^{2}\bigr)\\[-1pt]
&\quad {}+2h_0h_1 \left(h_1 + h_2\right) \left(2 h_1 + h_2\right)+h_1^{2} \left(h_1 + h_2\right)^{2}\Bigr)\\[1pt]
&\quad\,\big/\,\bigl(h_3^{2} \left(h_2 + h_3\right)^{2} \left(h_1 + h_2 + h_3\right)^{2}\bigr).
\end{aligned}
\end{align}
\end{subequations}
\endgroup

\endgroup

\end{document}